\documentclass[11pt]{article}
\usepackage[T1]{fontenc}
\usepackage{lmodern}
\usepackage[a4paper,hmargin=0.9in,vmargin=0.88in]{geometry}
\usepackage{amsmath,amssymb,amsthm,mathtools}
\usepackage{microtype}
\usepackage{xcolor}
\definecolor{deepblue}{RGB}{23,64,114}
\usepackage[colorlinks=true,allcolors=deepblue,bookmarksnumbered=true]{hyperref}
\usepackage{bookmark}
\newcommand{\prooflink}[2]{\hyperlink{proof.#1}{#2}}
\newcommand{\proofstart}[1]{\hypertarget{proof.#1}{}}
\newcommand{\missingarg}{\circ}
\newcommand{\pairavg}[1]{\Pi^{#1,\missingarg}}
\newcommand{\rPhi}{\boldsymbol{\Phi}}
\newcommand{\rv}{\mathbf v}
\newcommand{\rsigma}{\boldsymbol\sigma}
\newcommand{\rY}{\mathbf Y}
\newcommand{\rS}{\mathbf S}
\newcommand{\Fpath}{\mathsf{F}}
\newcommand{\Rpath}{\mathsf{R}}
\newcommand{\rX}{\mathbf{X}}
\newcommand{\rec}{\mathrm{rec}}
\allowdisplaybreaks[2]
\hypersetup{pdftitle={Sampling solutions of random k-SAT up to the reconstruction threshold}}

\newtheorem{theorem}{Theorem}[section]
\newtheorem{lemma}[theorem]{Lemma}
\newtheorem{definition}[theorem]{Definition}
\newtheorem{proposition}[theorem]{Proposition}
\newtheorem{corollary}[theorem]{Corollary}
\newcommand{\E}{\mathbb{E}}
\newcommand{\ind}{\mathbf 1}
\newcommand{\Cov}{\operatorname{Cov}}
\newcommand{\dist}{\operatorname{dist}}
\newcommand{\cC}{\mathcal C}
\newcommand{\cL}{\mathcal L}
\newcommand{\cQ}{\mathcal Q}
\newcommand{\cD}{\mathcal D}
\newcommand{\ee}{\mathrm e}
\newcommand{\G}{\Gamma}
\newcommand{\ex}{\operatorname{exc}}

\title{Sampling solutions of random \(k\)-SAT\\ up to the reconstruction threshold}
\author{Andreas Galanis\thanks{Department of Computer Science, University of Oxford.
  Email: \texttt{andreas.galanis@cs.ox.ac.uk}.}
  \and Daniel \v{S}tefankovi\v{c}\thanks{Department of Computer Science, University of Rochester.
  Email: \texttt{stefanko@cs.rochester.edu}.}
  \and Xusheng Zhang\thanks{Department of Computer Science, Durham University.
  Email: \texttt{xusheng.zhang@durham.ac.uk}.}}
\date{21 December 2026}
\begin{document}
\maketitle
\vspace{-5mm}
\begin{abstract}
We study approximate uniform sampling of the satisfying assignments
of a random \(k\)-CNF formula. For all sufficiently large fixed \(k\)
we give a simulated annealing algorithm at every fixed density below
the first onset of reconstruction. With high probability over the formula the algorithm
runs in time \(n^2(\log n)^{O_k(1)}\) and achieves total variation
error \(n^{-\omega(1)}\). The algorithm introduces the clauses in batches.
Within each batch it increases the penalty for a violation, making
one local update at each step. The analysis combines a covariance
inequality for the energy of a batch with estimates for the
distribution of the boundary spins in the original random formula.
\end{abstract}

\section{Introduction}

Let \(\rPhi=\rPhi_{n,k,m}\) be the conjunction of \(m=\lfloor\alpha n\rfloor\)
independent random clauses on \(n\) variables. Each clause uses a uniform
\(k\)-element subset of the variables and independent uniform literal
signs. Repeated clauses are allowed. Write \(\mathbb P_{n,m}\) for
this distribution on ordered formulas, suppressing the fixed arity \(k\).
Given the formula, our goal is to sample a uniformly random satisfying
assignment. We will always take
\(k\) and \(\alpha\) fixed as \(n\to\infty\). All logarithms are natural
unless the base is indicated. We count arithmetic operations, evaluations
of elementary functions and uniform random choices at unit cost. We say that an event holds with high
probability (whp) if its probability tends to one as \(n\to\infty\).

At what densities can we sample a solution almost uniformly in
polynomial time? A natural candidate for the limit of efficient
sampling is the reconstruction threshold, at which the spins far
from a typical variable start to reveal information about its value.
Wang, Yin, Yu and Zhang~\cite{WYYZ} recently located this threshold
to within \(o_k(2^k/k)\). We give a simulated annealing algorithm
that works throughout the interval below this threshold for all
sufficiently large fixed \(k\).

\subsection{The result}

For a satisfiable formula \(\Phi\) with variable set \(V\), write
\(\mu_\Phi^{\rm sat}\) for the uniform distribution on its solutions.
The incidence graph joins each clause to the variables it contains.
Distances count edges of this graph. For \(v\in V\) write
\(B_r(v)=\{u\in V:\dist(u,v)\le r\}\) for the variables in the
incidence ball of radius \(r\) about \(v\).
Conditional on \(\rPhi=\Phi\) with \(\Phi\) satisfiable, sample
\((\rv,\rsigma)\sim\mathrm{Unif}(V)\otimes\mu_\Phi^{\rm sat}\).
For \(r\ge1\) and a solution \(\tau\), define
\[
 p_v=\mu_\Phi^{\rm sat}(\sigma_v=1),\qquad
 q_{v,r}(\tau)=\mu_\Phi^{\rm sat}\big(\sigma_v=1\mid
           \sigma=\tau\text{ outside }B_{2r-1}(v)\big).
\]
Thus \(q_{v,r}\) conditions on spins at distance at least \(2r\), or
\(r\) generations. Taking the discrepancy to be zero for unsatisfiable
formulas, we follow~\cite{WYYZ} and define
\[
 \mathcal R_k(\alpha)=\lim_{r\to\infty}\limsup_{n\to\infty}
                         \mathbb E|q_{\rv,r}(\rsigma)-p_{\rv}|,\qquad
 \alpha_{\rec}(k)=\inf\{\alpha:\mathcal R_k(\alpha)>0\},
\]
where the expectation includes the formula, the variable and the solution.
The infimum is over densities for which \(\rPhi\) is satisfiable
with high probability. The limit in \(r\) exists by conditional Jensen, since the exterior
sets decrease with \(r\). The formula is known throughout, and
the question is how much extra information is revealed by the
distant spins. In the range considered here the same criterion has
an equivalent formulation on the signed Poisson tree, recalled in
Section~\ref{sec:fixed} and Lemma~\ref{lem:sat-tree-entry}.
The first-onset convention avoids any need
to assume monotonicity of reconstruction.

\begin{theorem}[\prooflink{thm:main}{Sampling below reconstruction}]\label{thm:main}
For every sufficiently large fixed \(k\) and every fixed
\(0\le\alpha<\alpha_{\rec}(k)\), with high probability over
\(\rPhi=\rPhi_{n,k,\lfloor\alpha n\rfloor}\), the formula is satisfiable
and Algorithm~\(\mathcal A\) of Section~\ref{sec:batchais} samples
within total variation distance \(n^{-\omega(1)}\) of the uniform
distribution on its solutions in time \(n^2(\log n)^{O_k(1)}\).
\end{theorem}

The error is conditional on the input formula. Let
\(\mathsf{Out}_\Phi\) be the distribution of the output given \(\rPhi=\Phi\).
For each fixed \(c>0\), with high probability over \(\rPhi\),
\[
       \|\mathsf{Out}_{\rPhi}-\mu_{\rPhi}^{\rm sat}\|_{\rm TV}
       \le n^{-c}.
\]
Throughout, a bound of \(n^{-\omega(1)}\) with high probability has this
meaning. One can choose a deterministic exponent tending to infinity
by a diagonal argument. No parameter of the algorithm,
or lower bound on \(k\), depends on \(c\). The exponent in the
logarithmic factor is large. We have made no attempt to optimise it.

More precisely we use only
\begin{equation}\label{eq:input}
     k\alpha\le2\cdot 2^k\log k,\qquad
     \mathcal R_k(u)=0\quad\text{for all }u\in[0,\alpha].
\end{equation}
Theorem~1.2 of~\cite{WYYZ} gives the first inequality for all
densities below the first onset and all sufficiently large \(k\).
The second is then immediate from the definition and satisfiability
throughout this range by~\cite[Lemma~2.8]{WYYZ}. The explicit non-reconstruction interval
in the same theorem gives the following consequence, since our proof
uses only~\eqref{eq:input}.

\begin{corollary}[\prooflink{thm:main}{An explicit density range}]\label{cor:explicit}
For every sufficiently large fixed \(k\) the sampling guarantee of
Theorem~\ref{thm:main} holds for every fixed
\[
 0\le\alpha\le\frac{2^k}{k}
     \left(\log k+\log\log k+\gamma_*-
                  \frac{1}{(\log\log k)^{1/16}}\right),
\]
where \(\gamma_*\simeq0.871\) is the constant of~\cite[Eq.~(4.8)]{WYYZ}.
\end{corollary}

The proof of both results is in Section~\ref{sec:cov}. The index on
page~\pageref{sec:dist-index} collects the probability distributions
used in the proofs.

\subsection{Related work}\label{sec:related}

\paragraph{Satisfiability and search.}
Friedgut~\cite{Friedgut} proved that the transition from satisfiability
to unsatisfiability is sharp, leaving open whether its location
converges as \(n\to\infty\). The cavity method led to a precise
prediction for the limiting density \(\alpha_{\rm sat}(k)\)
\cite{MPZ,MMZ}. Coja-Oghlan and Panagiotou~\cite{CP} located the
transition at \(2^k\log 2-(1+\log 2)/2+o_k(1)\), and Ding, Sly and
Sun~\cite{DSS} proved the prediction for all sufficiently large \(k\).
There has been considerable progress recently for small \(k\).
Carenini~\cite{Car} proved the existence of the limit for every
fixed \(k\ge3\), see also~\cite{OAI}. Panchenko~\cite{Pan}
gave a variational characterisation in terms of the ground state
energy. Most recently, Achlioptas and Vorobyev~\cite{AV} identified
the threshold with the survey propagation prediction for every \(k\ge3\).

The densities at which we know how to find a solution efficiently
are substantially smaller. Coja-Oghlan's \textsc{Fix} algorithm~\cite{CO}
finds a solution whp up to density \((1-o_k(1))2^k\log k/k\).
Bresler and Huang~\cite{BH} proved an obstruction for low-degree
polynomial algorithms above a constant multiple of this density.
Corollary~\ref{cor:explicit} reaches the same leading order for
almost-uniform sampling and also captures the \(\log\log k\) correction
to the reconstruction threshold.

\paragraph{Connectivity of the solution space.}
Achlioptas and Coja-Oghlan~\cite{AC} proved that the solution space
shatters into exponentially many well-separated regions over a range
of densities starting at \((1+o_k(1))2^k\log k/k\).
In the other direction, Chen, Mani and Moitra~\cite{CMM} and
Chen et al.~\cite{CGG} showed that almost all solutions lie in one
component if moves changing \(O_k(\log n)\) variables are allowed,
up to densities \(2^{k/6}\) and \(2^{0.227k}\), respectively.
Wang, Yin, Yu and Zhang~\cite[Theorem~1.1]{WYYZ} recently obtained
single-variable connectivity throughout the range of
Corollary~\ref{cor:explicit}. Given two independent uniform solutions,
their algorithm finds a path between them consisting of \(O_k(n)\)
single-variable flips whp. Our task is to generate such a solution
given only the formula.

\paragraph{Sampling solutions of random \(k\)-SAT and related models.}
Following the work of Galanis et al.~\cite{GGGY} on approximate
counting, Chen et al.~\cite{CGG} and He, Wu and Yang~\cite{HWY}
gave almost-linear-time sampling algorithms up to densities
\(2^{0.039k}\) and \(2^{k/3}/\mathrm{poly}(k)\), respectively.
Chen et al.~\cite{CLWYY} used a coupling between the distributions
before and after deleting a clause to reach \(2^k/k^c\) for an
absolute constant \(c\). They also obtained analogous results for
colourings of random uniform hypergraphs. He, Li and Yang~\cite{HLY}
obtained a sampler up to density \(2^k/k^{16}\) with expected running
time \(\widetilde O_{k,B}(n^{2+\eta})\) for error \(n^{-B}\),
where \(0<\eta\le 2^{16-k}\). For colourings of random graphs and
independent sets on random regular graphs, Galanis and Zhang~\cite{GZc,GZi}
used non-reconstruction to analyse sampling algorithms that insert
one edge at a time.

\paragraph{Weak Poincar\'e inequalities and simulated annealing.}
Huang et al.~\cite{HMRW} used weak Poincar\'e inequalities to analyse
simulated annealing for spherical spin glasses even when mixing from
the worst initial state is slow. Galanis and \v{S}tefankovi\v{c}~\cite{GS}
proved such inequalities for low-temperature spin systems by analysing
the disagreements between two independent samples from the same phase.
He et al.~\cite{HJLWZ} related the error of annealing to the cost of
transporting mass between successive equilibrium distributions.

\paragraph{Use of AI.}
We used GPT-6.3 extensively in developing and reviewing the proofs. We are working to improve the exposition of some of the more difficult arguments.

\section{Simulated annealing in batches}\label{sec:batchais}

\subsection{The algorithm}\label{sec:alg}

Given an ordered \(k\)-CNF formula \(\Phi\) on \(V=[n]\), Algorithm~\(\mathcal A\)
starts from a uniform assignment and introduces the clauses in batches.
At each step we raise the penalty on every clause in the current batch
by the same amount, then resample the spins near a random variable.
The violations recorded along the way determine the probability of
accepting the final assignment.

\paragraph{Schedule and target distributions.}
For a clause \(a\), let \(Y_a(\sigma)\) indicate that
\(\sigma\in\Omega=\{-1,1\}^V\) violates \(a\). For any vector of penalties
\((\beta_a)_a\) set \(\theta_a=1-\ee^{-\beta_a}\) and define
\[
 W_a(\sigma)=1-\theta_aY_a(\sigma),\qquad
 Z_{\Phi,\boldsymbol\theta}=\sum_{\sigma\in\Omega}\prod_{a\in\Phi}W_a(\sigma),
 \qquad
 \mu_{\Phi,\boldsymbol\theta}(\sigma)=
       \frac{\prod_{a\in\Phi}W_a(\sigma)}{Z_{\Phi,\boldsymbol\theta}} .
\]
Thus a violation contributes \(1-\theta_a\). We write
\(\mu_{\Phi,\theta}\) if all parameters are equal, and use the same
convention for \(Z\).

For the empty formula, return independent fair spins. Otherwise, partition the \(m=O(n)\) clauses
in their given order into batches of \(\lfloor n/(\log n)^4\rfloor\) clauses,
with a possibly smaller last batch. For sufficiently large \(n\), set
\[
 \beta_{\max}=10\log n,\qquad N=\left\lceil n^2(\log n)^{k^2}\right\rceil,
 \qquad T=N\cdot\text{(number of batches)}.
\]
Write \(\cC_{*,t}\) for the batch being added at step \(t\),
\(\Phi_t\) for the prefix through that batch, and
\(H_t=\sum_{a\in\cC_{*,t}}Y_a\). Each batch takes \(N\) steps.
At its \(j\)th step, the violation weight is \(\ee^{-j\delta_\beta}\)
for each clause of the batch, where \(\delta_\beta=\beta_{\max}/N\).
Earlier clauses have violation weight \(n^{-10}\). Later clauses
are absent. These weights specify
\(\mu_t=\mu_{\Phi_t,\boldsymbol\theta(t)}\) and
\(Z_t=Z_{\Phi_t,\boldsymbol\theta(t)}\). Thus \(\mu_0\) is uniform,
\(Z_0=2^n\) and
\[
  \mu_t(\sigma)=\frac{Z_{t-1}}{Z_t}
          \ee^{-\delta_\beta H_t(\sigma)}\mu_{t-1}(\sigma).
\]

\paragraph{Block update.}
The superscript in \(B_r^\Phi(v)\) specifies the formula used for distances.
Set
\begin{equation}\label{eq:bdef}
     R=\lceil\log\log n\rceil,\qquad
     B_t(v)=B_{16R}^{\Phi_t}(v).
\end{equation}
We write \(B(v)\) when \(t\) is fixed. For \(S\subseteq V\), let
\(\mu^{S,\sigma}\) condition \(\mu\) on agreement with \(\sigma\)
outside \(S\), whenever this event has positive probability.
From \(\sigma\), sample \(v\) uniformly from \(V\) and resample
its block from \(\mu_t^{B_t(v),\sigma}\). Thus the conditional
distribution and the transition kernel are
\[
 \mu^{S,\sigma}(D)=\Pr_{\tau\sim\mu}\big(\tau\in D\mid
     \tau_{V\setminus S}=\sigma_{V\setminus S}\big),\qquad
 Q_t(\sigma,\cdot)=\frac1n\sum_{v=1}^n\mu_t^{B_t(v),\sigma}.
\]
If the graph checks of Section~\ref{sec:finish} fail, return an
arbitrary assignment before starting the runs.

\paragraph{One forward run.}
Sample \(\rsigma^{(0)}\sim\mu_0\). For \(t=1,\ldots,T\), record
\(H_t(\rsigma^{(t-1)})\), then sample
\(\rsigma^{(t)}\sim Q_t(\rsigma^{(t-1)},\cdot)\). Return the pair \((\rsigma^{(T)},\rY)\), where
\[
       \rY=\exp\bigg(-\delta_\beta\sum_{t=1}^T H_t(\rsigma^{(t-1)})\bigg).
\]
The weight uses the old assignment and the update uses the new penalty.

\paragraph{The soft sampler.}
We estimate the scale \(Z_T/Z_0\) of the weights using preliminary
runs. Set \(J_{\rm run}=\lceil10^5(\log n)^2\rceil\).
From \(J_{\rm run}\) independent forward runs, take \(\widehat Z\) to be the
\(\lceil0.9J_{\rm run}\rceil\)-th smallest weight. Make up to \(J_{\rm run}\)
further independent forward runs, accepting each endpoint with probability
\(\min(1,\rY/(6\widehat Z))\). Return the first accepted endpoint, or an
arbitrary assignment if none is accepted. Write
\(\mathsf{Soft}_\Phi\) for the distribution of this output, including
the randomness of the preliminary runs.

\paragraph{Final satisfiability test.}
Run the soft sampler independently up to \(\lceil\log n\rceil\) times,
repeating the preliminary runs in each attempt. Return the first
satisfying assignment it produces. If all attempts
fail, return an arbitrary assignment.

\subsection{Proof of the sampling theorem}\label{sec:cov}

The algorithm follows our companion paper~\cite{GSZ} on spin systems
on random regular graphs, with minor adaptations for \(k\)-SAT.
Introducing clauses in batches lets us use non-reconstruction for
uniform solutions at successive densities. Planting a solution biases
the formula by its number of solutions, whereas we need estimates
conditional on a typical formula. Using the partition function bound
and local estimates of Wang, Yin, Yu and Zhang~\cite{WYYZ}, we show
that atypical frequencies of local spin configurations have exponentially
small probability (Section~\ref{sec:fixed}). This absorbs the factor
\(\exp(o(n))\) by which the weights can change within a batch.

The main step is a covariance inequality. As we increase the
penalty, the rate of change of the equilibrium expectation of \(f\)
is \(-\Cov_{\mu_t}(H_t,f)\). To relate this rate to the effect of
a block update, we use two independent assignments and expand the
covariance over trails in the incidence graph
(Sections~\ref{sec:expand} and~\ref{sec:branches}). Near reconstruction,
summing absolute values costs too much. A typical turn through a clause
carries the negative of the product of its two literal signs. A matrix
on directed incidences lets us retain the cancellations between trails
(Section~\ref{sec:sat-spectral}).

\paragraph{The local gradient.}
For a probability distribution \(\mu\), let \(\mu[f]\) denote the
expectation of \(f\) under \(\mu\). For a real function \(f\) on
\(\Omega\), define
\[
 P_{t,v}f(\sigma)=\mu_t^{B_t(v),\sigma}[f],\qquad
 \nabla_{t,v}f=f-P_{t,v}f,\qquad
 |\nabla_t f|=\left(\sum_{v\in V}|\nabla_{t,v}f|^2\right)^{1/2}.
\]
For \(f=\ind_D\), \(|\nabla_{t,v}f|(\sigma)\) is the probability
that updating the block at \(v\) changes membership in \(D\).
The next inequality says that if such crossings are rare, the
equilibrium mass of \(D\) can change only slowly. We take the
Euclidean norm before averaging over assignments.

\begin{theorem}[\prooflink{thm:cov}{Covariance inequality}]\label{thm:cov}
For sufficiently large fixed \(k\), suppose that \(\alpha\) satisfies
\eqref{eq:input}. With high probability over
\(\rPhi\sim\mathbb P_{n,\lfloor\alpha n\rfloor}\), simultaneously for
every \(1\le t\le T\) and \(f:\Omega\to\mathbb R\),
\begin{equation}\label{eq:batchgradient}
 |\Cov_{\mu_t}(H_t,f)|
 \le A_{\rm cov}\mu_t[|\nabla_t f|]+n^{-\omega(1)}(f_{\max}-f_{\min}),
 \qquad A_{\rm cov}=\sqrt n(\log n)^{k^2/4},
\end{equation}
where \(f_{\max}\) and \(f_{\min}\) are the maximum and minimum of \(f\).
\end{theorem}

We prove Theorem~\ref{thm:cov} in Section~\ref{sec:combine}.
Its role in sampling is to control the error from capping the
acceptance probability at one. This allows a single block update
per change of penalty.

\begin{lemma}[\prooflink{lem:batchais}{Sampling at the final temperature}]\label{lem:batchais}
Fix a formula \(\Phi\) passing the graph checks and satisfying
\eqref{eq:batchgradient} with a common error coefficient at all steps.
Then \(\|\mathsf{Soft}_\Phi-\mu_T\|_{\rm TV}\le n^{-\omega(1)}\)
using at most \(2J_{\rm run}T\) block updates.
\end{lemma}

For the final test write
\(U_\Phi=\sum_{a\in\Phi}Y_a\) and
\(\mathcal S_\Phi=\{\sigma\in\Omega:U_\Phi(\sigma)=0\}\).
Since \(\mu_T(\sigma)=n^{-10U_\Phi(\sigma)}/Z_T\), all solutions
are equally likely. A penalty of \(n^{-10}\) per violation will suffice only if
assignments with few violations are not too numerous.

\begin{lemma}[\prooflink{lem:sat-endpoint}{Satisfiability at the final temperature}]\label{lem:sat-endpoint}
Under the hypotheses of Theorem~\ref{thm:cov}, with high probability
over \(\rPhi\sim\mathbb P_{n,\lfloor\alpha n\rfloor}\),
\(\mu_T(\mathcal S_{\rPhi})\ge1-n^{-8}\).
\end{lemma}

\begin{lemma}[\prooflink{lem:implementation}{Implementation}]\label{lem:implementation}
Under the hypotheses of Theorem~\ref{thm:cov}, the graph checks pass
with high probability. On every formula passing the checks,
Algorithm~\(\mathcal A\) runs in time \(n^2(\log n)^{O_k(1)}\).
\end{lemma}

We prove Lemma~\ref{lem:batchais} in Sections~\ref{sec:path-law}
and~\ref{sec:reverse}, and Lemma~\ref{lem:implementation} in
Section~\ref{sec:finish}. Lemma~\ref{lem:sat-endpoint} follows from
the bound on individual branches in Section~\ref{sec:boundary}.

\begin{proof}[Proof of Theorem~\ref{thm:main} and Corollary~\ref{cor:explicit}]\proofstart{thm:main}
Both density ranges satisfy~\eqref{eq:input} by
\cite[Theorem~1.2 and Lemma~2.8]{WYYZ}. The empty formula is immediate.
Otherwise fix a formula on the common high-probability event of
Theorem~\ref{thm:cov} and Lemmas~\ref{lem:sat-endpoint}
and~\ref{lem:implementation}. In particular \(\mathcal S_\Phi\ne\varnothing\).
Since every solution has weight one,
\(\mu_T(\,\cdot\mid\mathcal S_\Phi)=\mu_\Phi^{\rm sat}\).

Consider first \(s=\lceil\log n\rceil\) independent samples from
\(\mu_T\). The probability that none satisfies \(\Phi\) is at most
\(n^{-8s}\). Conditional on success, the first solution has
distribution \(\mu_\Phi^{\rm sat}\), by independence. Couple each of
the \(s\) soft samples to its exact counterpart using independent
optimal couplings. The total variation error is therefore at most
\[
 n^{-8s}+s\|\mathsf{Soft}_\Phi-\mu_T\|_{\rm TV}=n^{-\omega(1)}
\]
by Lemma~\ref{lem:batchais}. Lemma~\ref{lem:implementation} gives
the stated running time.
\end{proof}

\subsection{From weighted paths to a sample}\label{sec:path-law}

Fix a formula as in Lemma~\ref{lem:batchais}. A forward run starts
in equilibrium at time zero, but a single update at time \(t\) need
not bring it to \(\mu_t\). To see how the weight \(\rY\) corrects
the endpoint, consider a process whose \emph{last} assignment has
distribution \(\mu_T\) by construction. We use this process only in
the analysis.

\paragraph{Two distributions on paths.}
Write \(x=(x_0,\ldots,x_T)\in\Omega^{T+1}\) and let
\(\rX_i(x)=x_i\) be its \(i\)th coordinate. Under the forward
distribution \(\Fpath\), the coordinates are the successive assignments
\((\rsigma^{(i)})_{i=0}^T\) of one run. Define the reverse distribution
\(\Rpath\) on the same space by starting at \(\mu_T\) and applying
\(Q_T,\ldots,Q_1\) in that order. Explicitly,
\[
 \Fpath(x)=\mu_0(x_0)\prod_{t=1}^TQ_t(x_{t-1},x_t),
 \qquad
 \Rpath(x)=\mu_T(x_T)\prod_{t=1}^TQ_t(x_t,x_{t-1}).
\]
For \(0\le i\le T\), let \(\Rpath_i\) be the marginal of \(\Rpath\)
on \(x_{i:T}=(x_i,\ldots,x_T)\). On these same coordinates define
\[
 \Fpath_i(x_{i:T})=\mu_i(x_i)\prod_{t=i+1}^T Q_t(x_{t-1},x_t).
\]
Here the starting distribution at time \(i\) is exactly \(\mu_i\).
The \(i\)th marginal of a forward run from time zero may differ from
\(\mu_i\).

\begin{lemma}[Change of path distribution]\label{lem:likelihood}
Set \(r_t=\mu_t/\mu_{t-1}\), \(Z=Z_T/Z_0\) and
\(\rS_i=\sum_{t=i+1}^T\log r_t(\rX_{t-1})\). Then
\begin{equation}\label{eq:batchratio}
     \frac{d\Rpath_i}{d\Fpath_i}=\ee^{\rS_i},\qquad
     \frac{d\Rpath}{d\Fpath}=\ee^{\rS_0}=\rY/Z .
\end{equation}
In particular \(\Fpath[\rY]=Z\) and
\(\Fpath[\rY\ind\{\rX_T\in D\}]=Z\mu_T(D)\) for \(D\subseteq\Omega\).
\end{lemma}
\begin{proof}
Each block update is reversible for \(\mu_t\), since given the
exterior, the old and new interiors are independent samples from
the same conditional distribution at equilibrium. Thus \(Q_t\)
is reversible as well. On the common support of the two paths,
\[
 \frac{\Rpath_i(x_{i:T})}{\Fpath_i(x_{i:T})}
   =\frac{\mu_T(x_T)}{\mu_i(x_i)}
      \prod_{t=i+1}^T\frac{\mu_t(x_{t-1})}{\mu_t(x_t)}
   =\prod_{t=i+1}^T r_t(x_{t-1}).
\]
At \(i=0\) the factors \(Z_{t-1}/Z_t\) telescope and the remaining
product is \(\rY\). The last assertion uses the terminal marginal of
\(\Rpath\).
\end{proof}

If we could accept a path with probability proportional to \(\rY\),
its endpoint would therefore have distribution \(\mu_T\).
The issue is that \(\rY\) can be much larger than its mean \(Z\).
Even a very rare set of forward paths could account for most of
that mean. By~\eqref{eq:batchratio}, the fraction of the mean lost
by discarding paths with \(\rY>\ee Z\) is exactly their probability
under \(\Rpath\).

\begin{lemma}[\prooflink{lem:batchtail}{Tail of the importance weight}]\label{lem:batchtail}
Under~\eqref{eq:batchgradient}, \(\Rpath(\rY>\ee Z)\le n^{-\omega(1)}\).
\end{lemma}

We prove Lemma~\ref{lem:batchtail} in Section~\ref{sec:reverse}.
First we finish the analysis of the acceptance test.

\begin{proof}[Proof of Lemma~\ref{lem:batchais}]\proofstart{lem:batchais}
Set \(\varepsilon=\Rpath(\rY>\ee Z)\). By~\eqref{eq:batchratio},
the contribution to \(\Fpath[\rY]\) from the interval \([Z/2,\ee Z]\)
is at least \((1/2-\varepsilon)Z\). Markov's inequality controls the
opposite tail. Thus
\[
 \Fpath(\rY\ge Z/2)\ge(1/2-\varepsilon)/\ee,\qquad
 \Fpath(\rY>100Z)\le1/100.
\]
The two bounds are separated from \(1/10\) by absolute constants
for large \(n\). Applying Hoeffding's inequality to the corresponding
counts in the \(J_{\rm run}\) preliminary runs shows that
\(Z/2\le\widehat Z\le100Z\) except with probability
\(\exp(-\Omega(J_{\rm run}))=n^{-\omega(1)}\).

Condition on any such \(\widehat Z\) and set \(a=6\widehat Z\), so
\(\ee Z\le a\le600Z\). Define a subprobability measure on paths by
\[
        \lambda_a(x)=\Fpath(x)\min\{\rY(x),a\}/Z ,
        \qquad m_a=\sum_x\lambda_a(x).
\]
We have \(\lambda_a\le\Rpath\) and \(1-m_a\le\varepsilon\), since
mass is removed only when \(\rY>a\). An accepted path has distribution
\(\lambda_a/m_a\). The decomposition
\(\Rpath=m_a(\lambda_a/m_a)+(\Rpath-\lambda_a)\)
shows that its distance from \(\Rpath\) is at most \(1-m_a\).
The same bound holds for the endpoints. Each new run succeeds with
probability \(Zm_a/a\ge(1-\varepsilon)/600\), so the probability of
no acceptance is \(n^{-\omega(1)}\). The first accepted path has the
same conditional distribution as a single accepted path.
Adding the two failure probabilities and \(\varepsilon\) proves
the error bound. At most \(2J_{\rm run}\) runs are made.
\end{proof}

\subsection{Controlling the reverse weight}\label{sec:reverse}

Recall that \(Q_t\) is the average of the conditional expectations
\(P_{t,v}\), and that \(r_t=\mu_t/\mu_{t-1}\).
The likelihood ratio on a suffix is a product of the \(r_t\)'s.
Bounding these factors separately loses even when each is close to
one. We instead track a conditional moment of the product. In
squared norm the change of distribution can increase the moment,
but averaging by \(Q_t\) decreases it. To compare the two effects set
\[
  \|f\|_t^2=\mu_t[f^2],\qquad
  \mathcal E_t(f)=\mu_t[f(f-Q_t f)] .
\]

The first-order change of a squared norm involves the covariance
of \(H_t\) with \(f^2\). The next estimate expresses this change
in terms of \(\mathcal E_t(f)\), the quantity controlled by the
block update.

\begin{lemma}[Covariance of a square]\label{lem:square}
Under~\eqref{eq:batchgradient}, at each step \(t\),
\begin{equation}\label{eq:batchsquare}
 |\Cov_{\mu_t}(H_t,f^2)|\le
  2A_{\rm cov}\left(\|f\|_t\sqrt{n\mathcal E_t(f)}+n\mathcal E_t(f)\right)
       +n^{-\omega(1)}\|f\|_\infty^2 .
\end{equation}
\end{lemma}
\begin{proof}
Each \(P_{t,v}\) is an orthogonal projection in \(L^2(\mu_t)\).
Consequently \(\mu_t[|\nabla_t f|^2]=n\mathcal E_t(f)\).
For \(P=P_{t,v}\) expand the change of a square at \(\sigma\) as
\[
 f^2-Pf^2=2f(f-Pf)-R_v,\qquad
 R_v(\sigma)=\sum_\tau P(\sigma,\tau)(f(\tau)-f(\sigma))^2.
\]
We have \(R_v\ge0\) and \(\mu_t[R_v]=2\mu_t[(f-Pf)^2]\).
The triangle inequality at each assignment and Cauchy--Schwarz give
\[
  \mu_t[|\nabla_t(f^2)|]\le
  2\mu_t[|f|\,|\nabla_t f|]+\sum_v\mu_t[R_v]
  \le 2\|f\|_t\sqrt{n\mathcal E_t(f)}+2n\mathcal E_t(f).
\]
Apply~\eqref{eq:batchgradient} to \(f^2\).
\end{proof}

For a product over \(T\) steps we can afford a loss quadratic in
\(\delta_\beta\) per step. A linear loss would accumulate over the
whole change of penalty. We use the decrease from \(Q_t\) to absorb
the linear term, leaving a quadratic error.

\begin{lemma}[One reverse step]\label{lem:tilted-step}
Fix \(c>0\) and set \(p=(c+5)\log n\). For any \(g\) with
\(\|g\|_\infty\le\ee^{p+2}\), under~\eqref{eq:batchgradient},
\begin{equation}\label{eq:batchreverse}
 \|r_t^{p+1}Q_tg\|_{t-1}^2
  \le \big(1+O(p^2\delta_\beta^2 n A_{\rm cov}^2)\big)\|g\|_t^2+n^{-\omega(1)} .
\end{equation}
\end{lemma}
\begin{proof}
Set \(f=Q_t g\). As an average of orthogonal projections, \(Q_t\)
has spectrum in \([0,1]\). Applying \(x^2\le x\) and
\(x^2(1-x)\le1-x\) on this interval gives
\[
 \|f\|_t^2\le\|g\|_t^2-\mathcal E_t(g),
 \qquad \mathcal E_t(f)\le\mathcal E_t(g).
\]
Changing the reference distribution gives
\(\|r_t^{p+1} f\|_{t-1}^2=\mu_t[r_t^{2p+1} f^2]\).
Since \(r_t=\mu_t[\ee^{\delta_\beta H_t}]\ee^{-\delta_\beta H_t}\),
\(0\le H_t\le n\) and \(pn\delta_\beta=o(1)\), Taylor expansion
uniformly in the assignment yields
\[
  r_t^{2p+1}
  =1-(2p+1)\delta_\beta(H_t-\mu_t[H_t])
       +O(p^2\delta_\beta^2 n^2).
\]
The linear term after averaging is a covariance. Apply
Lemma~\ref{lem:square}, using
\(\|f\|_\infty\le\|g\|_\infty\le\ee^{p+2}=n^{O_c(1)}\).
Writing \(D=\mathcal E_t(g)\), we obtain
\begin{align*}
 \|r_t^{p+1} f\|_{t-1}^2
 &\le (1+O(p^2\delta_\beta^2 n^2))\|g\|_t^2-D\\
 &\quad +O(p\delta_\beta A_{\rm cov})
     \left(\sqrt n\|g\|_t\sqrt{D}+nD\right)+n^{-\omega(1)} .
\end{align*}
Since \(p\delta_\beta A_{\rm cov} n=o(1)\), the last term proportional to \(D\)
costs at most \(D/2\). The term in \(\sqrt D\) is bounded by
\(D/2+O(p^2\delta_\beta^2 nA_{\rm cov}^2)\|g\|_t^2\) by completing the square.
Use \(A_{\rm cov}^2\ge n\) to absorb the Taylor remainder.
\end{proof}

\begin{proof}[Proof of Lemma~\ref{lem:batchtail}]\proofstart{lem:batchtail}
Under \(\Rpath\), inspect
\(\rS_T=0,\rS_{T-1},\ldots,\rS_0\) in this order and stop at
the first value at least one. Recall from~\eqref{eq:batchratio}
that \(\rS_i\) is the log likelihood ratio of the two suffix
distributions. A crossing must occur if \(\rY>\ee Z\).

Fix \(c>0\) and take \(p=(c+5)\log n\) as in
Lemma~\ref{lem:tilted-step}. For each \(i\) let
\(\mathcal G_i=\{\rS_j<1\text{ for all }j>i\}\), and define the conditional moment
\[
 h_i(\sigma)=
 \E_{\Fpath_i}\!\left[\ee^{(p+1)\rS_i}\ind_{\mathcal G_i}
                        \,\middle|\,\rX_i=\sigma\right].
\]
The event \(\mathcal G_i\) imposes no restriction at \(i\) itself, so this
moment still counts a first crossing at \(i\). Nevertheless,
on \(\mathcal G_i\) with \(i<T\) we have
\(\rS_i=\rS_{i+1}+\log r_{i+1}(\rX_i)\le1+n\delta_\beta\).
Thus \(h_T=1\) and, for large \(n\),
\begin{equation}\label{eq:batchcap}
        0\le h_i\le\ee^{(p+1)(1+n\delta_\beta)}\le\ee^{p+2}.
\end{equation}
Condition on the next state under \(\Fpath_{t-1}\).
Since \(\mathcal G_{t-1}=\mathcal G_t\cap\{\rS_t<1\}\), dropping the last restriction gives
\[
           h_{t-1}\le r_t^{p+1}Q_t h_t .
\]
This is the only recursion we need. By~\eqref{eq:batchreverse}
and~\eqref{eq:batchcap}, the squared norms increase by a factor at most
\(1+O(p^2\delta_\beta^2 nA_{\rm cov}^2)\) per step, up to additive
\(n^{-\omega(1)}\). There are \(O_k((\log n)^4)\) batches, so
\[
 T p^2\delta_\beta^2 nA_{\rm cov}^2
  = O_{k,c}\big((\log n)^{8-k^2/2}\big)=o(1).
\]
Since \(T\le n^3\) for large \(n\), iteration gives
\(\max_i\|h_i\|_i\le1+o(1)\). Finally, by~\eqref{eq:batchratio},
\[
 \Rpath(\mathcal G_i,\rS_i\ge1)
   =\E_{\Fpath_i}\!\left[\ee^{\rS_i}\ind_{\mathcal G_i}\ind\{\rS_i\ge1\}\right]
   \le \ee^{-p}\mu_i[h_i]\le(1+o(1))\ee^{-p}.
\]
Summing over \(i\) gives \(o(n^{-c})\). The choice of \(c\) was arbitrary.
\end{proof}

\subsection{Implementing the block updates}\label{sec:finish}

A block can contain many more than \(\log n\) variables, so even
enumerating all assignments of one block could be too expensive.
We use the fact that its incidence graph has at most one cycle.

\begin{proof}[Proof of Lemma~\ref{lem:implementation}]\proofstart{lem:implementation}
Check that the maximum degree is at most \(\log n\) and that each
incidence ball of radius \(16R+2\) about a variable in the full
formula has at most one cycle and at most \((\log n)^{100k}\) vertices.
The checks take \(n(\log n)^{O_k(1)}\) time by breadth-first search,
stopping an exploration as soon as a bound fails. They pass with high
probability by Lemmas~\ref{lem:sat-small-ball} and~\ref{lem:sat-radius},
since \(16R+2\le18R\). All three properties pass to every prefix.

Fix the spins outside \(B_t(v)=B_{16R}^{\Phi_t}(v)\). Retain the
clauses touching the block and simplify their fixed literals.
The other clauses contribute a common factor. Each retained clause
and all its variables lie in the checked ball, which explains the
two extra incidence edges in its radius.

Root each tree at a variable. For each value of a variable compute
the weight below it by multiplying the contributions of its child
clauses. The contribution from a child clause is the sum over its
other variables of the clause weight times their subtree weights.
Sample the root in proportion to its two weights. Then at each child
clause sample its other variables jointly in proportion to the summands
for the chosen parent value. Induction on the remaining height gives
the required distribution, independently in each component. If there
is a cycle, fix a variable on it to each of its two values in turn.
Both residual graphs are forests. Compute their partition functions,
retaining factors that became constant upon fixing the variable.
Sample its value in proportion to these partition functions and use
the corresponding forest procedure.

Each clause requires at most \(2^k\) local assignments. Initialise
the violation count once per batch, then update it using only clauses
incident to the resampled block. Thus each step costs
\((\log n)^{O_k(1)}\). There are at most
\(2J_{\rm run}T\lceil\log n\rceil=n^2(\log n)^{O_k(1)}\) steps in total.
\end{proof}

\section{Decomposing the energy difference}\label{sec:expand}

Fix a step \(t\) of the annealing schedule. In this section and the
next we work on the fixed prefix \(\Phi=\Phi_t\) ending with the current
batch \(\cC_*=\cC_{*,t}\). Write \(\mu=\mu_t\), \(H=H_t\),
\(B(i)=B_t(i)\) and \(\nabla_i=\nabla_{t,i}\). We use
\(\mu^{S,\missingarg}[f]\) for the function
\(\sigma\mapsto\mu^{S,\sigma}[f]\) and set \(\Pi=\mu\otimes\mu\). For two independent samples
\((\rsigma^1,\rsigma^2)\sim\Pi\),
\[
 \Cov_\mu(H,f)
    =\E_{\Pi}\big[(H(\rsigma^1)-H(\rsigma^2))f(\rsigma^1)\big].
\]
Our aim is to split the energy difference among variables \(i\) so
that the term at \(i\) has mean zero given both assignments outside
\(B(i)\). In such a term we can replace \(f\) by \(\nabla_i f\).
Proposition~\ref{prop:trail-cov} gives this reduction with an explicit
remainder.

We start by switching the spins in one clause in random order.
The contribution assigned to \(i\) by this rule need not have
conditional mean zero, since the other clauses through \(i\) affect
its conditional distribution. We expand the weights of both samples
to separate the terms that cancel at \(i\) from those that must pass
through another clause. Iterating this operation gives a sum over
trails. These trails appear only in the analysis.

\subsection{Splitting a clause in random order}

Let \(G=(V\sqcup\cC,E)\) be the incidence graph of \(\Phi\). Each
clause \(a\in\cC\) has \(k\ge3\) distinct neighbours \(\partial a\). Write
\(s_{ai}\in\{-1,1\}\) for the value of \(i\) that falsifies its
literal in \(a\). Define
\[
 u_{ai}(b)=\ind\{b=s_{ai}\},\qquad
 Y_a(\sigma)=\prod_{i\in\partial a}u_{ai}(\sigma_i),\qquad
 H(\sigma)=\sum_{a\in\cC_*}Y_a(\sigma).
\]
Recall from Section~\ref{sec:batchais} that a penalty \(\beta_a\) gives
\(\theta_a=1-\ee^{-\beta_a}\). The identities below hold for arbitrary
\(0\le\theta_a\le1-n^{-10}\), with
\[
 W_a(\sigma)=1-\theta_aY_a(\sigma),\qquad
 \mu(\sigma)=\mu_{\Phi,\boldsymbol\theta}(\sigma)
       =\frac{1}{Z}\prod_{a\in\cC}W_a(\sigma),\qquad
 Z=Z_{\Phi,\boldsymbol\theta}.
\]
A common penalty \(\beta\) on the current batch gives the factor
\(\ee^{-\beta H(\sigma)}\).

Write \(z=(\sigma^1,\sigma^2)\) for a fixed pair. The superscript
in \(\sigma_i^d\), \(d=1,2\), indexes the two copies at the same
time \(t\). Define
\[
 K_a(z)=W_a(\sigma^1)W_a(\sigma^2),\qquad
 \Pi(z)=Z^{-2}\prod_{a\in\cC}K_a(z).
\]
Every pair has positive probability.

\paragraph{The contribution at a variable.}
For a finite set \(D\) let \(\varpi_D\) denote the uniform distribution
on the permutations of \(D\). Fix \(a\in\cC_*\) and sample
\(\pi\sim\varpi_{\partial a}\). Start from \(\sigma^2\) and change
the spins of \(\partial a\) to their values in \(\sigma^1\) in order
\(\pi\). When \(i\) changes, the preceding variables already use the
first assignment and those following it still use the second. The
change in \(Y_a\) is
\[
 D_{a,i}(\pi)=
 \big(u_{ai}(\sigma_i^1)-u_{ai}(\sigma_i^2)\big)
 \prod_{j\prec_\pi i}u_{aj}(\sigma_j^1)
 \prod_{j\succ_\pi i}u_{aj}(\sigma_j^2).
\]
For every \(\pi\) these changes sum to
\(Y_a(\sigma^1)-Y_a(\sigma^2)\). We next give a second description
of their average that lets us continue from \(i\).

\subsection{Pairing the marked incidences}

Fix a distinguished clause \(a_0\). The construction works for any
\(a_0\in\cC\), but we sum only over \(a_0\in\cC_*\) for the energy.
We expand the signed mass
\(\Pi(z)(Y_{a_0}(\sigma^1)-Y_{a_0}(\sigma^2))\). For each incidence
define
\[
 q_{ai}=\tfrac12\big(u_{ai}(\sigma_i^1)+u_{ai}(\sigma_i^2)\big),
 \qquad
 \Delta_{ai}=\tfrac12\big(u_{ai}(\sigma_i^1)-u_{ai}(\sigma_i^2)\big).
\]
The two indicators are \(q_{ai}+\Delta_{ai}\) and
\(q_{ai}-\Delta_{ai}\). We mark \((a,i)\) when its factor is
\(\Delta_{ai}\), and denote the set of marks at \(a\) by
\(\mathcal M_a\subseteq\partial a\).

\paragraph{Terms at a clause.}
At \(a=a_0\) we have
\(K_a(z)(Y_a(\sigma^1)-Y_a(\sigma^2))
 =(1-\theta_a)(Y_a(\sigma^1)-Y_a(\sigma^2))\).
Expanding gives one term for each odd \(\mathcal M_a\),
\[
 L_{a,\mathcal M_a}(z)=2(1-\theta_a)
 \prod_{i\in\mathcal M_a}\Delta_{ai}
 \prod_{i\in\partial a\setminus\mathcal M_a}q_{ai}.
\]
At every other clause expand the two linear terms in
\(K_a=1-\theta_a(Y_a(\sigma^1)+Y_a(\sigma^2))
 +\theta_a^2Y_a(\sigma^1)Y_a(\sigma^2)\).
Only even \(\mathcal M_a\) occur, with
\begin{equation}\label{ordinary}
 L_{a,\mathcal M_a}(z)=
 \ind\{\mathcal M_a=\varnothing\}
  \left(1+\theta_a^2\prod_{i\in\partial a}
      u_{ai}(\sigma_i^1)u_{ai}(\sigma_i^2)\right)
 -2\theta_a\prod_{i\in\mathcal M_a}\Delta_{ai}
             \prod_{i\in\partial a\setminus\mathcal M_a}q_{ai}.
\end{equation}
For \(\mathcal M=(\mathcal M_a)_{a\in\cC}\) with these parities the
expansion thus gives
\[
 m_{\mathcal M}(z)=Z^{-2}\prod_a L_{a,\mathcal M_a}(z),\qquad
 \sum_{\mathcal M}m_{\mathcal M}(z)
       =\Pi(z)\big(Y_{a_0}(\sigma^1)-Y_{a_0}(\sigma^2)\big).
\]
Swapping the two spins at \(i\) multiplies \(m_{\mathcal M}\) by
\((-1)^{d_i^{\rm m}}\), where \(d_i^{\rm m}\) is the number of marked
incidences at \(i\). Thus a term with odd \(d_i^{\rm m}\) cancels
when we sum over the two spins at \(i\).

For example, suppose the only mark is at \(i\) in \(a_0\).
The term cancels on summing over the spins at \(i\). If a second
clause \(b\) has marks at \(i,j\), the product
\(\Delta_{a_0i}\Delta_{bi}\Delta_{bj}\) is now even at \(i\) and
odd at \(j\), so the cancellation takes place at \(j\) instead.
This gives the move \((i,b,j)\).

\paragraph{The distribution on pairings.}
For each fixed \(\mathcal M\), add a marked half-edge at \(a_0\), so
that every clause now has even marked degree. Let
\(\kappa_{\mathcal M}\) be the product over vertices of the following
distributions. At a vertex of even marked degree sample a uniform
perfect pairing of its marked half-edges. At a variable of odd marked
degree leave all of them unpaired. The marks themselves index a
signed sum.

Enter \(a_0\) along the added half-edge. On each arrival follow the
partner of the incoming half-edge and stop if it is unpaired. To see
that this gives a trail, join the two halves of each marked incidence
and join paired half-edges. Every half-edge now has degree at most two,
and the added one has degree one. Its component is a path, so no
incidence can occur twice and the path ends at a variable of odd
marked degree.

A prefix \(w=(a_0,i_0,a_1,i_1,\ldots,a_h,i_h)\) has \(h\) moves
from variable to variable. Call it \emph{valid} if it uses each
incidence at most once, counting both directions and the initial
incidence \((a_0,i_0)\). Set
\[
 \chi_w(\mathcal M)=
    \kappa_{\mathcal M}(\text{the trail starts with }w),\qquad
 m_w(z)=\sum_{\mathcal M}\chi_w(\mathcal M)m_{\mathcal M}(z).
\]
The sum uses the distinguished clause specified by \(w\). A valid
prefix may have zero mass. A move \(e=(i_h,b,u)\) uses two distinct
variables of \(b\). Write \(we\) for the extension, with zero mass if
it is invalid.

\begin{lemma}[Initial contribution]\label{first}
For \(a\in\cC_*\) and \(i\in\partial a\), define
\(A_{a,i}=m_{(a,i)}/\Pi\). Then
\[
 A_{a,i}(z)=\frac{1-\theta_a}{K_a(z)}
                 \E_{\pi\sim\varpi_{\partial a}}[D_{a,i}(\pi)],
 \qquad |A_{a,i}(z)|\le1 .
\]
In particular, for \(A_i=\sum_{a\in\cC_*:\,i\in\partial a}A_{a,i}\),
we have \(\sum_i A_i(z)=H(\sigma^1)-H(\sigma^2)\).
\end{lemma}
\begin{proof}
Expand each factor at \(j\ne i\) in \(D_{a,i}(\pi)\) as
\(q_{aj}+\Delta_{aj}\) before \(i\) and \(q_{aj}-\Delta_{aj}\) after
\(i\). Fix \(r\) such variables at which we take the \(\Delta\) term.
The number of these variables following \(i\) is uniform on
\(\{0,\ldots,r\}\). The mean sign is therefore
\[
 \frac1{r+1}\sum_{j=0}^r(-1)^j=
 \begin{cases}
  1/(r+1),& r\text{ even},\\
  0,& r\text{ odd}.
 \end{cases}
\]
The factor at \(i\) is \(2\Delta_{ai}\). Thus precisely the odd
marked sets containing \(i\) survive. For each such set the extra
half-edge at \(a\) has \(r+1\) possible partners, so the probability
of choosing \(i\) equals the coefficient above. Summing over the other
clauses restores their factors \(K_b\), which cancel against \(\Pi\).

If \(D_{a,i}(\pi)\ne0\), the spins at \(i\) differ. At most one
assignment violates \(a\), so \(K_a(z)\ge1-\theta_a\). This yields
the bound. Summing over \(i\) telescopes, since \(K_a(z)=1-\theta_a\)
whenever the violation indicators differ.
\end{proof}

\subsection{Conditional centring at the end of a prefix}

We use two kinds of averaging. For \(S\subseteq V\), the conditional
distribution of the pair given its values off \(S\) is
\[
 \Pi^{S,z}=\mu^{S,\sigma^1}\otimes\mu^{S,\sigma^2}.
\]
Write \(\mathsf P_S h=\pairavg{S}[h]\) for the corresponding
function of \(z\), so \((\mathsf P_S h)(z)=\Pi^{S,z}[h]\). In
particular, for \(f^1(z)=f(\sigma^1)\) we have
\((\mathsf P_S f^1)(z)=\mu^{S,\sigma^1}[f]\).

Why sum out the spins at each variable as we leave it? Suppose the
only marks at \(i\) are the arrival through \(a\) and the departure
through \(b\). Their product is
\[
  \Delta_{ai}\Delta_{bi}
      =\tfrac14s_{ai}s_{bi}\ind\{\sigma_i^1\ne\sigma_i^2\}.
\]
Keeping this indicator at every such turn would restrict the trail
to disagreements of the sampled pair. Averaging this product over a uniform
pair of spins gives \(s_{ai}s_{bi}/8\), retaining the two literal signs.
We perform this average on the signed mass, which already includes
the Gibbs weights. For a signed mass \(m\) define
\[
 (\mathcal R_Sm)(z)=4^{-|S|}
       \sum_{\xi\in(\{-1,1\}^2)^S}m(\xi,z_{V\setminus S}).
\]
This keeps the marginal off \(S\) and resamples both copies on \(S\)
independently and uniformly. In particular
\[
 \mathcal R_S(\Pi h)=(\mathcal R_S\Pi)\,\mathsf P_S h,\qquad
 \mathcal R_S\mathcal R_D=\mathcal R_{S\cup D}.
\]
The first identity is the conditional expectation formula, with
\(\Pi h\) denoting the mass \(z\mapsto\Pi(z)h(z)\).

\paragraph{One move.}
For \(w=(a_0,i_0,\ldots,a_h,i_h)\) define
\[
 T=T(w)=\{i_0,\ldots,i_h\},\qquad T^-=T^-(w)=\{i_0,\ldots,i_{h-1}\},\qquad
 I_w=\frac{\mathcal R_{T^-}m_w}{\Pi}.
\]
Here \(T^-\) consists of the variables from which the prefix has
departed, so \(T^-=\varnothing\) when \(h=0\) and
\(I_{(a,i)}=A_{a,i}\). At the final variable \(i=i_h\) we have
\begin{equation}\label{onestep}
   \mathsf P_{\{i\}}\left(I_w-\sum_e I_{we}\right)=0 ,
\end{equation}
where the sum ranges over moves from \(i\). Indeed
\(m_w-\sum_e m_{we}\) consists exactly of terms stopping at \(i\).
Each is odd under exchange of the two spins there. Since the departed
set of \(we\) is \(T\), we have
\[
 \mathcal R_{\{i\}}\!\left(\Pi\left(I_w-\sum_e I_{we}\right)\right)
       =\mathcal R_T\!\left(m_w-\sum_e m_{we}\right)=0.
\]
Division by \(\mathcal R_{\{i\}}\Pi>0\) proves~\eqref{onestep}.
On returning to a variable, \(T=T^-\), and the difference inside
\(\mathsf P_{\{i\}}\) already vanishes.

\paragraph{Changing the averaging set.}
In Section~\ref{sec:branches} we will average \(I_w\) over variables
in trees attached to the trail. Even on a tree the next move can
take us into a branch we have just averaged, removing its root from
the averaging set and adding variables farther out. The two sets
need not be nested, and both may extend far beyond the current
block. The key is that only the components affected by the move
need to fit inside the block. The other components can be averaged
on both sides of~\eqref{onestep}. For now choose sets
\(U_w\subseteq V\) with \(U_{(a,i)}=\varnothing\), and define
\[
 J_w=\mathsf P_{U_w}I_w.
\]
For connectivity of variable sets, two variables are adjacent when
they share a clause. Recall that \(B(i)\) is the update block at \(i\).

\begin{lemma}[Changing the averaging set]\label{moving}
Fix a prefix \(w\) ending at \(i\). For each \(U'\) equal to \(U_w\)
or to \(U_{we}\) for a valid extension, suppose that every component
of \(U_w\cup U'\) meeting \(U_w\triangle U'\), \(i\) or a neighbour
of \(i\) lies in \(B(i)\). Then
\begin{equation}\label{centred}
   \mathsf P_{B(i)}\left(J_w-\sum_e J_{we}\right)=0 .
\end{equation}
\end{lemma}
\begin{proof}
Fix \(U'\) and let \(U_0\) be the union of the remaining components.
It is contained in both averaging sets. For \(U=U_w\) or \(U'\),
the set \(U\setminus U_0\) lies in \(B(i)\) and shares no incident
clause with \(U_0\). Conditional on the exterior of their union, the
two sets are independent under \(\Pi\), by the product of clause
weights. Thus the corresponding averages commute and
\[
 \mathsf P_{B(i)}\mathsf P_U
 =\mathsf P_{B(i)}\mathsf P_{U\setminus U_0}\mathsf P_{U_0}
 =\mathsf P_{B(i)}\mathsf P_{U_0}.
\]
The last equality is the tower property. For \(U'=U_{we}\) this
shows that we may replace \(\mathsf P_{U_{we}}\) by
\(\mathsf P_{U_w}\) after applying \(\mathsf P_{B(i)}\).

For \(U'=U_w\), the same argument gives
\(\mathsf P_{B(i)}\mathsf P_{U_w}=\mathsf P_{B(i)}\mathsf P_{U_0}\).
Now \(U_0\) shares no incident clause with \(i\), so
\(\mathsf P_{\{i\}}\) commutes with \(\mathsf P_{U_0}\). Since
\(i\in B(i)\), this gives
\(\mathsf P_{B(i)}\mathsf P_{U_w}
 =\mathsf P_{B(i)}\mathsf P_{U_w}\mathsf P_{\{i\}}\).
Applying~\eqref{onestep} proves the assertion, including when there
is no valid extension.
\end{proof}

\subsection{The covariance bound from the trail coefficients}

Following every trail to its end would make the remainder vanish,
but would require estimates for trails as long as the graph allows.
Instead we stop after \(M\) moves. The new arrivals at that time
are the only terms whose conditional means we will have to bound.
To retain cancellations we add all prefixes with the same final
move \(e=(i,b,u)\) before taking absolute values. For \(h\ge1\),
summing over starts in the current batch, define
\[
 c_h(e)=\sum_{\substack{w:\,a_0\in\cC_*,\\
                     (i_{h-1},a_h,i_h)=e}}J_w,\qquad
 (\operatorname{out}c_h)_i=\sum_{e:\,e=(i,b,u)}c_h(e),\qquad
 (\operatorname{in}c_h)_i=\sum_{e:\,e=(u,b,i)}c_h(e).
\]
Here the first sum uses prefixes with exactly \(h\) moves. Starting
with \(A_i\) from Lemma~\ref{first}, subtract the outgoing terms at
each move and add the incoming ones. For \(M\ge1\) this gives
\begin{equation}\label{divergence}
 g_i=A_i+\sum_{h=1}^M(\operatorname{in}c_h-\operatorname{out}c_h)_i.
\end{equation}
Recall that \(\nabla_i f=f-\mu^{B(i),\missingarg}[f]\).
We use \(\|g(z)\|_2^2=\sum_i g_i(z)^2\) and
\(|\nabla f|(\sigma)^2=\sum_i|\nabla_i f(\sigma)|^2\).

\begin{proposition}[Reduction to trail coefficients]\label{prop:trail-cov}
If~\eqref{centred} holds at every prefix with fewer than \(M\) moves,
then
\begin{equation}\label{residual}
 \sum_i g_i(z)=H(\sigma^1)-H(\sigma^2),\qquad
 \mathsf P_{B(i)}g_i=\mathsf P_{B(i)}(\operatorname{in}c_M)_i.
\end{equation}
Consequently, for every real function \(f\) of an assignment,
\begin{equation}\label{energy}
 |\Cov_\mu(H,f)|\le
 \Pi[\|g(z)\|_2\,|\nabla f|(\sigma^1)]
 +(f_{\max}-f_{\min})\sum_e\Pi[|c_M(e)|].
\end{equation}
\end{proposition}
\begin{proof}
Every move is counted once at each end with opposite signs. Thus
\(\sum_i g_i=\sum_i A_i\), giving the first identity by
Lemma~\ref{first}. For the second, sum~\eqref{centred} over all
prefixes ending at \(i\) with \(h\) moves. Each extension has a
unique predecessor and \(J_{(a,i)}=A_{a,i}\), so
\[
 \mathsf P_{B(i)}(\operatorname{out}c_{h+1})_i
   =\begin{cases}
     \mathsf P_{B(i)}A_i,&h=0,\\
     \mathsf P_{B(i)}(\operatorname{in}c_h)_i,&1\le h<M.
   \end{cases}
\]
This cancels every term of~\eqref{divergence} under the conditional
expectation except the final arrival.

Subtract \(f_{\min}\) throughout, which leaves the covariance
and the gradients unchanged. By~\eqref{residual}, splitting
\(f(\sigma^1)\) into its gradient and its conditional average yields
\[
 \Cov_\mu(H,f)
   =\sum_i\Pi[g_i\,\nabla_i f(\sigma^1)]
    +\sum_i\Pi[(\operatorname{in}c_M)_i\,\mu^{B(i),\sigma^1}[f]] .
\]
Indeed the conditional average is fixed given the exterior of \(B(i)\).
Apply Cauchy--Schwarz to the first sum at each \(z\). In the second,
the conditional average is bounded by the range of the original
function. This proves~\eqref{energy}.
\end{proof}

\subsection{Summing the unused incidences exactly}

To apply Proposition~\ref{prop:trail-cov} we need a formula for \(J_w\)
that can be estimated after summing over trails. We first compute
\(I_w\), before averaging over the attached trees. The calculation
returns to the random order used in Lemma~\ref{first}.

Fix a valid prefix \(w=(a_0,i_0,\ldots,a_h,i_h)\) with \(h\ge1\).
Write \(P_a\subseteq\partial a\) for the incidences of \(a\) used by
\(w\), including \((a_0,i_0)\) at the initial clause. The numbers of
pairs prescribed by the prefix at clauses and variables are
\[
 \ell_a=\tfrac12(|P_a|+\ind\{a=a_0\}),\qquad
 \ell_i=|\{j:0\le j<h,\ i_j=i\}|.
\]
The final arrival prescribes no pair at \(i_h\), even on a return.
Recall that \(T^-=\{i:\ell_i>0\}\) is the set of departed variables.

Why use a random order here? With just the \(2\ell\) prescribed
half-edges the pairing probability is \(1/(2\ell-1)!!\). Adding
two marked half-edges reduces it by a factor \(1/(2\ell+1)\).
This is exactly the mean product of their signs if the signs record
which side of the middle of \(2\ell-1\) markers they fall on. After
inserting the first half-edge, its side has one more available gap
than the other side, out of \(2\ell+1\) in all. The next lemma shows
that the same order works for any number of extra marks.

\begin{lemma}[A uniform order for prescribed pairs]\label{moment}
Suppose \(\ell\ge1\) disjoint pairs of marked half-edges are prescribed
at a vertex, and let \(A\) consist of all \(r\) other marked half-edges. Order
the remaining half-edges uniformly together with \(2\ell-1\) distinct
auxiliary markers. Give a half-edge \(e\) sign \(\varepsilon_e=+1\)
if it precedes the \(\ell\)-th marker in the order and \(-1\)
otherwise. The probability that the prescribed pairs occur under
\(\kappa_{\mathcal M}\) is
\[
 \frac{1}{(2\ell-1)!!}\,\E\!\left[\prod_{e\in A}\varepsilon_e\right]
 =
 \begin{cases}
 (r-1)!!/(2\ell+r-1)!!,&r\text{ even},\\
 0,&r\text{ odd}.
 \end{cases}
\]
The expectation is over the uniform order. We use \((-1)!!=1\)
and take the probability to be zero for odd total degree.
\end{lemma}
\begin{proof}
Ignore the half-edges outside \(A\), which leaves the relative order
uniform. Starting with the markers, insert the \(r\) half-edges one at
a time, each in a uniform gap, including the two ends. Initially there
are \(\ell\) gaps on either side of the middle marker. Each insertion
adds one gap on its own side. Thus, writing \(X_j\) for the sign of
the \(j\)-th insertion,
\[
 \E[X_r\mid X_1,\ldots,X_{r-1}]
       =\frac{X_1+\cdots+X_{r-1}}{2\ell+r-1}.
\]
The signs are exchangeable since the resulting order is uniform.
Set \(M_r=\E[X_1\cdots X_r]\). Multiplying by \(X_1\cdots X_{r-1}\)
and using \(X_j^2=1\) gives
\[
 M_0=1,\qquad M_1=0,\qquad
 M_r=\frac{r-1}{2\ell+r-1}M_{r-2}\quad(r\ge2).
\]
Iteration gives the displayed expectation after division by
\((2\ell-1)!!\). For even \(r\), exactly \((r-1)!!\) of the
\((2\ell+r-1)!!\) pairings contain the prescribed pairs.
\end{proof}

\paragraph{The distribution on orders for a prefix.}
At each vertex \(y\) with \(\ell_y>0\) use the order of
Lemma~\ref{moment} on all half-edges outside its prescribed pairs
and the \(2\ell_y-1\) markers. Denote the product of these independent
uniform distributions by \(\rho_w\). Write \(\varepsilon_{ai}\) for
the sign at the clause end of an incidence and \(\varepsilon_{ia}\)
for the sign at its variable end. The first index gives the vertex
whose order is used. Set \(\varepsilon_{ia}=1\) for \(i\notin T^-\).
In particular, \(\varepsilon_{i_h a_h}=1\) unless the trail has
returned to an earlier variable.

Write \(\cC(S)\) for the clauses meeting \(S\subseteq V\). Every
clause traversed by \(w\) belongs to \(\cC(T^-)\), including the
initial clause since \(h\ge1\).

\begin{proposition}[Coefficient of a prefix]\label{scalar}
In the numerator only, evaluate \(q_{ai},\Delta_{ai}\) with the
auxiliary spins \((+1,-1)\) at each \(i\in T^-\), giving
\(q_{ai}=1/2\) and \(\Delta_{ai}=s_{ai}/2\) there. Use the actual
spins in \(z\) elsewhere. For \(a\in\cC(T^-)\) define, with all
products restricted to \(\partial a\),
\begin{align}
 N_a&=\big(2\ind\{a=a_0\}-2\theta_a\big)
       \prod_{i\in P_a}\Delta_{ai}
       \prod_{i\notin P_a}(q_{ai}+\varepsilon_{ai}\varepsilon_{ia}\Delta_{ai}),
                  &&\ell_a>0,\label{used}\\
 N_a&=1-\theta_a\prod_{i}(q_{ai}+\varepsilon_{ia}\Delta_{ai})
        -\theta_a\prod_{i}(q_{ai}-\varepsilon_{ia}\Delta_{ai}),
                  &&\ell_a=0.\label{unused}
\end{align}
Then
\begin{equation}\label{scalarformula}
 I_w(z)=
   \frac{2^{-|T^-|}}{\prod_{y:\,\ell_y>0}(2\ell_y-1)!!}
   \frac{\E_{\rho_w}\!\left[\varepsilon_{i_h a_h}
                   \prod_{a\in\cC(T^-)}N_a\right]}
        {\prod_{a\in\cC(T^-)}K_a(z)} .
\end{equation}
In particular \(|N_a|\le1\) for every \(a\).
\end{proposition}
\begin{proof}
\emph{Summing the spins.}
Recall that \(I_w=\mathcal R_{T^-}m_w/\Pi\).
For a nonzero contribution to \(m_w\), every used incidence must
be marked and all prescribed pairs must occur. These conditions
suffice for the trail to start with \(w\), since we do not require
it to stop there. Thus the pairing probabilities involve only
vertices with prescribed pairs. Clauses outside \(\cC(T^-)\) sum
back to their \(K_a(z)\) and cancel.

The operation \(\mathcal R_{T^-}\) averages over independent fair
pairs of spins on \(T^-\). Each \(i\in T^-\) has a prescribed pair
and hence a factor \(\Delta_{ai}\), so its two spins must disagree.
The marked degree there is even. Exchanging these spins therefore
preserves the term, and averaging gives \(1/2\) times the value at
\((+1,-1)\). This explains \(2^{-|T^-|}\). It also eliminates the
\(\theta_a^2\) term of~\eqref{ordinary} in each remaining clause.

\emph{Summing the marks.}
Apply Lemma~\ref{moment} at each vertex with prescribed pairs.
In a used clause the prescribed marks give \(\prod_{i\in P_a}\Delta_{ai}\).
Each additional mark contributes the two signs
\(\varepsilon_{ai}\varepsilon_{ia}\). Expanding~\eqref{used} and
averaging over the order at \(a\) eliminates the terms with an odd
number of additional marks. These are precisely the terms with the
wrong parity, since \(|P_a|\) is odd at \(a_0\) and even otherwise.
In an unused clause only \(\varepsilon_{ia}\) is needed, and adding
the two products in~\eqref{unused} retains just the even part with
a factor of two. Finally, the terminal incidence is prescribed at
its clause but is an additional mark at its variable if \(i_h\in T^-\).
This accounts for \(\varepsilon_{i_h a_h}\) outside the product.

In a used clause at least one factor \(\Delta_{ai}\) is present,
with modulus at most \(1/2\). All factors \(q_{ai}\pm\Delta_{ai}\)
lie in \([0,1]\). In an unused clause the two products in~\eqref{unused}
sum to at most one by considering any \(i\in T^-\) in that clause.
This proves the bound.
\end{proof}

\section{Averaging the branches}\label{sec:branches}

A coefficient in~\eqref{scalarformula} contains \(1/K_a(z)\).
This can be \(n^{20}\) if both copies violate a completed clause.
Suppose one variable of \(a\) lies in an attached tree and, with
\(a\) removed, falsifies its literal with probability at most \(1/2\)
in each copy. Averaging over that tree gives a mean clause weight
of at least \(1/2\) per copy. We will see that restoring \(a\)
replaces the large reciprocal by one of size at most four.

To use this observation we must choose the sets \(U_w\) in
\(J_w=\mathsf P_{U_w}I_w\) so that averaging preserves~\eqref{centred}
as the trail grows (Lemma~\ref{move}) and the result factors over
groups of turns (Proposition~\ref{fact}).

\subsection{Which variables to average}

Fix an integer \(R\ge2\), with \(R\) as in~\eqref{eq:bdef} in the
algorithm. For a valid prefix \(w=(a_0,i_0,a_1,i_1,\ldots,a_h,i_h)\)
with \(h\ge1\), write
\[
 \gamma=(i_0,a_1,i_1,\ldots,a_h,i_h),\qquad
 T=\{i_0,\ldots,i_h\},\qquad T^-=\{i_0,\ldots,i_{h-1}\}.
\]
Thus \(\gamma\) omits the initial incidence and has \(2h\) edges.
All distances count incidence edges.

Expose the graph \(\G_T\) of all incidences with at least one endpoint
at distance less than \(2R\) from \(T\), together with their endpoints.
Its variables form \(\bigcup_{i\in T}B_{2R}(i)\). Each vertex at
distance \(2R\) is a variable. The graph is connected since it contains
\(\gamma\). Write
\[
 K=K(w)=\ex(\G_T)=|E(\G_T)|-|V(\G_T)|+1,
\]
where the vertices include the clauses. Form the \emph{core} \(C_T\)
by repeatedly removing vertices of degree at most one outside \(T\).
This gives the largest subgraph containing \(T\) with all degrees
outside \(T\) at least two, since each deletion preserves every such
subgraph. We also use \(C_T\) for its vertex set.

\begin{lemma}[Trees attached to the trail]\label{clean}
The trail \(\gamma\) lies in \(C_T\) and
\[
 \sum_{y\in C_T}(\deg_{C_T}(y)-2)_+\le2K.
\]
Every clause \(a\in\cC(T)\) has at most \(2+2K\) neighbours in \(C_T\).
For \(j\in\partial a\setminus C_T\), the branch in \(\G_T\) starting
along \(aj\) away from \(a\) is precisely the incidence ball of radius
\(2(R-1)\) at \(j\) in \(\Phi\setminus\{a\}\). It is a tree with
frontier at that radius. Branches may terminate earlier at variables
without further clauses. The trees for all such
\(a,j\) are vertex-disjoint. Every incidence at an internal variable
of a tree lies in that tree, apart from the edge to \(a\) at its root.
\end{lemma}
\begin{proof}
Every internal position of \(\gamma\) uses two distinct incidences,
so the trail survives pruning. Only \(i_0\) and \(i_h\) can be leaves
of \(C_T\). Each leaf deletion preserves the excess, so the sum of
degrees minus two in the core is \(2K-2\). The leaves account for
at most two negative units. This proves the first bound and the
degree bound for clauses of the core. A clause outside the core
meeting \(T\) has just one neighbour in the core, since two such
neighbours would protect it from deletion.

Adding the deleted leaves back in reverse order shows that each
deleted component is a tree attached by one edge. For a clause
\(a\notin C_T\) meeting \(T\), remove \(a\) itself to separate its
child trees. Along each such branch distance from \(T\) increases
by one on every outward step, starting at distance two for \(j\).
Indeed any shortest path from \(T\) is contained in the exposure
and must enter through \(a\). Conversely, every path from \(j\) of
length at most \(2(R-1)\) avoiding \(a\) lies in the exposure and
cannot leave the branch. This proves the ball description and the
claim about internal incidences.
\end{proof}

Call \((a,j)\) as in Lemma~\ref{clean} a \emph{clean slot} and set
\(S_a=\partial a\setminus C_T\) for each \(a\in\cC(T)\).
We allow \(S_a=\varnothing\). Define \(U_w\) to be the union of the
variables in all the clean trees, excluding their frontiers at distance
\(2R\) from \(T\). For \(h=0\) set \(U_w=\varnothing\).

\begin{lemma}[Stability under one extension]\label{move}
For these sets \(U_w\), the identity~\eqref{centred} holds with
\(B(i)=B_{16R}(i)\) as in~\eqref{eq:bdef}.
\end{lemma}
\begin{proof}
Variables in \(U_w\) are adjacent if they share a clause. Each
component involves only clean trees attached to the same clause \(a\),
by Lemma~\ref{clean}. It therefore has incidence diameter at most
\(4R\).

Suppose we extend at \(i=i_h\) to \(u\) through one clause.
We first show that
\[
             U_w\triangle U_{we}\subseteq B_{6R+2}(i).
\]
For \(h=0\) this follows from \(\dist(i,u)=2\). Otherwise set
\(T'=T\cup\{u\}\). We have \(\G_T\subseteq\G_{T'}\) and
\(C_T\subseteq C_{T'}\), so a previously unclean slot at a clause
meeting \(T\) cannot become clean. A slot \((a,j)\) that stays clean
has exactly the same tree before and after the extension, by the ball
description in Lemma~\ref{clean}. Thus any newly averaged variables
come from clauses in \(\cC(T')\setminus\cC(T)\), within \(2R\) of \(u\).

Conversely, an old tree can lose its clean status only if it contains
\(u\) or meets an incidence of \(\G_{T'}\setminus\G_T\). Otherwise
it still has one attachment edge and no protected vertex, so it is
pruned away as before. Both ends of every new incidence lie within
\(2R\) of \(u\). By the diameter bound each affected old tree lies
within \(2R+4R\) of \(u\). This proves the inclusion.

Consider a path in \(U_w\cup U_{we}\) starting in \(B_{6R+2}(i)\).
After leaving that ball for the last time the path stays in the
intersection, hence in one component of \(U_w\). Since each step has
incidence length two, the whole component meeting the ball lies in
\(B_{10R+4}(i)\subseteq B(i)\). The diameter bound also covers the
case of \(U_w\) alone. Lemma~\ref{moving} now applies.
\end{proof}

\subsection{The distribution in the clean trees}

Fix \(z=(\sigma^1,\sigma^2)\). For \(a\in\cC(T)\) and \(j\in S_a\)
write \(\mathcal T_{aj}\) for the corresponding clean tree and
\(\partial\mathcal T_{aj}\) for its frontier. For copy \(d=1,2\)
define the probability distribution on assignments of this tree by
\[
 \nu_{aj}^d(\tau)=\frac{1}{Z_{aj}^d}
   \ind\{\tau=\sigma^d\text{ on }\partial\mathcal T_{aj}\}
             \prod_{c\in\cC\cap V(\mathcal T_{aj})} W_c(\tau).
\]
Here \(Z_{aj}^d\) normalises the distribution. In particular the
clause \(a\) is absent. Set
\[
 b_{aj}^d=\nu_{aj}^d(\tau_j=s_{aj}),\qquad
 B_a^d=\prod_{j\in S_a}b_{aj}^d,\qquad
 h_a^d=-\log(1-\theta_aB_a^d),\qquad
 L_a^d=1-\theta_a B_a^d
              \prod_{i\in\partial a\setminus S_a}u_{ai}(\sigma_i^d).
\]
An empty product equals one.

\paragraph{Restoring the clauses through \(T\).}
Let \(\Xi_w^z\) be the distribution of a pair \(z'\) agreeing with
\(z\) off \(U_w\) obtained by sampling all tree interiors independently
from their respective \(\nu_{aj}^d\), independently also across copies.
By Lemma~\ref{clean} this is the conditional distribution with the
clauses in \(\cC(T)\) deleted. For \(a\in\cC(T)\) we have
\(\E_{\Xi_w^z}[K_a(z')]=L_a^1L_a^2\). The sets of interiors entering
different \(K_a\)'s are disjoint, so restoring the clauses gives
\[
 \Pi^{U_w,z}(z')=\Xi_w^z(z')
         \prod_{a\in\cC(T)}\frac{K_a(z')}{L_a^1L_a^2}.
\]
This distinction matters even when all exposed branches are trees,
since \(a\) couples its own clean slots.

For \(a\in\cC(T^-)\) let \(\overline N_a\) be obtained from
\eqref{used}--\eqref{unused} by replacing each clean indicator
\(u_{aj}(\sigma_j^d)\) by \(b_{aj}^d\) in \(q_{aj}\) and
\(\Delta_{aj}\). The auxiliary spins on \(T^-\) remain \((+1,-1)\)
in this numerator.

\begin{proposition}[Averaged coefficient]\label{average}
For \(h\ge1\), the coefficient \(J_w(z)=\Pi^{U_w,z}[I_w]\) satisfies
\begin{equation}\label{averageformula}
 J_w(z)=
  \frac{2^{-|T^-|}}{\prod_{y:\,\ell_y>0}(2\ell_y-1)!!}
  \E_{\rho_w}\!\left[\varepsilon_{i_h a_h}\prod_{a\in\cC(T^-)}
                         \frac{\overline N_a}{L_a^1L_a^2}\right],
\end{equation}
where \(\rho_w\) is the product distribution on orders in
Proposition~\ref{scalar}. In particular
\[
  |J_w(z)|\le 2^{-|T^-|}
          \exp\left(\sum_{a\in\cC(T^-)}(h_a^1+h_a^2)\right).
\]
\end{proposition}
\begin{proof}
Substitute the expression for \(\Pi^{U_w,z}\) into the average
of~\eqref{scalarformula}. For every \(a\in\cC(T^-)\) the factor
\(K_a(z')\) cancels the reciprocal in that formula. The factors
\(K_a(z')/(L_a^1L_a^2)\) for \(a\in\cC(T)\setminus\cC(T^-)\) have
mean one under \(\Xi_w^z\) and depend only on interiors unused by
the other factors. For fixed orders, \(N_a\) is affine in the two
indicators at each clean slot. Independence across slots under
\(\Xi_w^z\) gives precisely the substitution defining \(\overline N_a\).
Finally \(|\overline N_a|\le1\) by Proposition~\ref{scalar}, and
\(L_a^d\ge\ee^{-h_a^d}\).
\end{proof}

\subsection{Ordinary turns}

Most internal positions of a trail of small excess will contribute
one of two factors to~\eqref{averageformula}. We compute these factors
first. We will then isolate the positions where a return or an
additional connection prevents this calculation.

At a vertex with one prescribed pair, Lemma~\ref{moment} uses one
marker. For a finite set \(D\) of size \(m\), let \(\lambda_D\) be
the distribution of the subset \(B\) preceding the marker when \(D\)
and the marker are ordered uniformly. The size of \(B\) is uniform
on \(\{0,\ldots,m\}\) and, given its size, \(B\) is uniform. Thus
\[
 \E_{B\sim\lambda_D}[f(B)]=\frac1{m+1}\sum_{r=0}^m\binom mr^{-1}
                  \sum_{\substack{B\subseteq D\\ |B|=r}} f(B).
\]

\paragraph{Variable turns.}
Suppose \(i\) is visited once, internally, entering from \(a\)
and departing along \(b\). Set \(D=\{c\sim i:c\ne a,b\}\).
Suppose each \(c\in D\) is unused and has just \(i\) in the core.
Define \(d_c=1\) if \(s_{ci}=+1\), and \(d_c=2\) otherwise. With
the auxiliary spins \((+1,-1)\) at \(i\), only copy \(d_c\) falsifies
this literal. When \(c\in B\) we have \(\varepsilon_{ic}=+1\),
so~\eqref{unused} gives \(\overline N_c=\ee^{-h_c^{d_c}}\).
When \(c\notin B\) the copies exchange roles. Neither prescribed
incidence uses a sign from this order. Hence the contribution from
these side clauses is
\begin{equation}\label{F}
 F_{aib}=\E_{B\sim\lambda_D}\!\left[
    \prod_{c\in B}\frac{\ee^{-h_c^{d_c}}}{L_c^1L_c^2}
    \prod_{c\in D\setminus B}\frac{\ee^{-h_c^{3-d_c}}}{L_c^1L_c^2}
                       \right].
\end{equation}
We count the factor \(1/2\) for fixing the auxiliary disagreement
separately. For copy \(d=1,2\), the log-odds of \(-1\) against \(+1\)
at \(i\) from its side clauses are
\(\Lambda_i^d=\sum_{c\in D}s_{ci}h_c^d\).

To see the cancellation in~\eqref{F}, suppose first that the two
copies give \(h_c^1=h_c^2=h_c\) at every side clause. The order
then has no effect, and
\[
  \log F_{aib}=\frac{\sigma_i^1+\sigma_i^2}{2}
                    \sum_{c\in D}s_{ci}h_c .
\]
Thus opposite literal signs can cancel even when the sum of the
\(h_c\)'s is large. For different boundaries we still need the
linear terms to form signed sums. The next bound shows that the
additional cost is only quadratic in the differences between the
two copies.

\begin{lemma}[Variable turn]\label{lem:variable-turn}
For the factor~\eqref{F},
\begin{equation}\label{Fbound}
  |\log F_{aib}|\le |\Lambda_i^1|+|\Lambda_i^2|
           +\tfrac18\sum_{c\in D}(h_c^1-h_c^2)^2.
\end{equation}
\end{lemma}
\begin{proof}
The events \(c\in B\) need not be independent. To make the
choices conditionally independent, give the marker and all clauses in
\(D\) independent uniform labels in \([0,1]\). Sorting by these labels
gives a uniform order. Given the label \(p\) of the marker, the
indicators \(\ind\{c\in B\}\) are independent Bernoulli variables of
parameter \(p\). Consequently
\[
 F_{aib}=\int_0^1 G(p)\,dp,\qquad
 G(p)=\prod_{c\in D}
 \frac{p\ee^{-h_c^{d_c}}+(1-p)\ee^{-h_c^{3-d_c}}}{L_c^1L_c^2}.
\]
The same \(p\) occurs in every factor, which lets us collect the
linear terms before taking absolute values.

For \(x,y\in\mathbb R\), the second derivative of
\(t\mapsto\log(p\ee^{-tx}+(1-p)\ee^{-ty})\) is the variance of a
random variable taking values \(x,y\). It lies in \([0,(x-y)^2/4]\).
Taylor's formula at zero therefore gives
\[
 0\le\log(p\ee^{-x}+(1-p)\ee^{-y})+px+(1-p)y
 \le (x-y)^2/8 .
\]
Apply this with \(x=h_c^{d_c}\), \(y=h_c^{3-d_c}\).
Since \(-\log L_c^d=(1+s_{ci}\sigma_i^d)h_c^d/2\), we obtain
\[
 \log G(p)=\tfrac12\sum_{d=1}^2
  \big(\sigma_i^d-(-1)^{d+1}(2p-1)\big)\Lambda_i^d+R(p),
 \qquad 0\le R(p)\le\tfrac18\sum_{c\in D}(h_c^1-h_c^2)^2.
\]
Each coefficient of \(\Lambda_i^d\) has modulus at most one. If
\(K\) denotes the right-hand side of~\eqref{Fbound}, then
\(\ee^{-K}\le G(p)\le\ee^K\) for every \(p\). The same bounds hold
for its average.
\end{proof}

\paragraph{Clause turns.}
Suppose a nondistinguished clause \(a\) occurs once, with incoming
and outgoing variables \(i,j\in T^-\) as its only neighbours in the
core. Its prescribed factors are \(s_{ai}/2,s_{aj}/2\). Set
\(D=\partial a\setminus\{i,j\}\). For \(u\in D\) the variable end
has sign one, so the factor in~\eqref{used} is \(b_{au}^1\) before
the marker at \(a\) and \(b_{au}^2\) afterwards. Including the
factor \(1/2\) separated from the variable turn gives
\begin{equation}\label{C}
 C_{iaj}=-\frac{\theta_a s_{ai}s_{aj}}{4L_a^1L_a^2}
   \E_{B\sim\lambda_D}\!\left[\prod_{u\in B}b_{au}^1
                  \prod_{u\in D\setminus B}b_{au}^2\right].
\end{equation}
In particular the sign of a nonzero clause factor is
\(-s_{ai}s_{aj}\), irrespective of the boundary. If
\(|b_{au}^d-1/2|\le\epsilon\le1/(10k)\) for all these \(u,d\), then
\begin{equation}\label{Cbound}
   |2^k C_{iaj}+\theta_a s_{ai}s_{aj}|\le C(k\epsilon+2^{-k})
\end{equation}
for an absolute constant \(C\). Indeed, each product differs from
\(2^{-(k-2)}\) by a relative \(O(k\epsilon)\). Also
\(L_a^d\ge1-(1/2+\epsilon)^{k-2}\ge0.46\) for \(k\ge3\),
so \(1/L_a^d=1+O(2^{-k})\). For arbitrary boundary conditions,
\eqref{C} and~\eqref{F} give
\[
  |C_{iaj}|\le \tfrac14\exp(h_a^1+h_a^2),\qquad
  |F_{aib}|\le\exp\Big(\sum_{c\sim i,\ c\ne a,b}(h_c^1+h_c^2)\Big).
\]

Both factors can be defined from the turn alone for a fixed graph,
pair \(z\) and clause parameters. For each required slot \((c,u)\),
remove clause \(c\) and use the forward tree of incidence radius
\(2(R-1)\) at \(u\), with frontier fixed by the respective copy.
If a required neighbourhood is not a tree or two such trees overlap
within one turn, use the reference value of Section~\ref{sec:sat-spectral}.
These cases never occur at the singleton turns identified below.

\subsection{Which turns must be treated together}

Recall that \(\gamma=(i_0,a_1,i_1,\ldots,a_h,i_h)\) omits the
initial incidence \((a_0,i_0)\). For the rest of the section we allow
any such incidence trail \(\gamma\), setting \(J_w=0\) if \(\gamma\)
uses \((a_0,i_0)\). Index the vertices along \(\gamma\) by positions
\(p=0,\ldots,2h\), writing \(x_p\) for the vertex at \(p\). The
\emph{record} at \(p\) gives \(x_p\) and its immediate predecessor and
successor when present, with the additional datum \(a_0\) at position
zero. We will group positions so that each group factor can be
computed from the records of that group alone.

\paragraph{An extra clause joining two turns.}
Even if \(\gamma\) visits every vertex just once, an unused clause
\(c\) can meet two variables \(i,j\) far apart along the trail.
Suppose both are internal and the other \(k-2\) slots of \(c\)
are clean with falsification probability \(1/2\) in each copy.
Then~\eqref{unused} gives
\[
  \overline N_c
     =1-\theta_c\,2^{-(k-2)}
        \ind\{s_{ci}\varepsilon_{ic}=s_{cj}\varepsilon_{jc}\}.
\]
The two orders at \(i\) and \(j\) enter the same factor. We group
these turns together, leaving the ordinary turns between them
available for the cancellation argument. A similar dependence can
arise when branches from two turns meet farther out.

\begin{definition}[Links and groups]\label{links}
An incidence at \(x_p\) is free at \(p\) if neither the preceding nor
the following step of \(\gamma\) uses it at that position. Set
\(\delta_p=0\) at a variable and \(\delta_p=1\) at a clause.
Link two positions \(p,q\) if they are distinct visits to the same
vertex, or if a nonbacktracking walk from \(x_p\) to \(x_q\), leaving
and arriving along free incidences at these positions, has length
satisfying
\begin{equation}\label{linklen}
       1\le\operatorname{length}\le4R-\delta_p-\delta_q .
\end{equation}
The second test allows \(p=q\). For a closed walk we do not compare
its last and first edges. Write \(\cL(\gamma)\) for the link set.

Initially select positions \(0,2h\) and both ends of every link.
Enlarge the selection by adding the positions within two steps along
\(\gamma\) of an initially selected position. Join the ends of each
link, and join any consecutive positions both in the enlarged selection.
Let \(\cQ\) be the partition into connected components, called groups.
The positions outside the enlarged selection form singleton groups.
\end{definition}

\begin{lemma}[Number of exceptional turns]\label{count}
There are at most \(5(4K+2)\) positions in the enlarged selection
and at most \((4K+2)^2\) links. In particular only \(O(1+K)\)
positions belong to nonsingleton groups.
\end{lemma}
\begin{proof}
Each arrival at a previously visited vertex uses a different edge
outside the tree of first arrivals of \(\gamma\). Thus there are
at most \(K\) returns and at most \(2K\) positions visiting repeated
vertices.

Every linking walk lies in \(\G_T\). Indeed its endpoints have
distances \(\delta_p,\delta_q\) from \(T\). By~\eqref{linklen} the
smaller of the distance bounds obtained by following the walk from
either end is at most \(2R\) at every vertex. No two vertices at
distance \(2R\) are adjacent, since they are variables. A free edge
outside \(C_T\) would enter a tree attached at just this edge, so a
nonbacktracking walk starting with it could not return to the core.
Hence an internal position visited once and belonging to a link
has degree at least three in \(C_T\). Lemma~\ref{clean} gives at
most \(2K\) such positions. Including the two endpoints gives at
most \(4K+2\) initially selected positions. Each contributes at most
five positions after enlargement.
\end{proof}

\subsection{Recovering each group from its own records}

Two trails with the same records on a group \(J\) must give that
group the same factor if we are to sum over trails using a matrix.
The difficulty is that we identified the clean trees by pruning
a graph exposed from the entire trail. We show that the links tell
us exactly how much of this exploration has to be repeated locally.

Delete the edges of \(\gamma\) from \(G\), keeping all vertices.
For each position \(p\), let \(G_p^\circ\) be the subgraph exposed
from \(x_p\) in this reduced graph up to distance \(2R-\delta_p\).
As before we include the root and all edges with at least one endpoint
strictly inside the radius, together with their endpoints. Define
\(G_J^\circ=\bigcup_{p\in J}G_p^\circ\) for each group \(J\).
The choice of radius makes the sum of any two radii equal to the
length bound in~\eqref{linklen}.

\begin{lemma}[Local reconstruction]\label{lem:group-recovery}
The graphs \(G_J^\circ\) partition the vertices and the off-trail
edges of \(\G_T\). For fixed \(G\) and \(R\), the records in \(J\)
determine \(G_J^\circ\), the distances from \(T\) on this part,
and the restriction of \(C_T\) to it. At each position outside the
initial selection, the core contains exactly its two trail incidences.
\end{lemma}
\begin{proof}
\emph{Coverage.}
Every edge of \(G_p^\circ\) lies in \(\G_T\) since
\(\dist(x_p,T)=\delta_p\). Conversely, let \(xy\) be an off-trail edge
of \(\G_T\) with \(\dist(x,T)<2R\). On a shortest path from \(T\) to
\(x\), let \(x_p\) be the last vertex on \(\gamma\). The remaining
path uses no edge of \(\gamma\) and has length
\(\dist(x,T)-\delta_p\). Hence \(G_p^\circ\) contains \(xy\).
The same argument for a vertex \(x\) at distance at most \(2R\)
shows that its distance from \(T\) is the minimum over the covering
balls of the distance from their root plus its \(\delta_p\).

\emph{Separation.}
If the balls at two distinct positions \(p,q\) intersect, their
roots either coincide or are joined in the reduced graph by a shortest
path of length at most \(4R-\delta_p-\delta_q\). The path leaves and
arrives along free incidences. In either case \(p,q\) are linked.
Thus parts from distinct groups are vertex-disjoint.

\emph{Recovery.}
To explore the balls for \(J\), it suffices to delete just the trail
edges in its records. If an exploration would traverse another trail
edge, consider the first such edge on an exploration path. Before
crossing it we would already have reached a trail vertex outside
\(J\) without using any trail edge. Its own ball would therefore
intersect a ball for \(J\), contradicting separation. This recovers
the part and its distances. For pruning, count each deleted trail
edge as a half-edge at each of its ends in the part. Both endpoints
survive by Lemma~\ref{clean}, so these local degree counts give the
same pruning as in \(\G_T\).

\emph{Unselected positions.}
If \(p\) was not initially selected, its ball meets no other ball.
It is also a tree. Otherwise take a breadth-first tree and an edge
outside it. Follow the tree from \(x_p\) to one endpoint, cross the
edge and follow the tree back from the other endpoint. This walk is
nonbacktracking, uses free end incidences and has length at most
\(2(2R-\delta_p)\), since one endpoint is strictly inside the radius.
It would link \(p\) to itself. Thus the ball consists only of trees
attached to \(x_p\), with no other trail vertex or connection to
another ball. They are pruned away, leaving just the two trail
incidences at \(x_p\).
\end{proof}

\begin{proposition}[Factorisation over groups]\label{fact}
For \(h\ge1\) the coefficient of \(w=(a_0,\gamma)\) factors as
\begin{equation}\label{factored}
             J_w=\tfrac12\prod_{J\in\cQ}\Psi_J .
\end{equation}
For fixed graph, signs, \(z\), clause parameters and \(R\), each factor
is a function of its own records, by the same rule for all trails.
At a singleton variable or clause these factors are \(F_{aib}\)
and \(C_{iaj}\), respectively, from~\eqref{F} and~\eqref{C}.
The clauses of \(\cC(T^-)\) can be assigned to groups in disjoint
sets \(\cD_J\) so that
\begin{equation}\label{special}
   |\Psi_J|\le
       2^{|J|}\exp\left(\sum_{a\in\cD_J}(h_a^1+h_a^2)\right).
\end{equation}
A singleton variable receives its side clauses and a singleton clause
receives itself. In particular every clause assigned to a nonsingleton
group either occurs at a nonsingleton position or meets a variable
at such a position. There are \(O(1+K)\) such positions.
\end{proposition}
\begin{proof}
\emph{Assigning the clauses.}
Call an edge of \(\gamma\) with ends in distinct groups a cut.
Each cut has both ends outside the initial selection, and neither
end is adjacent along \(\gamma\) to an endpoint of the trail.
Indeed every position within two steps of an initially selected
position belongs to its group. By Lemma~\ref{lem:group-recovery}
both ends of a cut are visited once and have only their two trail
incidences in the core. In particular its variable belongs to \(T^-\).

Assign each \(a\in\cC(T^-)\) to the unique group \(J\) whose part
\(G_J^\circ\) contains \(a\), and call the resulting set \(\cD_J\).
For a clause on \(\gamma\) its record gives its two trail neighbours
at each visit. Off-trail incidences lie entirely in one part.
Consequently we can tell within a part which clauses meet \(T^-\),
including when the last variable has occurred before. We can also
recover the clean slots and the corresponding distributions
\(\nu_{aj}^d\), by the reconstruction of the core and distances in
Lemma~\ref{lem:group-recovery}.

\emph{Which orders enter a factor?}
For a valid prefix, \((a_0,i_0)\) is an off-trail incidence. Thus
\(a_0\) belongs to the part containing \(i_0\), even if it is also
visited later. At a cut \((a,i)\), the actual spins in \(L_a^1L_a^2\)
are known from \(z\) and the label \(i\) in the clause record.
In~\eqref{used} the prescribed factor is \(s_{ai}/2\) since
\(i\in T^-\). The incidence is prescribed at both ends, so it uses
no sign from either order. The terminal sign \(\varepsilon_{i_h a_h}\)
is one or is given by the order at \(i_h\), all of whose visits
belong to one group. Thus no random order is needed by two groups.

\emph{The local factor.}
Write \(v_J,c_J\) for the numbers of variable and clause positions
in \(J\), counting visits, and \(t_J=|T^-\cap V(G_J^\circ)|\) for
the number of distinct departed variables there. Let \(\rho_{w,J}\)
be the marginal of \(\rho_w\) on the orders in this part and set
\(e_J=\varepsilon_{i_h a_h}\) for the terminal group, \(e_J=1\)
otherwise. Define
\[
 \Psi_J=
 \frac{2^{v_J-c_J-t_J}}
      {\displaystyle\prod_{y\in V(G_J^\circ):\,\ell_y>0}(2\ell_y-1)!!}
 \E_{\rho_{w,J}}\!\left[e_J\prod_{a\in\cD_J}
                  \frac{\overline N_a}{L_a^1L_a^2}\right].
\]
The records determine all prescribed pairs at vertices in this part.
The orders in distinct parts are independent under \(\rho_w\).
Since \(\sum_J t_J=|T^-|\) and \(\sum_J(v_J-c_J)=1\),
multiplication gives~\eqref{factored} by~\eqref{averageformula}.
The bounds \(|\overline N_a|\le1\) and \(L_a^d\ge\ee^{-h_a^d}\)
give~\eqref{special}.

At a singleton variable the side clauses are unused, with no other
core neighbour, and \(v_J=t_J=1\), so the factor is~\eqref{F}.
At a singleton clause both trail neighbours belong to \(T^-\),
the other slots are clean, and \(c_J=1\) supplies the \(1/2\)
in~\eqref{C}. Every off-trail clause in \(\cD_J\) meets a variable
of its own group. This proves the assignment claim, and the count
follows from Lemma~\ref{count}.

Finally, if \(\gamma\) uses \((a_0,i_0)\), the records at the visits
to \(i_0\) detect this, all in one group. Set that group's factor to
zero. The neighbouring visit to \(a_0\) lies in the same group by
enlargement, as do all other visits to \(a_0\) by the link rule.
All other groups thus apply the same rules as before.
This implements the zero convention using only local records.
\end{proof}

\section{Cancellation along trails}\label{sec:sat-spectral}

By Proposition~\ref{fact}, the coefficient of a trail is a product
of local factors, up to a factor of \(1/2\). At an ordinary clause
turn \((i,a,j)\), the factor in~\eqref{C} has sign determined by
\(-s_{ai}s_{aj}\). We exploit cancellation between these signs when
summing over trails. The magnitudes can themselves depend on the
signs, through both the formula and the boundary assignments. We
therefore prove a matrix estimate that holds simultaneously for
all choices of the magnitudes satisfying the locality condition
of Proposition~\ref{fact}.

\subsection{The cost of a trail and the matrix estimate}\label{sec:trail-estimate}

Let \(k\) be sufficiently large and fixed. Assume
\(\alpha k\le 2\cdot 2^k\log k\). Sample \(\rPhi\sim\mathbb P_{n,m}\) with
\(m=\lfloor\alpha n\rfloor\)
independent clauses, each on a uniform \(k\)-subset of \([n]\), with
independent uniform falsifying signs \(s_{ai}\in\{-1,1\}\).
We work in the incidence graph of a prefix of \(m'\le m\) clauses.
Allow any \(1\ge\theta_1\ge\cdots\ge\theta_{m'}\ge0\), as in the
annealing schedule. The degree \(d_i\) of variable \(i\) always refers
to this prefix. Define
\[
 d_0=\lceil4\cdot 2^k\log k\rceil,\qquad
 P_i=\ind\{d_i\le d_0\},\qquad \eta=2^{-k/3}.
\]
Our reference values for ordinary variable and clause turns are
\(P_i\) and \(-2^{-k}\theta_a s_{ai}s_{aj}\), respectively.

Even at these reference values, summing absolute values would
lose too much. Arrive at a variable \(i\) of degree \(1+2^k\),
with \(\theta_a=1\) at each incident clause. There are \(2^k\)
choices for the next clause and \(k-1\) choices for the next
variable. Each continuation has weight of modulus \(2^{-k}\),
so the sum of absolute weights for just one move is \(k-1\).

Fix a constant \(L>0\), an integer \(2\le R=O_k(\log\log n)\) and a
cap \(1\le M\le (L/2)\log n\) on the number of moves. Recall that
\[
 w=(a_0,\gamma),\qquad
 \gamma=(i_0,a_1,i_1,\ldots,a_h,i_h),\qquad \ell=2h
\]
starts at the incidence \((a_0,i_0)\). A valid \(w\) uses no incidence
twice, even in opposite directions, counting the initial incidence.
The length \(\ell\) counts only the incidences of \(\gamma\).
Vertices may repeat. Use the groups \(\cQ\) of Definition~\ref{links}
with parameter \(R\). In particular all visits to one vertex belong
to the same group.

For each group \(J\) allow a scalar \(\Psi_J\) that depends only on
the records of its positions, by the same rule for all trails.
The rule may depend on the entire signed formula, the parameters,
and any fixed pair of assignments. A record specifies the vertex,
its immediate predecessor and successor when present, and \(a_0\)
at position zero. At a singleton the rule uses just the turn,
with values denoted by \(F_{aib}\) at a variable and \(C_{iaj}\) at
a clause. The application uses~\eqref{F} and~\eqref{C}.

For \(y\ge0\) define \([y]=\lceil\log_2\max(1,y)\rceil\).
Give each group the following nonnegative integer cost.
\begin{align}
 w_{aib}^{\rm v}&=
 \big[\eta^{-1}\max(1,d_i/d_0)|F_{aib}-P_i|\big],
       &&\text{singleton variable},\nonumber\\
 w_{iaj}^{\rm c}&=
 \big[\eta^{-1}|2^k C_{iaj}+\theta_a s_{ai}s_{aj}|\big],
       &&\text{singleton clause},\nonumber\\
 w_J&=\big[|\Psi_J|\big], && |J|\ge2.
 \label{eq:sat-turn-cost}
\end{align}
Thus a singleton costs zero when its deviation from the reference
value is sufficiently small. The factor \(d_i/d_0\) at high degrees
controls the sum of the deviations over all exits from \(i\).
Write \(W(w)\) for the sum of the costs over the groups of \(w\).
For a starting clause \(a\) set
\begin{equation}\label{eq:sat-excess}
 D_a=(\log 2)\max_{w:\,a_0=a,\ 1\le h\le M}\big(W(w)-kh/50\big)_+ .
\end{equation}
The maximum includes all valid trails, even those with coefficient
zero, and is zero for an empty family. The allowance \(kh/50=k\ell/100\)
uses part of the exponential decay in the length of the trail.

Define the matrix of trail sums by
\[
 \mathsf B_h\big((a_0,i_0),(a_h,i_h)\big)=
     \sum_w\prod_{J\in\cQ}\Psi_J ,
\]
where the sum is over valid trails with \(h\) moves and the indicated
initial and final incidences. We also use \(\mathsf B_h\) with finer column
labels \((i_{h-1},a_h,i_h)\), fixing the last move in the sum.
All matrix norms in this section are Euclidean operator norms.

\begin{theorem}[\prooflink{thm:sat-trail-cancel}{Cancellation along trails}]\label{thm:sat-trail-cancel}
With high probability over the signed formula, simultaneously for
all prefixes, parameters and factors above and all
\(1\le h\le M\le (L/2)\log n\), for either choice of column labels,
\[
 \big\|\operatorname{diag}_{(a,i)}(\exp(-D_a))\mathsf B_h\big\|
 \le n^{o(1)}2^{-k\ell/32}=n^{o(1)}2^{-kh/16}.
\]
For \(R=\lceil\log\log n\rceil\), the factor \(n^{o(1)}\) can be
taken to be \((\log n)^{Ck}\) for an absolute constant \(C\), for
all sufficiently large \(n\) depending on \(k,L\).
\end{theorem}

For a set of starting clauses \(S\), let \(\mathbf 1_S\) indicate
the rows \((a,i)\) with \(a\in S\). Apply the transpose of the
weighted matrix to the vector with entries
\(\exp(D_a)\ind\{a\in S\}\). This gives
\begin{equation}\label{eq:sat-weighted-current}
 \|\mathsf B_h^{\mathsf T}\mathbf 1_S\|_2
       \le n^{o(1)}2^{-kh/16}
           \left(k\sum_{a\in S}\exp(2D_a)\right)^{1/2},
\end{equation}
with the same quantitative prefactor. In particular, with the finer
columns and the factors in~\eqref{factored}, the vector of sums over
trails ending in each move is
\(c_h=\tfrac12 \mathsf B_h^{\mathsf T}\mathbf 1_{\cC_*}\), where
\(\cC_*\) is the active batch. Thus we need to control the sum of
the row weights \(\exp(2D_a)\) over that batch.

\subsection{Proof of the covariance inequality}\label{sec:combine}

Return to step \(t\) of the algorithm. We now use the factors of
Proposition~\ref{fact} at a pair of assignments
\(z=(\sigma^1,\sigma^2)\) with distribution
\(\Pi=\mu_t\otimes\mu_t\), conditional on the prefix \(\Phi_t\).
Recall that \(\cC_*=\cC_{*,t}\) is the active batch. Define
\[
            \mathcal V(z)=\sum_{a\in\cC_*}\exp(2D_a(z)),
\]
using the costs in~\eqref{eq:sat-turn-cost} and the maximum
in~\eqref{eq:sat-excess} up to \(M\) moves. By~\eqref{eq:sat-weighted-current} the cost of summing over starting
clauses is proportional to \(\sqrt{\mathcal V}\). For typical pairs
we need this to be at most \(\sqrt n\) times a power of \(\log n\).
For the exceptional pairs it suffices to have a polynomial bound on
\(\Pi[\mathcal V]\) and a sufficiently small probability of exception,
by Cauchy--Schwarz. This explains the two estimates below.
Section~\ref{sec:paths} proves them using Sections~\ref{sec:fixed}
and~\ref{sec:boundary}.

\begin{proposition}[\prooflink{prop:super-rows}{Sum of row weights}]\label{prop:super-rows}
Assume~\eqref{eq:input} and take \(k\) sufficiently large. For arbitrary fixed \(\Lambda\ge1000\) and \(B\ge100\), set
\(M=\lceil\Lambda(\log n)/k\rceil\).
With high probability over the formula, simultaneously at all steps of
a deterministic schedule as in Section~\ref{sec:batchais} with at most
\(n^3\) updates per batch,
\begin{equation}\label{eq:paths-goal}
 \Pi[\mathcal V]\le n^7,\qquad
 \Pi\big(\mathcal V>n(\log n)^k\big)\le n^{-B}.
\end{equation}
The required lower bound on \(k\) is independent of \(\Lambda,B\).
\end{proposition}

\begin{proof}[Proof of Theorem~\ref{thm:cov}]\proofstart{thm:cov}
Fix \(b>0\). We prove~\eqref{eq:batchgradient} with error coefficient
\(n^{-b}\), keeping the lower bound on \(k\), the update radius and the
schedule independent of \(b\). Set
\[
 \Lambda=1000(b+1),\qquad B=100(b+1),\qquad
 M=\lceil\Lambda(\log n)/k\rceil,\qquad L=3\Lambda/k .
\]
Then \(M\le (L/2)\log n\) for large \(n\), and the number of steps
per batch is at most \(n^3\). Work throughout on the common event of
Theorem~\ref{thm:sat-trail-cancel}, Proposition~\ref{prop:super-rows}
and Lemma~\ref{lem:sat-radius}. Fix any step \(t\) and abbreviate
\(\mu=\mu_t\), \(H=H_t\) and \(\nabla=\nabla_t\).

\emph{Bounds at a fixed pair.}
Recall from~\eqref{divergence} that \(g\) is the initial vector
\((A_i)_i\) corrected by the differences between the outgoing and
incoming sums of the vectors \(c_1,\ldots,c_M\). The coordinate
\(c_h(e)\) sums the contributions of all trails ending in the ordered
move \(e\). Substituting \(S=\cC_*\) in~\eqref{eq:sat-weighted-current}
gives
\[
  \|c_h(z)\|_2\le(\log n)^{O(k)}2^{-kh/16}\sqrt{\mathcal V(z)} .
\]
Each variable has at most \((k-1)\log n\) incoming or outgoing moves.
By Cauchy--Schwarz, either summation operator has norm at most
\(\sqrt{(k-1)\log n}\). Also, by Lemma~\ref{first},
\[
  \sum_i A_i^2\le\log n\sum_{a\in\cC_*}\sum_{i\in\partial a} A_{a,i}^2
  \le k\log n\,|\cC_*|\le k\log n\,\mathcal V .
\]
Summing the geometric series over \(h\) now gives
\(\|g(z)\|_2\le(\log n)^{O(k)}\sqrt{\mathcal V(z)}\).
The constants in the logarithmic exponents are absolute, including
their independence of \(b\).

\emph{Averaging over the pair.}
The covariance bound~\eqref{energy} in Proposition~\ref{prop:trail-cov}
applies by Lemmas~\ref{moving} and~\ref{move}. It gives
\[
 |\Cov_\mu(H,f)|\le
 \Pi[\|g(z)\|_2\,|\nabla f|(\sigma^1)]
   +(f_{\max}-f_{\min})\sum_e\Pi[|c_M(e)|] .
\]
On \(E^c=\{\mathcal V\le n(\log n)^k\}\), the bound on \(\|g\|_2\)
is at most \(A_{\rm cov}=\sqrt n(\log n)^{k^2/4}\) for large \(k\). The first
marginal of \(\Pi\) is \(\mu\), so this part contributes at most
\(A_{\rm cov}\mu[|\nabla f|]\). On \(E\) use
\(|\nabla f|\le\sqrt n(f_{\max}-f_{\min})\) and
\(\Pi[\ind_E\sqrt{\mathcal V}]\le\sqrt{\Pi(E)\Pi[\mathcal V]}\).
For the terminal term use Cauchy--Schwarz over the \(O_k(n)\) moves.
The combined coefficient of the range is at most
\[
 \sqrt n(\log n)^{O(k)}\sqrt{\Pi[\mathcal V]}
       \left(\sqrt{\Pi(E)}+2^{-kM/16}\right)
 \le n^{4+o(1)}\left(n^{-B/2}+n^{-\Lambda(\log 2)/16}\right)
 \le n^{-b}
\]
by~\eqref{eq:paths-goal}. All bounds hold simultaneously for every
step and every \(f\). For each integer \(b\ge1\) choose thresholds
\(n_b\) strictly increasing so that the probability of failure is
at most \(1/b\) for \(n\ge n_b\). Taking the largest such \(b\) for
each \(n\) gives the common \(n^{-\omega(1)}\) error claimed.
\end{proof}

\subsection{Reducing to bounded coefficients}\label{sec:trail-circle}

We now prove Theorem~\ref{thm:sat-trail-cancel}. A few large factors
can spoil a uniform perturbation estimate, and their locations can
depend on the signs. Each unit of cost in~\eqref{eq:sat-turn-cost}
allows us to halve the deviation of a factor from its reference
value. We encode these halvings in a single polynomial, so that we
can undo them \emph{after} summing over trails. The price in each
row will depend only on the largest total cost of one trail starting
there. First we state the estimate for the reduced factors, which
may be complex.

\begin{proposition}[\prooflink{prop:sat-bounded}{Bounded factors}]\label{prop:sat-bounded}
Under the assumptions of Theorem~\ref{thm:sat-trail-cancel}, suppose
that
\begin{equation}\label{eq:sat-close}
 \begin{split}
 |F_{aib}-P_i|&\le\eta\min(1,d_0/d_i),\\
 |2^k C_{iaj}+\theta_a s_{ai}s_{aj}|&\le\eta,\\
 |\Psi_J|&\le1\qquad (|J|\ge2).
 \end{split}
\end{equation}
With high probability over the formula, simultaneously for all these
choices and both types of columns,
\[
                 \|\mathsf B_h\|\le n^{o(1)}2^{-k\ell/16}.
\]
For \(R=\lceil\log\log n\rceil\) and
\(\ell\le0.02(\log n)/k\), the factor \(n^{o(1)}\) can be taken
to be \((\log n)^{Ck}\) with \(C\) absolute.
\end{proposition}

\begin{proof}[Proof of Theorem~\ref{thm:sat-trail-cancel} given Proposition~\ref{prop:sat-bounded}]\proofstart{thm:sat-trail-cancel}
Fix a formula on the event in the proposition, a prefix and \(h\).
For a factor \(f\) with cost \(w_f\), let \(f_0\) be its reference
value at a singleton and zero at a larger group. Replace \(f\) by
\[
                        f(x)=f_0+(f-f_0)(x/2)^{w_f}.
\]
Write \(\mathsf B(x)\) for the matrix of the resulting trail sums. At \(x=2\)
we recover \(\mathsf B_h\). For every \(|x|=1\), the modified factors
satisfy~\eqref{eq:sat-close} by construction, and they still use
only the records of their own groups. Hence the proposition
bounds \(\sup_{|x|=1}\|\mathsf B(x)\|\).

The polynomial for trail \(w\) has degree at most \(W(w)\).
By~\eqref{eq:sat-excess} every entry in row \((a,i)\) of \(\mathsf B(x)\)
therefore has degree at most
\(d_a^\star=\lfloor k\ell/100+D_a/\log 2\rfloor\).
Reverse the polynomials separately in each row by defining
\[
           \widetilde{\mathsf B}(x)=\operatorname{diag}_{(a,i)}
                           (x^{d_a^\star}) \mathsf B(1/x).
\]
This is a polynomial matrix, and the diagonal factor is unitary
on the unit circle. For unit vectors \(u,v\) apply the maximum
modulus principle to \(u^*\widetilde{\mathsf B}(x)v\) at \(x=1/2\), then take
the supremum over \(u,v\). Since \(2^{d_a^\star}\exp(-D_a)\le
2^{k\ell/100}\), we obtain
\[
 \big\|\operatorname{diag}_{(a,i)}(\exp(-D_a))\mathsf B_h\big\|
 \le 2^{k\ell/100}\|\widetilde{\mathsf B}(1/2)\|
 \le 2^{k\ell/100}\sup_{|x|=1}\|\mathsf B(x)\|
 \le n^{o(1)}2^{-k\ell(1/16-1/100)} .
\]
The exponent \(1/16-1/100\) exceeds \(1/32\). For
\(\ell>0.02(\log n)/k\) this difference absorbs the entire factor
\(n^{o(1)}\). For shorter trails we have the quantitative bound
of the proposition. This also explains why the degree calculation
must use the actual groups of each trail, before expanding any
of the link conditions.
\end{proof}

We prove Proposition~\ref{prop:sat-bounded} in three steps. First we
sum over all nonbacktracking walks using ordinary turns. We then
exclude walks that repeat an incidence. Finally we restore the
factors at the groups of exceptional positions.

\subsection{Cancellation for ordinary turns}\label{sec:ordinary-cancel}

The sampled boundary can depend on all the signs. Conditioning
on the turn weights could therefore destroy independence of the
signs. We first sum the sign products alone, uniformly over prefixes.
The perturbation argument will then work for all admissible
coefficients on the same formula.
For \(i\ne j\) define the symmetric matrix
\[
 \mathsf A(\theta)_{ij}
  =\sum_{a\le m':\, i,j\in\partial a}\theta_a s_{ai}s_{aj},
 \qquad \mathsf A(\theta)_{ii}=0 .
\]
Let \(\mathsf D=\operatorname{diag}_i(P_i)\) be the projection onto
the variables of degree at most \(d_0\) in the prefix.

\begin{lemma}[Signed incidences]\label{lem:sat-signed}
With high probability under \(\mathbb P_{n,m}\), simultaneously for
every prefix and every nonincreasing choice of the parameters,
\[
           \|\mathsf D\mathsf A(\theta)\mathsf D\|
               \le C k^2\sqrt{d_0}\log d_0
\]
for an absolute constant \(C\).
\end{lemma}

\begin{proof}
\emph{Sums over rectangles.}
Write \(\E\) for expectation under \(\mathbb P_{n,m}\).
First take unit parameters and write \(\mathsf A\) for the
corresponding matrix. Fix nonempty sets \(S,T\) of sizes
\(s\le z\), interchanging the sets if necessary. The sum of
\(\mathsf A/k^2\) over \(S\times T\) is a sum of independent variables
\[
 X_a=k^{-2}\sum_{\substack{i\in S\cap\partial a,\ j\in T\cap\partial a\\i\ne j}}
                       s_{ai}s_{aj},\qquad 1\le a\le m' .
\]
Each \(X_a\) is centred conditional on \(\partial a\). If the sum
contains \(N_{a,S,T}\) ordered pairs, then
\(|X_a|\le N_{a,S,T}/k^2\le1\). Each pair of distinct variables
belongs to \(\partial a\) with probability \(k(k-1)/(n(n-1))\), so
\[
  \E X_a^2\le \E N_{a,S,T}/k^2\le sz/(n(n-1)),\qquad
  \nu=\sum_{a\le m'}\E X_a^2\le d_0sz/n.
\]

For \(t\ge0\), expanding the exponential and using \(|X_a|\le1\)
gives \(\E\exp(tX_a)\le\exp((\ee^t-1-t)\E X_a^2)\), and likewise
for \(-X_a\). For \(\nu>0\) take \(t=\log(1+u/\nu)\) in the
exponential bound on each tail. Using
\((1+y)\log(1+y)-y\ge(y/2)\log(1+y)\) for \(y\ge0\) gives
\[
 \mathbb P_{n,m}\Big(\Big|\sum_{a\le m'}X_a\Big|\ge u\Big)
       \le 2\exp\big(-\tfrac12u\log(1+u/\nu)\big)\qquad (u>0).
\]
For \(\nu=0\) the sum vanishes. If \(z\le d_0s\), set
\(b=\sqrt{d_0s/z}\ge1\) and \(u=20bz=20\sqrt{d_0sz}\).
Since \(b\log(1+20n/(bz))\ge\log(1+20n/z)\), the probability
is at most \(2\exp(-10z\log(\ee n/z))\).
There are at most \(\exp(2z\log(\ee n/z))\) pairs of sets of
these sizes. A union bound over sizes and the \(m+1\) prefixes
has error \(o(1)\), since \(z\log(\ee n/z)\ge\log(\ee n)\).

Now restrict to variables retained by \(\mathsf D\). The preceding
estimate applies to every pair of retained sets in this size range,
even though the retained variables depend on the formula. Each
retained variable occurs in at most \(d_0\) clauses and each clause
contributes at most \((k-1)/k^2\) to its absolute row or column sum
in \(A=\mathsf D\mathsf A\mathsf D/k^2\). Thus these sums are at most
\(d_0\). When the retained sizes satisfy \(z>d_0s\), we can use
\(d_0s\le\sqrt{d_0sz}\). This proves, for all \(S,T\),
\[
                 |\mathbf 1_S^{\mathsf T} A\mathbf 1_T|
                         \le20\sqrt{d_0|S|\,|T|}.
\]

\emph{From rectangles to the norm.}
For real unit vectors \(u,v\), partition the nonzero coordinates into
\(S_j=\{i:2^{j-1}<|u_i|\le2^j\}\) and
\(T_l=\{i:2^{l-1}<|v_i|\le2^l\}\).
On \(S_j\times T_l\) the bilinear form has absolute value at most
\[
          80\sqrt{d_0}\,2^j\sqrt{|S_j|}\,2^l\sqrt{|T_l|}.
\]
Indeed, after dividing the two vectors by \(2^j,2^l\) on their
respective sets, each belongs to the convex hull of sign vectors.
For sign vectors the estimate follows by splitting each set according
to sign and applying the rectangle bound four times.
Both sequences \(2^j\sqrt{|S_j|}\) and \(2^l\sqrt{|T_l|}\)
have Euclidean norm at most two. Sum first at a fixed difference
\(j-l\) by Cauchy--Schwarz, then over
\(|j-l|\le\lceil\log_2 d_0\rceil\). This gives
\(O(\sqrt{d_0}\log d_0)\). For the other pairs the smaller coordinate
in modulus is at most \(1/d_0\) times the larger. Their total
contribution is at most two by the absolute row and column bounds.

\emph{The clause parameters.}
Let \(\mathsf A_{[j]}\) be the matrix with unit parameters on the
first \(j\) clauses. Set \(\theta_{m'+1}=0\) and write
\[
      \mathsf A(\theta)=\sum_{j=1}^{m'}
            (\theta_j-\theta_{j+1})\mathsf A_{[j]} .
\]
Every variable retained in the prefix of length \(m'\) is retained
in all shorter prefixes. Thus \(\mathsf D\mathsf A_{[j]}\mathsf D\)
obeys the same norm bound by compression. The coefficients in the
sum are nonnegative and add up to at most one.
\end{proof}

\paragraph{The matrix of turns.}
For the remainder of this section assume~\eqref{eq:sat-close}. Extend the two ordinary
turn functions to all nonbacktracking turns by using the reference
values wherever the functions have not been defined. Use two
copies of the incidence set for the two directions of travel.
From \((a,i)\) directed towards \(i\), a variable turn leaves along
\((i,b)\). From \((i,a)\) directed towards \(a\), a clause turn leaves
along \((a,j)\). Define
\[
 \mathsf V_{(a,i),(i,b)}=2^{-k}F_{aib}\quad (a\ne b),\qquad
 \mathsf C_{(i,a),(a,j)}=2^k C_{iaj}\quad(i\ne j),\qquad
 \mathsf T=\begin{pmatrix}0&\mathsf V\\\mathsf C&0\end{pmatrix},
\]
with all other entries zero. The two scale factors cancel in each
pair of consecutive turns. Use a subscript \(0\) for the corresponding
matrices at the reference values \(P_i\) and
\(-2^{-k}\theta_a s_{ai}s_{aj}\).

\paragraph{Why four turns?}
Even with the signs, a single variable-to-variable move can increase
the Euclidean norm. Return to the example
\(d_i=1+2^k\), \(\theta_a=1\) for \(a\sim i\). Identify the two orientations
of each incidence and let \(x\) be the unit vector constant on the
incidences at \(i\) and zero elsewhere. Then \(\mathsf V_0x=x\).
Each incident clause sends its one nonzero entry to \(k-1\) distinct
entries of the same modulus. Thus
\(\|\mathsf C_0\mathsf V_0x\|_2=\sqrt{k-1}\), whatever the signs.

The useful product is \(\mathsf V_0\mathsf C_0\mathsf V_0\).
The variable turns on either side sum over incidences. Up to the
terms excluding immediate reversals, the middle turn then sums
the products \(s_{ai}s_{aj}\) over the clauses containing a given
pair \(i,j\). This is precisely the sum in Lemma~\ref{lem:sat-signed}.
Four alternating turns contain this product whichever type comes first.

\begin{lemma}[Contraction over four turns]\label{lem:sat-turn}
On the event of Lemma~\ref{lem:sat-signed}, for every \(j\ge0\),
\[
                       \|\mathsf T^j\|\le C_k 2^{-kj/16}.
\]
\end{lemma}
\begin{proof}
Identify the two orientations by their underlying incidences.
Set \(U_{(a,i),v}=P_i\ind\{i=v\}\) and let \(\mathsf D'\) have
diagonal entries \(P_i\) on incidences. Then
\[
 \mathsf V_0=2^{-k}(UU^{\mathsf T}-\mathsf D'),\qquad
 \|U\|^2\le d_0,\qquad \|\mathsf C_0\|\le k,\qquad
 U^{\mathsf T}\mathsf C_0 U=-\mathsf D\mathsf A(\theta)\mathsf D.
\]
The subtraction of \(\mathsf D'\) excludes immediate reversals.
Expanding the square gives
\begin{align*}
 \|(\mathsf V_0\mathsf C_0)^2\|
 &\le 2^{-2k}\left(d_0 k\|U^{\mathsf T}\mathsf C_0 U\|
                            +(2d_0+1)k^2\right)\\
 &\le 2^{-k/2+O(\log k)}
\end{align*}
by Lemma~\ref{lem:sat-signed}. Both reference matrices are symmetric,
so the reverse product is the transpose. This bounds
\(\|\mathsf T_0^4\|\) as well.

For the perturbation, use the elementary bound
\(\|A\|\le\sqrt{r c}\) when the absolute row sums of a matrix \(A\)
are at most \(r\) and its absolute column sums are at most \(c\).
By~\eqref{eq:sat-close}, even at a variable of degree \(d_i>d_0\),
each of these sums for \(\mathsf V-\mathsf V_0\) is at most
\(2^{-k} d_0\eta\). For \(\mathsf C-\mathsf C_0\) the bound is
\(k\eta\). Consequently \(\|\mathsf T-\mathsf T_0\|=O(k\eta)\),
while \(\|\mathsf T_0\|=O(k)\). Telescoping the fourth powers yields
\[
        \|\mathsf T^4\|\le 2^{-k/2+O(\log k)}+O(k^4\eta)\le2^{-k/4}.
\]
Here \(\eta=2^{-k/3}\). Splitting \(j\) into blocks of four turns
and at most three remaining turns proves the result.
\end{proof}

\subsection{The geometry of short walks and longer trails}\label{sec:trail-geometry}

We record the graph estimates needed to turn the matrix power
into a sum over trails. In this subsection we count all vertices
of an incidence ball, including clause vertices. Set
\[
                         b_0=\lfloor0.02(\log n)/k\rfloor.
\]
We will break each walk into blocks of at most \(b_0\) incidences.
We prove the graph estimates in the full formula. Every incidence
ball in a prefix is a subgraph of the corresponding ball in the
full formula.

\begin{lemma}[Size of incidence balls]\label{lem:sat-small-ball}
With high probability every ball of radius at most \(0.08(\log n)/k\)
contains at most \(n^{1/6}\) vertices. For every fixed \(c>0\), balls
of radius \(c\lceil\log\log n\rceil\) contain at most
\((\log n)^{O_c(k)}\) vertices. For \(c=18\) one may take
\((\log n)^{100k}\).
\end{lemma}
\begin{proof}
Start at one variable, or expose a starting clause and begin with
its \(k\) variables. Process variables in breadth-first order. At
each variable discover all previously unseen clauses containing it,
then expose the remaining variables of those clauses. After processing
\(s\) variables the unseen clauses have independent uniform \(k\)-sets
on the remaining \(n-s\) variables. Until \(n/2\) variables have been
processed, the number of new clauses through a variable is therefore
conditionally dominated by \(\operatorname{Bin}(m,2k/n)\). Stop the
exploration at this cutoff.

Set \(A=8\cdot 2^k\log k\). Conditional on the history up to a
generation of \(b\) variables, let \(Y\) count the new clauses at
this generation. By successive conditioning,
\(\E[\exp(Y)\mid\text{history}]\le\exp((\ee-1)Ab/2)\).
Thus \(Y\le Ab+10\log n\) except with probability at most \(n^{-10}\).
The next generation has at most \(kY\) variables. Take a union bound
over all starting vertices and the first
\(\lceil0.08(\log n)/k\rceil+1\) generations.
After \(j\) generations the total number of exposed vertices and
variable slots is at most \(O_k(\log n)(kA)^{j+1}\) by iteration.
Since \(\log(kA)=k\log 2+O(\log k)\), this is at most \(n^{1/6}\)
throughout, so the cutoff is never reached. For any requested radius
\(r\), \(\lceil r\rceil+1\) generations more than suffice. Taking
\(r=c\lceil\log\log n\rceil\) gives the other bounds.
\end{proof}

\paragraph{Counting collisions during exploration.}
Recall that the excess of a connected graph is its number of edges
minus its number of vertices plus one. We may start the exploration
with prescribed incidences forming any connected subgraph, conditional
on their presence. First complete each prescribed clause by sampling
its remaining variables uniformly without replacement from the variables
outside its prescribed set. Then explore the unseen clauses as above.
Each new clause is attached to one processed variable. Its other
variables are sampled uniformly without replacement, excluding the
attaching variable and all previously processed variables.

The excess increases by one exactly when an additional slot of a
clause receives a variable already discovered. Stop after \(N\) slot
exposures or \(N\) discovered vertices, whichever comes first, with
\(k\le N=o(n)\). At each slot the conditional probability of such a
collision is at most \(N/(n-N-k)\le 2N/n\). For any integer \(v\ge1\),
a union bound over the indices of \(v\) colliding slots gives
\begin{equation}\label{eq:sat-explore}
 \mathbb P_{n,m}\big(\text{at least \(v\) collisions before stopping}
                 \mid\text{prescribed incidences}\big)
       \le (2N^2/n)^v .
\end{equation}
This bound conditions only on the prescribed incidences. Size and
degree bounds will be used to see when the exploration has finished
by the cutoff.

\begin{lemma}[At most one cycle]\label{lem:sat-radius}
With high probability the maximum degree \(\Delta\) is at most
\(\log n\), and every incidence ball of radius \(4b_0\) contains
at most one cycle.
\end{lemma}
\begin{proof}
Variable degrees have distribution \(\operatorname{Bin}(m,k/n)\),
and clauses have degree \(k\). A binomial tail and a union bound
give the degree assertion. For each starting variable or clause the
initial excess is zero. Apply~\eqref{eq:sat-explore} with \(v=2\)
and \(N=2\lceil n^{1/6}\rceil\). The error per starting vertex is
\(O(n^{-4/3})\). By the proof of Lemma~\ref{lem:sat-small-ball},
with high probability all explorations through radius \(4b_0\)
finish within this cutoff. A union bound over the starting vertices
therefore gives excess at most one in every such ball.
\end{proof}

For a longer trail, recall the exposed graph \(\G_T\) from
Section~\ref{sec:branches}. It contains the incidences with at least
one endpoint at distance less than \(2R\) from \(T=\{i_0,\ldots,i_h\}\).
Write \(K(w)=\ex(\G_T)\) and let \(b(w)\) count the clauses meeting
\(T\) that have fewer than \(k/2\) clean slots. We will use the
bound on \(b(w)\) when estimating the costs under the Gibbs distribution.

\begin{lemma}[Excess along a trail]\label{lem:long-surplus}
With high probability, simultaneously for all prefixes and all trails
with \(1\le h\le(\log n)^2\),
\[
 K(w)\le5(1+kh/\log n),\qquad b(w)\log n\le 50h .
\]
\end{lemma}
\begin{proof}
Recall that \(\gamma=(i_0,a_1,i_1,\ldots,a_h,i_h)\) omits the
initial incidence \((a_0,i_0)\). For fixed \(\gamma\) and formula,
the exposed graph is the same for every permissible choice of
\(a_0\). We can therefore count just the \(2h\) incidences
of \(\gamma\). If exactly \(u\) of
the \(2h+1\) positions repeat an earlier vertex, the choices of these
positions and the earlier occurrences number at most \((2h+1)^{2u}\).
For new variables and clause labels there are at most \(n\) and
\((1+\alpha)n\) choices, respectively. All the prescribed incidences
are distinct. A clause contains any specified \(q\) variables with
probability at most \((k/n)^q\) by sampling without replacement.
Thus the expected number of these trails is at most
\[
          n\big((1+\alpha)k^2\big)^h
                  \left(\frac{(2h+1)^2}{n}\right)^u .
\]
Their initial excess is \(u\).

Conditional on the prescribed incidences, expose \(\G_T\) as in
\eqref{eq:sat-explore}, taking
\(N=\lceil(2h+1)(k\log n)^{2R+4}\rceil=n^{o(1)}\).
The degree bound \(\Delta\le\log n\) ensures that the exploration
finishes within this cutoff. Set
\(j=\lfloor5(1+kh/\log n)\rfloor+1\).
To reach excess \(j\) we need at least \(v=(j-u)_+\) collisions.
Multiplying the expected count by the corresponding bound
in~\eqref{eq:sat-explore} and summing over \(u\) gives
\[
 \mathbb P_{n,m}\big(\Delta\le\log n,\ \exists\gamma
                \text{ of length }2h\text{ with }K(w)\ge j\big)
       \le n\exp(2kh)\, n^{-(1-o(1))j}.
\]
Indeed \(\log((1+\alpha)k^2)\le2k\) for large \(k\), and both
\((2h+1)^2/n\) and \(2N^2/n\) are at most \(n^{-1+o(1)}\)
uniformly over the indicated lengths. The bound sums to \(o(1)\)
over \(h\) and passes to prefixes by monotonicity of the excess.

Each of the \(b(w)\) clauses has degree greater than \(k/2\) in
the pruned graph \(C_T\) of Lemma~\ref{clean}. The sum of the positive
parts of the degrees minus two is at most \(2K(w)\). Hence
\(b(w)\le5K(w)/k\le25/k+25h/\log n\). If \(b(w)\ge1\), absorb
\(25/k\) into \(b(w)/2\) to conclude.
\end{proof}

By Lemma~\ref{count}, the number of selected positions in
Definition~\ref{links} is \(O(1+K(w))\), and their number of links
is \(O((1+K(w))^2)\). Thus both are bounded in terms of \(k,L\)
for \(\ell\le L\log n\), and by absolute constants for
\(\ell\le b_0\).

\subsection{Excluding repeated incidences}\label{sec:trail-restriction}

The power \(\mathsf T^{\ell-1}\) sums over nonbacktracking walks of
\(\ell\) incidences. A walk we want to keep may cancel against one
we must discard, so deleting the latter can increase a matrix entry.
In a short block we can bound the discarded walks directly. Each
must visit the unique cycle in its neighbourhood. Fixing when the
walk reaches the cycle leaves at most two choices for the initial
segment from a given start, and a corresponding bound from the other
end. We allow a few changes to the turn weights throughout, so that
we can later insert the exceptional groups.

Allow two kinds of modifications at specified indices. At a transition
between consecutive incidences we can replace \(\mathsf T\) by a matrix
supported on nonbacktracking turns with entries of modulus at most
\(2^{k+1}\). At a single directed incidence we can multiply by a
function of that incidence of modulus at most one. For a fixed list
of modifications the matrix entry is the sum of products of the
modified weights, with the indicated first and last incidences.
We call the modified transitions and incidence positions prescribed.

\begin{lemma}[One short block]\label{lem:sat-block}
Assume the events of Lemmas~\ref{lem:sat-signed}
and~\ref{lem:sat-radius}. For \(1\le b\le b_0\), restrict a block
of \(b\) directed incidences to walks that use each unoriented
incidence at most once. With at most \(q\) modifications its matrix
has norm at most
\[
             (1+b)\big(C_k(1+\Delta)\big)^{C(q+1)}2^{-kb/16},
\]
where \(C\) is absolute.
\end{lemma}
\begin{proof}
Without the restriction, split the product at the prescribed factors.
Lemma~\ref{lem:sat-turn} bounds the intervening powers, each prescribed
transition has norm at most \(2^{k+1}\Delta\), and the other prescribed
factors have norm at most one. There are at least \(b-1-q\) ordinary
transitions. This gives the claimed bound for the unrestricted sum.

It remains to subtract the walks that repeat an incidence.
Fix the type of the first directed incidence, so variable and clause
turns alternate in a fixed order. Number the incidences \(1,\ldots,b\).
For transition \(j\) from incidence \(j\) to \(j+1\), let \(a_j\)
bound the individual entries in modulus and \(R_j\) bound both the
absolute row and column sums. The factors at single incidences have
modulus at most one.

A nonbacktracking walk repeating an incidence necessarily contains
a cycle. Its entire block lies in the radius-\(b_0\) ball about
either endpoint, and the cycle is unique in each of these balls.
Fix the index \(i\) of the first incidence on the cycle. Given the
initial directed incidence, there are at most two prefixes up to and
including incidence \(i\). Indeed, there is a unique route to the cycle
and at most two directions around it. Given the final directed incidence,
there are also at most two suffixes back to and including incidence
\(i\). In reverse, the route to the cycle is again unique, and after
reaching it we know how many steps remain up to \(i\). All those
steps follow the cycle, since a nonbacktracking walk cannot leave it
and return within this ball.

Thus for fixed \(i\) the matrix of discarded walks has absolute row
and column sums bounded, respectively, by
\[
           2\prod_{j<i}a_j\prod_{j\ge i}R_j,\qquad
           2\prod_{j<i}R_j\prod_{j\ge i}a_j .
\]
Their geometric mean is \(2\prod_j\sqrt{a_jR_j}\). By~\eqref{eq:sat-close}
we may take \((a_j,R_j)=(2^{1-k},2^{1-k}d_0)\) at an ordinary
variable turn and \((2,2k)\) at an ordinary clause turn.
Consequently two successive ordinary turns contribute at most
\(4\sqrt{k d_0}\,2^{-k}\le2^{-k/3}\). There are at most \(q\)
prescribed transitions and \(q+1\) unpaired ordinary turns. Bounding
these individually by \(2^{k+1}(1+\Delta)\), then summing over \(i\)
and the two initial types, proves the lemma.
\end{proof}

Two short blocks may still share a long segment. Testing every pair
of incidences separately could require changing a growing number of
factors in a matrix product. Instead we count the common segments.
A segment of \(t\) incidences contributes \(t\) common incidences
and \(t-1\) common turns, so their difference counts the segment
just once. There are at most three such segments, which lets us
test disjointness by a cubic polynomial.

\begin{lemma}[Restricting to trails]\label{lem:sat-restrict}
On the same event, for \(1\le\ell\le L\log n\) directed incidences
and \(O_{k,L}(1)\) modifications, the matrix restricted to trails
has norm at most
\[
                       (\log n)^{O_{k,L}(1)}2^{-k\ell/16}.
\]
\end{lemma}
\begin{proof}
Divide the list of incidences into \(p=\lceil\ell/b_0\rceil=O_{k,L}(1)\)
consecutive blocks of length at most \(b_0\). Require each block
to be a trail.

\emph{Counting common segments.}
For blocks \(X,Y\), let \(E(X)\) be the set of unoriented incidences
in \(X\) and \(P(X)\) the set of unordered pairs of consecutive
incidences, and likewise for \(Y\). Define
\[
                  j=|E(X)\cap E(Y)|-|P(X)\cap P(Y)|.
\]
The graph on the common incidences with the common consecutive pairs
as edges is a subgraph of a path. Thus \(j\) counts its components,
and \(j=0\) exactly when the two blocks have no common incidence.

We claim that \(j\le3\). If the blocks share an incidence,
their union \(J\) lies in one radius-\(2b_0\) ball and has at most
one cycle. At each vertex \(v\) of \(J\), the pairs from each trail
form a matching of its incident edges. Their union has size at most
\(\deg_J(v)\), with equality only if there are two edge-disjoint perfect
matchings on at least four edges. This would require two visits to
\(v\) within \(X\). At most one vertex can be visited twice within
\(X\) because each return in a trail increases its excess by one.
Summing the local bounds yields
\[
 |P(X)\cup P(Y)|\le 2|E(J)|-|V(J)|+1\le |E(J)|+1 .
\]
The claim follows from \(j=2-|E(J)|+|P(X)\cup P(Y)|\).

\emph{Separating the comparisons.}
The indicator of disjointness is \((1-j)(1-j/2)(1-j/3)\).
Expand the product of these indicators over the pairs of blocks.
An intersection size is a sum of comparisons of two labels, each
label being a single unoriented incidence or an unordered pair of
consecutive incidences. This gives \((1+\ell)^{O(p^2)}\) terms
with at most \(O(p^2)\) comparisons each and bounded coefficients
depending only on \(p\).

For each comparison take an independent family of signs
\((\epsilon_a)_a\sim\bigotimes_a\mathrm{Unif}\{-1,1\}\) indexed by
the possible labels. Conditional on the fixed formula, for any two
labels \(a,b\),
\begin{equation}\label{eq:sat-compare}
                \ind\{a=b\}=\E_\epsilon[\epsilon_a\epsilon_b].
\end{equation}
For fixed signs this adds only prescribed factors in the two blocks.
A label consisting of a pair of incidences is known at a single
transition. Multiplying its matrix entry by a sign keeps its modulus
at most \(2^{k+1}\). Apply Lemma~\ref{lem:sat-block} to each block
and the norm bound \(2^{k+1}(1+\Delta)\) to the \(p-1\) connecting
transitions. The block lengths sum to \(\ell\), and
\(\Delta\le\log n\). Taking expectations and summing the terms
gives the claimed estimate.
\end{proof}

\subsection{Restoring the group weights}\label{sec:trail-groups}

By Lemmas~\ref{count} and~\ref{lem:long-surplus}, only a bounded number of positions need
exceptional factors on any given trail. The difficulty is to locate
them while summing over trails. Prescribing the \emph{exact} set of
links would require ruling out every unlisted link, potentially
testing pairs of positions throughout the walk. Inclusion and
exclusion lets us require just a bounded list of links to be present.
Their endpoints may be far apart along the trail, but a link places
them within \(4R\) edges in the graph. We use this proximity to
express the joint weight in terms of factors at individual positions.

\paragraph{Requiring only the presence of links.}
Recall from Definition~\ref{links} that \(\cL(\gamma)\) records pairs
of positions that visit the same vertex or admit a short connection
through free incidences. The link test uses just the two records and
the fixed graph. For \(A\subseteq\cL(\gamma)\), form \(\cQ(A)\)
by using only these links. Select the endpoints of \(\gamma\) and
the ends of the links in \(A\), enlarge by two steps in the order of
the trail, and join selected consecutive positions as well as the
ends of each link in \(A\). All unselected positions are singletons.

Write \(\Psi(A)=\prod_{J\in\cQ(A)}\Psi_J\). At a singleton always
use the ordinary turn rule, even if it became a singleton after
omitting links. At a larger group use its value from its records
whenever the group with those records occurs as an actual group of
a trail. Extend this rule by zero on the remaining data.
For now sum over all incidence trails \(\gamma\) with \(a_0\ne a_1\).
If \(\gamma\) reuses the initial incidence \((a_0,i_0)\), set the
actual root group weight to zero. This uses only that group's
records, since it contains every visit to \(i_0\). A partial
product \(\Psi(A)\) can still be nonzero on such an invalid prefix.
The next identity cancels these terms when we restore all links.

For each such trail we have
\begin{equation}\label{eq:sat-links}
 \Psi(\cL(\gamma))=
      \sum_{F\subseteq\cL(\gamma)}\ \sum_{A\subseteq F}
             (-1)^{|F\setminus A|}\Psi(A).
\end{equation}
Indeed, for each fixed \(A\) the coefficient on the right is
\((1-1)^{|\cL(\gamma)\setminus A|}\). Consequently, for fixed
lists \(A\subseteq F\) of pairs of indices it suffices to check
that every link in \(F\) is present. We have eliminated the tests
for absence of other links.

Listing all possible records of a group would cost a factor of order
\(n\) just to locate its first incidence. We leave that incidence
as a matrix index and list only the possible choices of the others
given the first.

\begin{lemma}[Separating a function of several incidences]\label{lem:sat-separate}
Let \(g(e_1,\ldots,e_t)\) be a function of directed incidences,
bounded in modulus by \(K_0\). Suppose that for each fixed \(e_1\)
at most \(s\) tuples \((e_2,\ldots,e_t)\) have nonzero weight.
Then \(g\) is a sum of \(s\) expectations of products of functions
of individual incidences. In each product the first function has
modulus at most \(K_0\) and the remaining functions have modulus
at most one.
\end{lemma}
\begin{proof}
For each \(e_1\) list the possible tuples, padding to length \(s\)
with zero weights. For list entry \(j\), let \(g_j(e_1)\) be its
weight and \(e_{j,u}(e_1)\) its prescribed incidence at index
\(u\ge2\). Use~\eqref{eq:sat-compare} with independent families
\((\epsilon_{u,e})_e\) for distinct \(u\). Then
\[
  g(e_1,\ldots,e_t)=
  \sum_{j=1}^s \E_\epsilon\left[
    \left(g_j(e_1)\prod_{u=2}^t\epsilon_{u,e_{j,u}(e_1)}\right)
                    \prod_{u=2}^t\epsilon_{u,e_u}\right].
\]
The term in parentheses is a function of \(e_1\) alone for fixed
signs. This proves the claim.
\end{proof}

\begin{proof}[Proof of Proposition~\ref{prop:sat-bounded}]\proofstart{prop:sat-bounded}
Work on the common event of Lemmas~\ref{lem:sat-signed},
\ref{lem:sat-small-ball}, \ref{lem:sat-radius}
and~\ref{lem:long-surplus}. We must bound the norm of the matrix of trail sums under~\eqref{eq:sat-close}. First use the final incidence as
the column label. Apply~\eqref{eq:sat-links} to each trail and
sum first over fixed lists \(A\subseteq F\).

\emph{Which records are needed?}
For a nonsingleton group \(J\) of \(\cQ(F)\), multiply the tests
for the links in \(F\) within \(J\) by all the factors of \(\Psi(A)\)
whose positions lie in \(J\). This is a function just of the records
in \(J\), since \(\cQ(A)\) refines \(\cQ(F)\). Its modulus is at most
\(2^{|J|}\) by~\eqref{eq:sat-close}. Every position outside these
groups uses its ordinary turn.

Each record is determined by the directed incidences on either side
of its position, including \((a_0,i_0)\) at the root. Take the
union of these arguments within \(J\), assigning value zero to
inconsistent tuples. Fixing one of the arguments fixes the vertex
at one position in \(J\). The other positions are connected to it
by consecutive steps and links in \(F\), each spanning graph distance
at most \(4R\). Enumerate their vertices in the order of a spanning
tree of these connections. At each step there are at most \(N_{4R}\)
choices, where \(N_{4R}\) denotes the largest number of vertices
in an incidence ball of radius \(4R\). The predecessor and successor
of a specified vertex have at most \((1+\Delta)^2\) choices.
Consequently Lemma~\ref{lem:sat-separate} applies with
\[
                       s\le \big(N_{4R}(1+\Delta)^2\big)^{|J|}.
\]
Take independent auxiliary signs between groups. Each resulting
product has only factors of individual directed incidences, apart
from the ordinary turns at unselected positions. We may extract
the bounds \(2^{|J|}\) to leave factors of modulus at most one.

\emph{The matrix product.}
At each selected internal position its weight has already been
included in its group. Use a prescribed transition there with entry
\(2^{-k}\) at every nonbacktracking variable turn and \(2^k\) at
every nonbacktracking clause turn, and zero otherwise. At unselected
positions use \(\mathsf T\). There are \(h\) internal clause positions
and \(h-1\) internal variable positions, so the scale factors multiply
to \(2^k\). Divide the result by \(2^k\). To start at \((a_0,i_0)\),
prepend the matrix taking \((a_0,i_0)\) to \((i_0,a_1)\) with entry
\(\ind\{a_0\ne a_1\}\). It has norm at most \(\Delta\), and factors
of the initial incidence act on its rows. This leaves precisely the
restriction to trails of \(\ell\) incidences in
Lemma~\ref{lem:sat-restrict}.

\emph{The cost of the expansion.}
Let \(q\) bound the number of selected positions and links together
on any trail of this length. By Lemmas~\ref{count}
and~\ref{lem:long-surplus}, \(q=O_{k,L}(1)\).
Only \((1+\ell)^{O(q)}\) choices of \(A,F\) can occur. The total
number of prescribed transitions and incidence positions is \(O(q)\).
After applying Lemma~\ref{lem:sat-restrict}, averaging over the
auxiliary signs and summing, we obtain
\[
  \|\mathsf B_h\|\le
  (\log n)^{O_{k,L}(1)}
       \big(2N_{4R}(1+\Delta)^2\big)^{O(q)}\,2^{-k\ell/16}
     = n^{o(1)}2^{-k\ell/16}.
\]
Here \(N_{4R}\le(1+\Delta)^{4R+1}=n^{o(1)}\) as
\(R=O_k(\log\log n)\). For \(\ell\le b_0\) the bound on \(q\) is
absolute and we apply Lemma~\ref{lem:sat-block} directly. Thus all
powers of \(1+\ell\) and \(1+\Delta\) have absolute exponents.
For \(R=\lceil\log\log n\rceil\), Lemma~\ref{lem:sat-small-ball}
gives \(N_{4R}\le(\log n)^{O(k)}\). Absorbing the fixed constants
depending on \(k\) proves the quantitative bound.

Finally, order the \(k\) variables in each clause by their indices.
To retain \(i_{h-1}\) as a column label, fix its index in this order
at \(a_h\). This is a zero-one test on the record at \(a_h\), in the
terminal group. The preceding argument applies with this test included.
Concatenate the resulting \(k\) matrices and delete unused columns.
The additional factor in norm is at most \(\sqrt k\), which is
absorbed in either estimate.
\end{proof}

\section{Local statistics along the annealing schedule}\label{sec:fixed}

The cost of a turn in~\eqref{eq:sat-turn-cost} depends on the spins at
the ends of the branches. We first estimate, for a typical formula, how
often a sample exhibits a given signed neighbourhood with specified spins.
Two features of this estimate will be important. It applies while a batch
is being introduced, and the exceptional set of assignments has
exponentially small Gibbs probability. Convergence of the distribution
at a single random root would give no such rate.

\subsection{The two distributions of a neighbourhood}

In this section and the next we identify the spins $-1,1$ with the
bits $0,1$, respectively. A marginal at a variable means the probability
of bit one. Fix $k$ sufficiently large and
$0\le\alpha<2^k(\log 2-1/\log k)$. The density bound in~\eqref{eq:input}
lies in this range.

\paragraph{The formula.}
Let $\rPhi_{[m]}\sim\mathbb P_{n,m}$ consist of the first $m$ clauses
of a sequence of independent clauses on $n$ variables, each with a
uniform $k$-set of variables and independent fair signs. Our input is
$\rPhi=\rPhi_{[\lfloor\alpha n\rfloor]}$. For fixed $\Phi$ and
parameters $\boldsymbol\theta$, recall from Section~\ref{sec:alg} that
\[
  \mu_{\Phi,\boldsymbol\theta}(\sigma)=
      \frac{1}{Z_{\Phi,\boldsymbol\theta}}
      \prod_{a\in\Phi:\,\sigma\text{ violates }a}(1-\theta_a).
\]
Let $\mathcal N_r(\Phi,v,\sigma)$ be the rooted signed incidence ball
of radius $2r$ about $v$, with the spins on $B_{2r}(v)$. Forget the
vertex names and the clause parameters. For fixed $\Phi,\sigma$, its
distribution at a uniform root is
\[
  L_r(\Phi,\sigma)=\frac1n\sum_{v\in V}
                     \delta_{\mathcal N_r(\Phi,v,\sigma)}.
\]

\paragraph{The tree.}
For a density $u\in[0,\alpha]$, sample a signed tree $T$ of depth $r$.
At each depth less than $r$, each variable independently has
$\operatorname{Pois}(ku)$ child clauses, each with $d=k-1$ new variables.
All signs are independent and fair. Let $\partial T$ be the variables
at depth exactly $r$. Conditional on $T$, sample independent priors
$\boldsymbol p=(p_x)_{x\in\partial T}$ with common distribution $P_u$
from~\cite[Lemma~6.2]{WYYZ}. Given $T,\boldsymbol p$, sample
$\rsigma\sim\pi_{T,\boldsymbol p}$, where
\[
  \pi_{T,\boldsymbol p}(\sigma)\propto \ind_{\{\sigma\text{ satisfies }T\}}
  \prod_{x\in\partial T}p_x^{\sigma_x}(1-p_x)^{1-\sigma_x}.
\]
A leaf that occurs before depth $r$ carries no prior factor.
Write $\widehat\nu_{u,r}$ for the joint distribution of
$(T,\boldsymbol p,\rsigma)$ and $\nu_{u,r}$ for its marginal on
$(T,\rsigma)$. Thus the tree and priors are sampled before
normalising the weights of the assignments.

For the root $o$ set
\[
 p_r=\pi_{T,\boldsymbol p}(\sigma_o=1),\qquad
 Q_r=\pi_{T,\boldsymbol p}(\sigma_o=1\mid
                 \sigma_{\partial T}=\rsigma_{\partial T}),\qquad
 p_r^\circ=\pi_{T,\boldsymbol{1}/2}(\sigma_o=1).
\]
Here $\boldsymbol{1}/2$ assigns prior $1/2$ at each boundary variable.
By~\cite[Lemma~6.2]{WYYZ}, $p_r\sim P_u$ at every depth, and in
the uniform distribution on solutions the pair $(p_{\rv},q_{\rv,r}(\rsigma))$
in the definition of $\mathcal R_k$ converges in distribution to $(p_r,Q_r)$ as
$m/n\to u$ for fixed $r\ge 1$. Thus
$\mathcal R_k(u)=\lim_{r\to\infty}\E_{\widehat\nu_{u,r}}|Q_r-p_r|$.
The next lemma passes from one random root to the frequencies of
\emph{all} types in a single assignment. It compares with the
density $m/n$ of the completed prefix, so the reference tree stays
the same while the next batch is being added. We use only stationarity
and a moment bound on $P_u$ here. Non-reconstruction enters in
Section~\ref{sec:boundary}.

\begin{lemma}[\prooflink{lem:quenched-local-empirical}{Empirical neighbourhoods}]\label{lem:quenched-local-empirical}
Fix $r\ge0$ and $\varepsilon>0$. There is $c>0$ such that, with
probability at least $1-\exp(-\sqrt n)$ over $\rPhi$, the following
holds simultaneously for every prefix $\Phi_{[m]}$ of $\Phi$ and every extension
$\Phi^+$ by at most $n/(\log n)^4$ arbitrary clauses. Give prefix
clauses violation weight $1-\theta_a=n^{-10}$ and added clauses
arbitrary violation weights in $[n^{-10},1]$. Then
\[
 \mu_{\Phi^+,\boldsymbol\theta}\big(
   \|L_r(\Phi^+,\sigma)-\nu_{m/n,r}\|_{\rm TV}>\varepsilon\big)
   \le \exp(-cn).
\]
\end{lemma}

\subsection{From a tilted expectation to an exponential tail}

Fix a finite signed tree type $H$ with spins. To estimate its frequency
define the count and tilted partition function
\[
 S_\Phi(\sigma)=nL_r(\Phi,\sigma)(H),\qquad
 \mathcal Z_{\Phi}(\delta,s)=\sum_\sigma \delta^{U_\Phi(\sigma)}
                                   \exp\big(sS_\Phi(\sigma)\big),
\]
where $U_\Phi$ counts violated clauses and $0<\delta\le1$ is the common
violation weight. Define the tilted distribution by
\begin{equation}\label{eq:frequency-tilt}
 \chi_{\Phi,\delta,s}(\sigma)
    =\frac{\delta^{U_\Phi(\sigma)}\exp(sS_\Phi(\sigma))}
           {\mathcal Z_{\Phi}(\delta,s)}.
\end{equation}
At $s=0$ we have $\mathcal Z_\Phi(\delta,0)=Z_{\Phi,1-\delta}$
and $\chi_{\Phi,\delta,0}=\mu_{\Phi,1-\delta}$. The derivative
of $\log \mathcal Z_{\Phi}(\delta,s)$ with respect to $s$ is
$\chi_{\Phi,\delta,s}[S_\Phi]$. A large positive deviation of $S_\Phi$ is
amplified by a positive tilt, and a negative deviation by a negative
tilt. Thus it suffices to control the derivative on a small interval
about zero. The interval can depend on the target accuracy. This is
why the qualitative convergence in the next lemma will give an
exponential tail.

\paragraph{Effect of one clause.}
Inserting or deleting a clause changes $S_\Phi$ by at most a constant
$C_H$, uniformly in $\sigma$. For $r\ge1$, each root gained or lost
has type $H$ on one side of the edit, and on this side it is within
$2(r-1)$ incidence edges of a variable of the edited clause.
Indeed, a shortest path to the clause reaches such a variable before
using the clause. All variable degrees on this path are bounded by
the size of $H$, so counting paths backwards from the $k$ variables
gives the bound. For $r=0$ the count is unchanged.

\begin{lemma}[\prooflink{lem:tilt}{Stability under a vanishing tilt}]\label{lem:tilt}
The map $u\mapsto\nu_{u,r}$ is continuous in total variation.
For any sequences $m/n\to u\in[0,\alpha]$, $s\to0$ and
$0<\delta\le1$ with $\delta\to0$,
\[
  \E_{\rPhi_{[m]}\sim\mathbb P_{n,m}}
     \chi_{\rPhi_{[m]},\delta,s}[S_{\rPhi_{[m]}}/n]\ \longrightarrow\ \nu_{u,r}(H).
\]
Only the limiting density is constrained, so the assertion covers
$\mathbb P_{n-a,m-c}$ for fixed $a,c$ whenever $m\ge c$.
\end{lemma}

We first deduce Lemma~\ref{lem:quenched-local-empirical}. The rest of
the section proves Lemma~\ref{lem:tilt} by comparing the marginals
under~\eqref{eq:frequency-tilt} to those on a tree with free boundary.

\begin{proof}[Proof of Lemma~\ref{lem:quenched-local-empirical}]\proofstart{lem:quenched-local-empirical}
\emph{Completed prefixes.}
Set $\delta=n^{-10}$ and $t_m=\nu_{m/n,r}(H)$. For every $\eta>0$,
Lemma~\ref{lem:tilt} gives $a>0$ such that for all large $n$, all
$m\le\alpha n$ and all $|s|\le a$,
\[
 \left|\frac1n\frac{\mathrm d}{\mathrm d s}\E\log \mathcal Z_{\rPhi_{[m]}}(\delta,s)
        -t_m\right|\le\eta .
\]
Otherwise a sequence of counterexamples with $s\to0$ and $m/n$
convergent contradicts the lemma. Integrating between $0$ and
$s=\pm a$ gives an error at most $\eta an$ from $snt_m$ for the
expected log ratio. Replacing one clause changes each log partition
function by at most $10\log n+2aC_H$. By bounded differences and a
union bound over all prefixes and $s\in\{0,\pm a\}$, the deviations
from the expectations are at most $\eta an$ except with probability
$\exp(-\Omega(n/(\log n)^2))$. On this formula event of high probability,
\[
 \log\frac{\mathcal Z_{\Phi_{[m]}}(\delta,s)}{\mathcal Z_{\Phi_{[m]}}(\delta,0)}
               \le snt_m+3\eta an \qquad (s=\pm a).
\]
The ratio is the moment generating function of $S_{\Phi_{[m]}}$ under
$\chi_{\Phi_{[m]},\delta,0}$. Exponential Markov in both directions
bounds the probability that $|S_{\Phi_{[m]}}/n-t_m|>4\eta$ by
$2\exp(-\eta an)$.

\emph{Adding the active batch.}
Adding $b\le n/(\log n)^4$ clauses changes $S$ by at most $bC_H=o(n)$.
Their combined weight is between $n^{-10b}$ and $1$, so for every
assignment
\[
  \mu_{\Phi^+,\boldsymbol\theta}(\sigma)
   \le n^{10b}\chi_{\Phi_{[m]},\delta,0}(\sigma).
\]
Since $n^{10b}=\exp(o(n))$, the probability that
$|S_{\Phi^+}/n-t_m|>5\eta$ is exponentially small for every extension
on the same formula event.

Finally choose a finite set $\mathcal F$ of decorated tree types with
$\nu_{u,r}(\mathcal F)\ge1-\varepsilon/3$ uniformly in $u$.
The tree size is dominated by that at density $\alpha$. Choose
$5\eta |\mathcal F|<\varepsilon/3$ and apply the estimate to each
type in $\mathcal F$. Total variation is the sum of the positive
parts of $\nu_{m/n,r}-L_r$, so the contribution off $\mathcal F$
is at most $\varepsilon/3$. Take $a$ to be the smallest of the tilt widths
for these types. On the common formula event the exceptional Gibbs
probability for every extension is at most
\[
  2|\mathcal F|\exp\big(-\eta an+10n/(\log n)^3\big)
        \le \exp(-\eta an/2)
\]
for large $n$. The finite union over types and the linear number of
prefixes leave the formula failure probability at most
$\exp(-\Omega(n/(\log n)^2))\le\exp(-\sqrt n)$.
\end{proof}

\subsection{Comparing two sets of tree marginals}\label{sec:hell}

We want to compare two root probabilities by comparing the
unnormalised weights of the two root bits. The two normalising
constants can be small. The advantage of squared Hellinger distance
is that the comparison below divides only by the mass of the
reference vector. We will take this vector from a tree with free
boundary, where we have control of inverse probabilities.
For probability vectors $\rho,\rho'$ define
\[
  \mathrm H^2(\rho,\rho')=\sum_z(\sqrt{\rho(z)}-\sqrt{\rho'(z)})^2,
  \qquad h^2(p,q)=\mathrm H^2(\operatorname{Ber}(p),\operatorname{Ber}(q)).
\]
For nonnegative vectors $\xi,\zeta$ of positive masses $|\xi|,|\zeta|$
we use~\cite[Eq.~(6.4)]{WYYZ},
\begin{equation}\label{eq:hnorm}
 \mathrm H^2(\xi/|\xi|,\zeta/|\zeta|)
   \le \frac{2}{|\zeta|}\sum_z\big(\sqrt{\xi(z)}-\sqrt{\zeta(z)}\big)^2.
\end{equation}

\paragraph{One generation.}
Fix $N$ clauses at a root and $d=k-1$ distinct children per clause.
For a vector $\boldsymbol x$ of child probabilities, let $z_{ai}$ be
the probability of falsifying child literal $i$ in clause $a$, either
$x_{ai}$ or $1-x_{ai}$ according to its sign. If $b_a$ is the forbidden
root bit in that clause, define
\[
 W_b(\boldsymbol x)=\prod_{a:\,b_a=b}\left(1-\prod_{i=1}^{d}z_{ai}\right),
 \qquad F(\boldsymbol x)=W_0(\boldsymbol x)+W_1(\boldsymbol x).
\]
Thus $W_b$ is the probability that independent child bits satisfy
all the clauses with root fixed to $b$. For $F(\boldsymbol x)>0$
the updated marginal is $W_1(\boldsymbol x)/F(\boldsymbol x)$.

\paragraph{The comparison estimate.}
Define $G_0(x)=1/\min(x,1-x)$ on $(0,1)$, with
$G_0(0)=G_0(1)=+\infty$. At each child sample an independent
copy of a pair $(p,q)\in[0,1]\times(0,1)$. Use the same independent
fair literal signs in both updates. Set $F_q=F(\boldsymbol q)$ and
$q^+=W_1(\boldsymbol q)/F_q$. By~\cite[Lemma~6.5]{WYYZ}, if
$\E G_0(q)\le4$ and $\E[p(1-p)]\ge v_0$ with $0\le v_0\le1/6$, then
\begin{equation}\label{eq:hellinput}
 \E\!\left[\frac1{F_q}\sum_{b=0}^1
   \big(\sqrt{W_b(\boldsymbol p)}-\sqrt{W_b(\boldsymbol q)}\big)^2\right]
    \le A_N(v_0)\,\E h^2(p,q).
\end{equation}
The coefficients $A_N(v_0)$ are nonnegative. For independent
$N\sim\operatorname{Pois}(ku)$ and $\lambda=ku2^{-k}\le k$,
\[
  \E A_N(v_0)=O\big(d^2\lambda\exp(-2(d-1)v_0)\big),
  \qquad \E G_0(q^+)\le7/2.
\]

\begin{lemma}[Free and stationary priors]\label{lem:free-tree-limit}
On the same random tree of depth $j$, the free and stationary root
marginals satisfy, uniformly in $u\in[0,\alpha]$,
\[
  \E_{\widehat\nu_{u,j}} G_0(p_j^\circ)\le7/2,\qquad
  \E_{\widehat\nu_{u,j}}h^2(p_j^\circ,p_j)\le 2^{1-j}.
\]
The distribution $P_u$ is weakly continuous in $u$, and
$\nu_{u,r}$ is continuous in total variation for each fixed $r$.
\end{lemma}
\begin{proof}
The first bound follows by iteration from $G_0(1/2)=2$. The
stationary priors satisfy $\E_{P_u}G_0\le4$ by
\cite[Lemma~6.2(i)]{WYYZ}. Whenever $\E G_0(p)\le4$,
\[
  \E[p(1-p)]\ge\tfrac12\E[1/G_0(p)]\ge1/8.
\]
Couple the two updates by using the same signed tree. Conditional on
the root degree, the child pairs are independent copies of the
coupled marginals one level down. By~\eqref{eq:hnorm}
and~\eqref{eq:hellinput}, the expected squared distance contracts by
a factor at most $2\E A_N(1/8)\le1/2$ for large $k$.
The initial squared distance is at most two.

At each fixed depth the free marginal has a distribution continuous
in $u$, by truncating the tree size. For any Lipschitz function on
$[0,1]$, the expectations at $p_j^\circ$ therefore converge uniformly
in $u$ to the expectation under $P_u$, since $|p-q|\le h(p,q)$.
This proves weak continuity. On a given finite tree the spin
probabilities are continuous in the priors on $(0,1)^{\partial T}$,
where the normalising constant is positive. Since $P_u$ is supported
on $(0,1)$, a further truncation of the tree size proves the claim
for $\nu_{u,r}$.
\end{proof}

\subsection{Random pins and the tilted distribution}

We now prove the second assertion of Lemma~\ref{lem:tilt}. Write
$\chi_\Phi=\chi_{\Phi,\delta,s}$ for the distribution
in~\eqref{eq:frequency-tilt}. Deleting a variable leaves its neighbours in the
same formula, so their spins can still be correlated. Following
\cite[Section~6.4]{WYYZ}, we reveal a small random sample of spins.
Conditional on these pins, a bounded number of random coordinates
are approximately independent. To remove the pins at the end, we
also need their individual marginals to be close to quantities
that do not depend on the pin values.

\paragraph{Sampling the pins.}
For a probability distribution $\pi$ on $n$ bits and an integer $M$,
sample independently
\[
  L\sim\operatorname{Unif}\{0,\ldots,M-1\},\qquad
  \rsigma\sim\pi,\qquad J_1,J_2,\ldots\sim\operatorname{Unif}([n]).
\]
Set $J=(J_1,\ldots,J_L)$ and $\tau=\rsigma_J$. Write
$\pi^{J\gets\tau}=\pi(\cdot\mid\sigma_J=\tau)$ and use a subscript
$I$ for a marginal on the ordered tuple $I$. If $I$ consists of
$b$ further independent uniform coordinates, then
\cite[Lemma~6.8]{WYYZ} gives
\begin{equation}\label{eq:pininput}
 \E\left\|\pi_I^{J\gets\tau}
     -\bigotimes_{i=1}^b\pi_{I_i}^{J\gets\tau}\right\|_{\rm TV}
      \le \sqrt{\frac{b(b-1)\log 2}{4M}} .
\end{equation}
The expectation includes the values $\tau$ sampled from $\pi_J$.
This holds for every $\pi$, in particular for $\chi_\Phi$.

\paragraph{The quantity to contract.}
Let $\widehat p_{v,j}(\Phi)$ be the marginal at $v$ for the
\emph{uniform} distribution on solutions of its signed incidence
ball of radius $2j$ with free boundary. Set it to $1/2$ on a
non-tree ball. For a fixed $\Phi$ define
\[
 D_j(\Phi)=\E_{J,\tau,v}\,
   h^2\!\left(\chi_\Phi^{J\gets\tau}(\sigma_v=1),\widehat p_{v,j}(\Phi)\right),
\]
where the pins use $\pi=\chi_\Phi$ and $v$ is independently uniform.
The dependence on $M,\delta,s$ is implicit.

The pins make the coordinates in~\eqref{eq:pininput} nearly independent
for each typical pin value. Their average can still be correlated if
the individual probabilities vary substantially with the pins. The
next lemma rules this out by approximating each probability by a
free marginal independent of the pins, in expected squared Hellinger
distance. Increasing $j$ improves the approximation without revealing
any more spins.

\begin{lemma}[\prooflink{lem:tilted-pins}{Pinned marginals}]\label{lem:tilted-pins}
Suppose $m/n\to u\in(0,\alpha]$, $\delta\to0$, $s\to0$,
$M\to\infty$ and $M=o(n)$. For every fixed $j$,
\[
  \limsup_{n\to\infty}\E_{\rPhi_{[m]}\sim\mathbb P_{n,m}}D_j(\rPhi_{[m]})
   \le 2\rho_k^j,
\]
where
\[
  \rho_k=8\sup_{0\le t\le 2^k}
          \E_{N\sim\operatorname{Pois}(kt)}
            A_N\big(1/(64\log^2 k)\big)
          \le \exp(-\Omega(k/\log^2 k)).
\]
\end{lemma}

\subsection{Deleting and restoring the root}

\paragraph{The two pin distributions.}
Fix $\Phi$ and a variable $v$ of degree $N$. Delete $v$ and its
$N$ clauses to form the cavity formula $\Phi'$ on $n'=n-1$ variables.
Use the same $\delta,s$ on both formulas. Let $I$ list the $Nd$
other variables in the deleted clauses, one entry per slot. Fix pin
locations $J$ avoiding $v$. For a possible vector $\tau$ of pin values
define
\[
  w_\tau=(\chi_{\Phi'})_J(\tau),\quad
  \rho_\tau=(\chi_\Phi)_J(\tau),\quad
  p_\tau(x)=\chi_{\Phi'}^{J\gets\tau}(\sigma_x=1),\quad
  p^+_\tau=\chi_\Phi^{J\gets\tau}(\sigma_v=1).
\]
We omit inconsistent pin values. The cavity vector on $I$ is
$\boldsymbol p_\tau=(p_\tau(I_i))_{i=1}^{Nd}$. Set
\[
 \Delta=\sum_\tau w_\tau\left\|
      (\chi_{\Phi'}^{J\gets\tau})_I
         -\bigotimes_{i=1}^{Nd}\operatorname{Ber}(p_\tau(I_i))
                     \right\|_{\rm TV}.
\]

The approximation error $\Delta$ is averaged with weights $w_\tau$,
whereas $D_{j+1}(\Phi)$ uses $\rho_\tau$. Restoring the root can make a
particular pin value much less likely. Comparing each conditional
probability separately would require lower bounds on these small
masses. We compare the joint weights of the pins and the root bit
instead. The only denominator in the bound is then the reference
weight $F_q$.

\begin{lemma}[Restoring the root]\label{lem:local-restore}
For any reference probabilities $\boldsymbol q\in(0,1)^{Nd}$, define
$F_q$ and $q^+$ using the deleted clauses as in Section~\ref{sec:hell}.
Then
\begin{align*}
 \sum_\tau\rho_\tau h^2(p^+_\tau,q^+)
   &\le\frac8{F_q}\left(2\Delta+e_N+
     \sum_\tau w_\tau\sum_{b=0}^1
       \big(\sqrt{W_b(\boldsymbol p_\tau)}-\sqrt{W_b(\boldsymbol q)}\big)^2
                  \right),\\
 e_N&=2\delta+2\big(\exp(|s|(1+C_HN))-1\big).
\end{align*}
\end{lemma}
\begin{proof}
For each $\tau,b$ define $\xi(\tau,b)$ to be the sum of the
unnormalised weights~\eqref{eq:frequency-tilt} on $\Phi$ with
$\sigma_J=\tau$ and $\sigma_v=b$, divided by $\mathcal Z_{\Phi'}(\delta,s)$.
The distribution $\xi/|\xi|$ is the joint distribution of the pins
and the root on $\Phi$. Compare $\xi$ to
\[
   \widehat\xi(\tau,b)=w_\tau W_b(\boldsymbol p_\tau),
   \qquad \zeta(\tau,b)=w_\tau W_b(\boldsymbol q).
\]
Extending a cavity assignment by $\sigma_v=b$ changes the count
by at most $1+C_HN$, first adding an isolated variable and then
inserting the clauses. Thus the tilt ratio differs from one by at
most $\exp(|s|(1+C_HN))-1$. The product of the new clause weights
differs from their joint satisfaction indicator by at most $\delta$.
For each $b$ replacing the actual conditional distribution on $I$
by the product of its marginals costs at most $\Delta$ on averaging
over the cavity pins. This proves
$\|\xi-\widehat\xi\|_1\le2\Delta+e_N$.

The conditional root marginal in $\zeta/F_q$ is the same $q^+$
for every $\tau$. As in~\cite[Eq.~(6.10)]{WYYZ},
apply~\eqref{eq:hnorm} first to each pair of rows of the normalised
arrays, with second row mass $\rho_\tau$, then to the full arrays
with second mass $F_q$. This gives
\[
 \sum_\tau\rho_\tau h^2(p^+_\tau,q^+)
   \le 2\mathrm H^2(\xi/|\xi|,\zeta/F_q)
   \le \frac4{F_q}\sum_{\tau,b}(\sqrt{\xi(\tau,b)}-\sqrt{\zeta(\tau,b)})^2.
\]
Split the difference at $\sqrt{\widehat\xi}$ and use
$(\sqrt{x}-\sqrt{y})^2\le|x-y|$. The resulting bound uses the
full pin probabilities $\rho_\tau$ on the left and the cavity
probabilities $w_\tau$ on the right, as required.
\end{proof}

\begin{proof}[Proof of Lemma~\ref{lem:tilted-pins}]\proofstart{lem:tilted-pins}
We induct on $j$ for all the sequences in the statement. The
initial bound is $h^2\le2$. Consider the step from $j$ to $j+1$.

\emph{The random cavity.}
Condition on a uniform root $v$ having fixed degree $N$.
The remaining formula $\Phi'$ has distribution
$\mathbb P_{n-1,m-N}$ after relabelling. Independently of $\Phi'$,
the deleted clauses have independent uniform $d$-sets of children
and independent fair signs. Order their children uniformly. We can
couple $I$ to $Nd$ independent uniform cavity coordinates, and $J$
to independent uniform cavity pins, with failure probability
$O_k((N+M)/n)=o(1)$. Indeed a repeated coordinate within any one
clause or a pin at $v$ is the only obstruction. We use the independent
coordinates on the right of Lemma~\ref{lem:local-restore}.

\emph{Reference marginals.}
For a fixed $K>4$ let $q(x)$ be $\widehat p_{x,j}(\Phi')$ clipped
to $[1/K,1-1/K]$. Let $\mathcal E$ be the event that
\[
  \frac1{n'}\sum_{x\ne v}G_0(q(x))\le4,\qquad
  |\{\sigma:\sigma\text{ satisfies }\Phi'\}|\ge\exp(n'/(2\log k)).
\]
The event $\mathcal E$ depends only on $\Phi'$ and holds whp.
For the first assertion the clipped function is bounded,
so the two-root local limit~\cite[Lemma~2.4(i)]{WYYZ} gives convergence
of its empirical mean by the second moment method. Its limiting mean
is at most $7/2$ by Lemma~\ref{lem:free-tree-limit}. The second assertion
is~\cite[Lemma~2.8]{WYYZ}.

With $\boldsymbol q=(q(I_i))_{i=1}^{Nd}$, we have
$F_q\ge2[1-(1-1/K)^d]^N>0$. On $\mathcal E$ at most a $4/K$
fraction of the variables were clipped. When no child is clipped and the
depth-$(j+1)$ ball is a tree, the child balls in the cavity are
exactly its branches. Thus
$q^+=\widehat p_{v,j+1}(\Phi)$ except on events of total conditional
probability at most $4Nd/K+o(1)$, including a coupling failure or
a cycle in the depth-$(j+1)$ ball. The cycle probability is $o(1)$
even given the degree, since $u>0$ and each fixed degree has a
positive limiting probability. Charge these failures and
$\mathcal E^c$ at cost two each on the left of
Lemma~\ref{lem:local-restore}. On the right drop all tests
except $\mathcal E$, by nonnegativity.
This restores the independent sampling of $I,J$ and the new signs.
For fixed $N,K$,~\eqref{eq:pininput} with $b=Nd$ now bounds the
mean contribution of $(2\Delta+e_N)/F_q$ by $o(1)$.

\emph{Variance after pinning.}
On $\mathcal E$ the maximum atom of $\chi_{\Phi'}$ is at most
$\exp(2|s|n'-n'/(2\log k))\le\exp(-n'/(3\log k))$ for large $n$.
The pin values with $w_\tau<\exp(-n'/(12\log k))$ have total weight
at most $2^M\exp(-n'/(12\log k))=o(1)$ and contribute $o(1)$ for
fixed $N,K$. For the other values, dividing by $w_\tau$ bounds
every conditional atom by $\exp(-n'/(4\log k))$. Thus the conditional
entropy is at least $n'/(4\log k)$. By entropy subadditivity and
the binary entropy bound $\mathcal H(p)\le2\sqrt{p(1-p)}$,
\[
  \frac1{4\log k}\le\frac1{n'}\sum_{x\ne v}\mathcal H(p_\tau(x))
     \le 2\left(\frac1{n'}\sum_{x\ne v}p_\tau(x)(1-p_\tau(x))\right)^{1/2}.
\]
In particular the mean conditional variance is at least
$v_0=1/(64\log^2 k)$.

\emph{Applying the tree estimate.}
Given $\Phi',J,\tau$, the pairs $(p_\tau(I_i),q(I_i))$ are now
independent copies of the pair at a uniform cavity variable.
Apply~\eqref{eq:hellinput}, then average over $\tau$ with weights
$w_\tau$ and over $J$. Replacing the clipped probabilities by the
free marginals in the resulting mean squared distance costs at most
$8/K$. With $X=h^2(\chi_\Phi^{J\gets\tau}(\sigma_v=1),
\widehat p_{v,j+1}(\Phi))$ for the original full-formula sample of
the pins, the resulting bound is
\[
  \E[X\mid\deg(v)=N]\le
  8A_N(v_0)\big(\E D_j(\Phi')+8/K\big)+8Nd/K+o(1).
\]
The expectation on the right uses $\mathbb P_{n-1,m-N}$ without
any tests on the formula. The induction hypothesis applies with the same
$M,\delta,s$ since $(m-N)/(n-1)\to u$. Let $n\to\infty$ and
then $K\to\infty$ for each fixed $N$. The root degree converges
to $\operatorname{Pois}(ku)$, and degrees above any fixed cutoff
contribute at most twice their probability. Averaging over the
degrees and sending the cutoff to infinity gives the bound
$2\rho_k^{j+1}$. The estimate on $\rho_k$ follows from the
Poisson bound after~\eqref{eq:hellinput}.
\end{proof}

\subsection{From uniform coordinates to a neighbourhood}

The frontier of a neighbourhood is selected by the formula.
To use the estimates at uniform coordinates, we first remove the
interior. In the remaining formula the frontier labels are
exchangeable with all the other variables. Restoring the interior
will give the tree distribution $\pi_{T,\boldsymbol p}$.

\begin{proof}[Proof of Lemma~\ref{lem:tilt}]\proofstart{lem:tilt}
Continuity was proved in Lemma~\ref{lem:free-tree-limit}. At $u=0$,
all but $o(n)$ variables are isolated. Each such bit is independent
of the others under $\chi_\Phi$, with odds between $\exp(-|s|)$
and $\exp(|s|)$. This gives the claim with $P_0=\delta_{1/2}$.
Assume $u>0$.

\emph{Removing the pins.}
Let $I$ be a tuple of $b$ independent uniform coordinates, with
$b$ fixed, independent of $\Phi\sim\mathbb P_{n,m}$. As a random
probability vector on $\{0,1\}^b$,
\begin{equation}\label{eq:tilt-random-tuple}
   (\chi_\Phi)_I\ \xrightarrow{\mathrm d}\
       \bigotimes_{i=1}^{b}\operatorname{Ber}(x_i),
   \qquad (x_1,\ldots,x_b)\sim P_u^{\otimes b}.
\end{equation}
Indeed, take $M=\lceil\sqrt n\rceil$. For fixed $\Phi,I,J$,
averaging $(\chi_\Phi^{J\gets\tau})_I$ over $\tau$ recovers
$(\chi_\Phi)_I$. Convexity,~\eqref{eq:pininput} and the bound on
total variation of product measures by the sum of the individual
distances give
\[
  \E\left\|(\chi_\Phi)_I-
    \bigotimes_{i=1}^b\operatorname{Ber}(\widehat p_{I_i,j}(\Phi))\right\|_{\rm TV}
   \le \sqrt{\frac{b(b-1)\log2}{4M}}+b\sqrt{\E D_j(\Phi)}.
\]
Here we used $|p-q|\le h(p,q)$ and Cauchy--Schwarz. For fixed $j$,
the empirical distribution of $\widehat p_{v,j}$ converges weakly in
probability to that of $p_j^\circ$ by the two-root local limit
of~\cite[Lemma~2.4(i)]{WYYZ}. Conditional on $\Phi$ the
$\widehat p_{I_i,j}(\Phi)$ are independent samples from this empirical
distribution. Letting $n\to\infty$ and then $j\to\infty$, Lemmas
\ref{lem:tilted-pins} and~\ref{lem:free-tree-limit} give
\eqref{eq:tilt-random-tuple}. The same limit holds for a uniform
distinct tuple since the probability of a repetition is $O_b(1/n)$.

\emph{Reinserting the ball.}
Choose a uniform $v$ and expose its labelled signed ball of radius
$2r$ before sampling any spins. On a fixed tree shape $T$, delete
its interior variables $B_{2r-1}(v)$ and all their incident clauses,
leaving $\Phi'$ on the remaining variables. For $r=0$ the interior
is empty. The unrevealed clauses have only been required to avoid
the interior. Thus, conditional on the exposure, if $a$ variables
and $c$ clauses were deleted, the remaining formula has distribution
$\mathbb P_{n-a,m-c}$ after relabelling. By permutation symmetry
the random marginal $(\chi_{\Phi'})_{\partial T}$ has the same
distribution as that on a uniform distinct tuple. Since $a,c$ are fixed,
\eqref{eq:tilt-random-tuple} applies to this marginal.

For an assignment $x$ on $T$, the weight of the event
$\sigma|_T=x$ under $\chi_\Phi$, before normalisation over $x$, can be written as
\[
   \delta^{U_T(x)}\,(\chi_{\Phi'})_{\partial T}(x_{\partial T})
   \exp(\epsilon_x),\qquad |\epsilon_x|\le |s|(a+cC_H).
\]
Indeed, reinserting the interior changes the count by at most
$a+cC_H$, and all the reinserted clauses are in $T$. The limiting
weights therefore give precisely $\pi_{T,\boldsymbol p}$ after
normalisation. The limiting denominator is positive almost surely
because the priors lie in $(0,1)$ and the clause tree admits a
satisfying assignment. This justifies passing to the limit by
continuity. Finally the signed ball converges to the ordinary
Poisson tree by~\cite[Lemma~2.4(i)]{WYYZ}. Averaging the conditional
probability of type $H$ gives $\nu_{u,r}(H)$ in the limit, as
$\E\chi_\Phi[S_\Phi/n]$ is that probability at a uniform root.
\end{proof}

\section{Boundary probabilities on the random formula}\label{sec:boundary}

A branch can give a large factor in the trail expansion if its root
almost certainly falsifies its literal given the sampled frontier.
We need to control both the frequency of such branches and the smallest probability of either
bit at any one of their roots. We first explain how the second
estimate also gives the final satisfiability test. We then derive
both estimates from the local statistics of Section~\ref{sec:fixed}.

\subsection{The conditional distribution and the final test}

Assume~\eqref{eq:input}. Fix a deterministic schedule of polynomially
many settings before sampling
$\rPhi\sim\mathbb P_{n,\lfloor\alpha n\rfloor}$. As in
Section~\ref{sec:batchais}, each setting specifies a prefix length $m$
and parameters $\boldsymbol\theta$. Write $\Phi$ for this prefix. The violation weights are $1-\theta_a=n^{-10}$,
except on a final batch of at most $n/(\log n)^4$ clauses where they
can be anywhere in $[n^{-10},1]$. Write $\mu=\mu_{\Phi,\boldsymbol\theta}$.
For a subformula $\Psi$ obtained by deleting clauses, $\mu_\Psi$
denotes the Gibbs distribution on the same $n$ variables with the
remaining parameters unchanged. Throughout this section \emph{with high
probability} refers to the formula and all assertions on this event
hold simultaneously for the settings. We specify the separate
probability of an exceptional assignment under its Gibbs distribution.

Recall that $R$ is the radius parameter in~\eqref{eq:bdef}
and a generation consists of
two incidence edges. At depth $r\ge1$ about $v$ in $\Psi$, the interior
and frontier of the ball are
\[
 B_{2r-1}^\Psi(v),\qquad
 \partial_r^\Psi(v)=B_{2r}^\Psi(v)\setminus B_{2r-1}^\Psi(v).
\]
When the incidence ball of radius $2r$ is a tree, define
\begin{equation}\label{eq:conditional-branch}
 q^\Psi_{v,r}(\sigma)=
 \mu_\Psi\big(\tau_v=1\mid\tau=\sigma\text{ outside }B_{2r-1}^\Psi(v)\big).
\end{equation}
Only $\sigma$ on the frontier affects this value. For the free
boundary, keep the same clause weights and set
\[
 \Psi[v,r]=\{a\in\Psi:\dist_\Psi(v,a)<2r\},\qquad
 p^{\circ,\Psi}_{v,r}=\Pr_{\tau\sim\mu_{\Psi[v,r]}}(\tau_v=1).
\]
Set both values to $1/2$ on balls containing a cycle. We omit $\Psi$
for the current formula and use $-a$ for $\Phi\setminus\{a\}$.
In particular $q^{-a}_{v,r}(\sigma)$ changes the formula used in the
calculation while keeping the assignment $\sigma$ fixed.

As in Section~\ref{sec:fixed}, $G_0(x)=1/\min(x,1-x)$. Define
\[
  G_n(x)=\min\{n^{10},G_0(x)\},\qquad
  \langle f\rangle=\frac1n\sum_{v\in V}f_v,\qquad d=k-1.
\]
The truncation corresponds to the largest reciprocal of a clause weight.

\begin{lemma}[\prooflink{lem:uncap}{A bound at every incidence}]\label{lem:uncap}
Fix $\zeta>0$. With high probability,
\[
  \mu\left(\max_{a\in\Phi,\,v\in\partial a}
       G_n\big(q^{-a}_{v,R-1}(\sigma)\big)>n^\zeta\right)
       \le n^{-\omega(1)} .
\]
\end{lemma}

For an empty prefix we take the maximum to be zero. The assignment
in this estimate is sampled from $\mu$ before deleting any clause. We prove the lemma in Section~\ref{sec:branch-uncap} using
the empirical bounds of Corollary~\ref{cor:boundary-deletions}.
Section~\ref{sec:paths} uses both results.

The following argument applies to any completed prefix. In
particular, taking the full formula gives the endpoint estimate
used in Section~\ref{sec:cov}.

\begin{proof}[Proof of Lemma~\ref{lem:sat-endpoint}]\proofstart{lem:sat-endpoint}
Take \(\mu=\mu_{\Phi,1-n^{-10}}\), so every violation has weight
\(n^{-10}\). We must show that \(\mu(U_\Phi=0)\ge1-n^{-8}\).
Set $r=R-1$. Work on the events of Lemma~\ref{lem:sat-radius} and
Lemma~\ref{lem:uncap} with $\zeta=1/2$. For a clause $a$, the incidence
ball of radius $2r+1$ about $a$ contains at most one cycle.
Deleting $a$ from this ball leaves a tree component containing
exactly one neighbour $v$ of $a$. Indeed, if $a$ is on the cycle
only two neighbours can remain connected. Otherwise at most one
component contains a cycle. Here $k\ge3$.

Fix the spins outside $B_{2r-1}^{\Phi\setminus\{a\}}(v)$, including all other variables
of $a$. Under $\mu_{\Phi\setminus\{a\}}$ the conditional probability
$p$ of satisfying the literal at $v$ equals $q^{-a}_{v,r}$ or its
complement. If another literal is true, the clause is satisfied.
Otherwise restoring $a$ gives conditional violation probability
\[
                   \frac{n^{-10}(1-p)}{p+n^{-10}(1-p)} .
\]
The event $p<n^{-1/2}$ depends only on the fixed exterior. Under
$\mu$ its probability is at most $n^{-\omega(1)}$ by
Lemma~\ref{lem:uncap}. On its complement the display is at most
$n^{-19/2}$. Averaging over the exterior under $\mu$ and summing
over $O_k(n)$ clauses gives the result.
\end{proof}

\subsection{What non-reconstruction gives on a tree}

Fix a moment order $A\ge2$ and take $k$ sufficiently large in terms
of $A$. All subsequent inverse moment orders can be chosen after $k$.
Recall the signed Poisson tree at density $u$ from Section~\ref{sec:fixed}.
Its depth-$r$ priors are independent with distribution $P_u$, and the
spins given the tree $T$ and the priors $\boldsymbol p$ have
distribution $\pi_{T,\boldsymbol p}$. The root probabilities $p_r$,
$Q_r$ are computed before and after revealing the spins at depth $r$.
On the same tree $p_r^\circ$ uses free priors.

Even before the frontier is revealed the root can be biased
because of the signs in its neighbourhood. In the decomposition
\(Q_r-1/2=(Q_r-p_r)+(p_r-1/2)\), non-reconstruction controls the
first term. For the second we need cancellation between the signs
of the clauses at the root.

\begin{lemma}[The two sources of variation]\label{lem:sat-tree-entry}
Uniformly over $0\le u\le\alpha$, for $p\sim P_u$,
\[
 \E(p-1/2)^2\le 2^{-0.96k},\qquad
 \E|p-1/2|^A\le 2^{-0.449kA}.
\]
Moreover $\sup_{0\le u\le\alpha}\E|Q_r-p_r^\circ|\to0$ as
$r\to\infty$, with expectation over the tree, priors and spins.
\end{lemma}
\begin{proof}
\emph{The signed tree.}
At the root, sample $N\sim\operatorname{Pois}(ku)$ clauses.
For each clause $a$ let $\xi_a$ be the forbidden root bit, and
$z_{ai}$ the probability of falsifying child literal $i$.
The $z_{ai}$ are independent copies of $p$ or $1-p$ with equal
probability, independent of the fair root signs. Set $\lambda=ku2^{-k}$ and
\[
 s_a=\prod_{i=1}^d z_{ai},\qquad
 \widehat W_b=\ee^\lambda\prod_{a:\xi_a=b}(1-s_a),\qquad
 p^+=\frac{\widehat W_1}{\widehat W_0+\widehat W_1}.
\]
By stationarity $p^+\sim P_u$. For $v=\E(p-1/2)^2$ we have
$\E s_a=2^{-d}$ and $\E s_a^2=(1/4+v)^d$. Since the count for
each forbidden bit is $\operatorname{Pois}(ku/2)$, its generating
function gives
\[
 \E \widehat W_b=1,\qquad
 \E(\widehat W_b-1)^2=\exp\big(\tfrac12ku(1/4+v)^d\big)-1 .
\]
Since $\E G_0(p)\le4$, we have
$\E p(1-p)\ge\tfrac12\E[1/G_0(p)]\ge1/8$, so $v\le1/8$.
Using $(p^+-1/2)^2\le2\sum_b(\widehat W_b-1)^2$ gives first
$v=O(\lambda(3/4)^d)$ and then, substituting this bound for $v$
in the display, $v=O(\lambda 2^{-d})$. This proves the second
moment bound since $\lambda\le2\log k$.

By this estimate each child has $|z_{ai}-1/2|>1/200$ with probability
$O(\lambda 2^{-d})$. The probability that some clause has more than
$d/100$ such children is at most
$ku\,2^d(O(\lambda 2^{-d}))^{d/100}=\exp(-\Omega(k^2))$.
Also $N\le k2^k$ except with probability $\exp(-\Omega(2^k))$.
When both bounds hold, $s_a\le(0.505)^{0.99d}\le 2^{-0.96k}$.
Conditional on $N$ and the child probabilities and signs, the log odds
of $p^+$ are a sum of independent fair signs times $-\log(1-s_a)$.
The squared coefficients sum to at most $4k2^{-0.92k}$.
Since $|\log(p^+/(1-p^+))|\ge |p^+-1/2|$, Hoeffding's inequality gives
\[
 \Pr(|p-1/2|>2^{-0.45k})
 \le \exp(-\Omega(k^2))+2\exp(-2^{0.02k}/(8k)).
\]
Splitting the $A$th moment at this threshold proves the claim.

\emph{The observed frontier.}
By~\eqref{eq:input} and~\cite[Lemma~6.2(ii)]{WYYZ},
$\E|Q_r-p_r|\to0$ at each density. To obtain uniformity, consider
\[
 D_r(u)=\E(Q_r-p_r)^2=\E Q_r^2-\E_{p\sim P_u}p^2 .
\]
The first term depends only on the decorated tree of distribution
$\nu_{u,r}$, since the priors cancel given the frontier. Both terms
are continuous in $u$ by Lemma~\ref{lem:free-tree-limit}.
On a depth-$(r+1)$ tree the subtrees rooted at level $r$ supply
independent stationary priors there. Given the level-$r$ spins,
the root is conditionally independent of the next level. Thus the
root probability given level $r+1$ is the conditional mean of that
given level $r$, with the tree and priors fixed. Jensen's inequality
gives $D_{r+1}(u)\le D_r(u)$. Dini's theorem gives uniform convergence
to zero. Lemma~\ref{lem:free-tree-limit} gives uniform convergence of
$\E|p_r-p_r^\circ|$ to zero, completing the proof.
\end{proof}

\subsection{Comparison with a free marginal at fixed depth}

Even an isolated clause illustrates why the choice of reference
marginal matters. If its violation weight is \(1-\theta\), the free
probability that a given variable satisfies its literal is
\(2^{k-1}/(2^k-\theta)\). For \(\theta>0\) this exceeds \(1/2\),
and increasing the depth leaves the bias unchanged. What can be made
arbitrarily small at fixed \(k\) is the extra information supplied
by a distant boundary. We therefore compare all depths \(r_0\le r\le R\)
to the free marginal on the same signed neighbourhood at depth \(r_0\).
Choosing \(r_0\) fixed lets us use the local estimates of
Section~\ref{sec:fixed}. Set \(a_*=(1000\log k)^{-1}\).

\begin{lemma}[\prooflink{lem:free-close}{Empirical comparison}]\label{lem:free-close}
Fix $\delta>0$ and $B\ge1$. There is a fixed $r_0$ such that with
high probability, writing $p_v^\circ=p_{v,r_0}^\circ$, we have
\begin{equation}\label{eq:free-marg}
 \langle |p_v^\circ-1/2|^A\rangle\le2^{-0.425kA},\qquad
 \langle G_n(p_v^\circ)^{a_*}\rangle\le16,\qquad
 \langle G_n(p_v^\circ)^B\rangle\le C_{B,k}.
\end{equation}
The constant $C_{B,k}$ is independent of $\delta,r_0$. For
$\sigma\sim\mu$, except with probability
$\exp(-\lfloor n^{1/4}\rfloor/4)$, simultaneously for $r_0\le r\le R$,
\begin{equation}\label{eq:free-close}
 \langle |q_{v,r}-p_v^\circ|\rangle\le\delta,\qquad
 \langle(q_{v,r}-1/2)^2\rangle\le2^{-0.9k},\qquad
 \langle |q_{v,r}-1/2|^A\rangle\le 2^{-0.43kA}.
\end{equation}
Here and below $q_{v,r}$ in an empirical average is evaluated at
the same assignment $\sigma$ for every $v$.
\end{lemma}

The proof has two steps. At a fixed depth we transfer statistics
from the limiting tree. For larger depths we use conditional
independence in disjoint interiors.

\paragraph{Inverse probabilities on a tree.}
Consider a clause with $d$ children. With the clause removed, write
$x_i$ for the bit probability at child $i$ and $z_i$ for $x_i$ or
$1-x_i$ according to which bit falsifies its literal. If the parent
literal is false, independence of the child subtrees gives mean
clause weight $1-\theta\prod_i z_i$. It is at least both $n^{-10}$
and $1-z_i$ for every $i$. Thus
\begin{equation}\label{eq:geometric}
 H=\frac{1}{1-\theta\prod_i z_i}
      \le\min_i G_n(x_i)\le\prod_{i=1}^d G_n(x_i)^{1/d}.
\end{equation}
If $x$ is the probability at the parent and $b$ its more probable bit,
let $T_b$ consist of the child clauses whose parent literal is true
at $b$. Each such clause multiplies the odds in favour of $b$ by
its reciprocal $H_a$. Every other child clause multiplies them by
$1/H_a\le1$. Consequently
\begin{equation}\label{eq:parent-reciprocal}
 G_n(x)\le 1+\frac{\max(x,1-x)}{\min(x,1-x)}
      \le 2\prod_{a\in T_b}H_a .
\end{equation}
Both inequalities~\eqref{eq:geometric} and~\eqref{eq:parent-reciprocal}
also hold for hard clauses with $G_0$ in place of $G_n$.

On the hard Poisson tree, $\E G_0(p_r^\circ)\le7/2$ by
Lemma~\ref{lem:free-tree-limit}. If $\E G_0(p_{r-1}^\circ)^{p/d}\le C$,
then bounding the product in~\eqref{eq:parent-reciprocal} by the
product over all clauses gives
\[
  \E G_0(p_r^\circ)^p\le 2^p\exp(k\alpha(C^d-1)).
\]
Indeed, the $d$ inputs to each clause in~\eqref{eq:geometric} are
independent, and the number of clauses is Poisson. Starting at
exponent one or less and using $G_0(1/2)=2$ at depth zero gives a
bound at every fixed order $B$, uniform in the depth and density.

\begin{lemma}[Sizes at fixed depth]\label{lem:fixed-ball-tail}
Let $b_v=|B_{2l}^{\rPhi}(v)|$ in the full formula, where $l$ is fixed.
For every fixed $B\ge1$ there is $b_0$ such that with high probability
\begin{equation}\label{eq:tail-fixed}
   \frac1n\sum_{v:b_v>b_0}2^{B b_v}\le1,\qquad \max_v b_v=o(\log n).
\end{equation}
\end{lemma}
\begin{proof}
Stop a breadth-first exploration when it reaches $n/2$ variables.
At each processed variable the number of newly discovered clauses
is conditionally dominated by
$\operatorname{Bin}(\lfloor\alpha n\rfloor,2k/n)$, as in
Lemma~\ref{lem:sat-small-ball}. Each brings at most $d$ children.
For fixed $t>0$ the offspring exponential moment is bounded by
$\exp(2k\alpha(\ee^{td}-1))$. Iterating for $l$ generations bounds
every fixed exponential moment of the stopped size uniformly in $n$.
A union bound at any threshold $\varepsilon\log n$ gives the maximum
claim and shows that with high probability no exploration stops early.

For fixed upper cutoff $b_1$, the empirical average restricted to
$b_0<b_v\le b_1$ converges in probability to the corresponding tree
expectation by~\cite[Lemma~2.4(i)]{WYYZ}. The exponential moment
bound and Markov's inequality make the contribution above $b_1$
arbitrarily small in probability as $b_1\to\infty$. Choose $b_0$
so that the limiting expectation above it is less than $1/2$.
\end{proof}

\paragraph{Products at separated roots.}
Let $U=(v_1,\ldots,v_s)$ consist of independent uniform variables,
independent of the formula and spins. Write $\mathrm{Sep}_s$ for the
event that their pairwise incidence distances in $\Phi$ exceed $4R+2$
and all their depth-$R$ balls are trees. With high probability,
for any $s\le n^{1/4}$ and numbers $0\le f_v\le n^{1/100}$,
\begin{equation}\label{eq:separated-mean}
 (\langle f\rangle-n^{-1/2})_+^s
 \le \E_U\!\left[\ind_{\mathrm{Sep}_s}\prod_{v\in U}f_v\right]
 \le \langle f\rangle^s .
\end{equation}
Indeed, by the degree bound of Lemma~\ref{lem:sat-radius}, balls
of radius $O(R)$ have size $n^{o(1)}$. In the full graph an incidence
ball of radius $2R$ containing a cycle contains one of length at
most $4R+2$, by adding a non-tree edge to a breadth-first tree.
Counting embeddings bounds the expected number of cycles of length
$2i$ by $(2(1+\alpha)k^2)^i$. Hence with high probability only
$n^{o(1)}$ roots have such a cycle in their ball, also in any prefix.
At each successive choice at most $(s+1)n^{o(1)}$ variables are
excluded. They contribute at most $n^{-1/2}$ to the mean of $f$.
This proves the lower bound. The upper bound follows by independence.

\begin{proof}[Proof of Lemma~\ref{lem:free-close}]\proofstart{lem:free-close}
\emph{Fixed depth.}
Decrease $\delta$ if necessary so that
$2A\delta\le\min(2^{-0.9k},2^{-0.43kA})$.
By Lemmas~\ref{lem:sat-tree-entry} and~\ref{lem:free-tree-limit}
choose $r_0$ so that uniformly in $u$,
\[
 \E|Q_{r_0}-p_{r_0}^\circ|<\delta/8,\qquad
 \E(p_{r_0}^\circ-1/2)^2\le2^{-0.95k},\qquad
 \E|p_{r_0}^\circ-1/2|^A\le2^{-0.44kA}.
\]
Apply Lemma~\ref{lem:quenched-local-empirical} at the density of
the completed prefix. On a fixed tree type with a feasible frontier,
the probabilities computed with violation weights $n^{-10}$ tend
to their hard values, since the limiting normalising constant is
positive. Infeasible frontiers have zero mass under $\nu_{u,r_0}$.
For fixed $b_0$, at most $O_{k,r_0,b_0}(n/(\log n)^4)$ roots
have a ball of size at most $b_0$ containing an active clause. To count the
roots, start at a variable of such a clause in the interior and
follow paths of length at most $2r_0-2$ through variables of bounded
degree. Truncating to finitely many tree types carrying arbitrarily
large mass uniformly in $u$, the three estimates therefore give
\begin{align*}
 \mu\big(\langle|q_{v,r_0}-p_v^\circ|\rangle>\delta/3\big)
       &\le \exp(-\Omega(n)),\\
 \langle(p_v^\circ-1/2)^2\rangle &\le2^{-0.93k},\qquad
 \langle|p_v^\circ-1/2|^A\rangle \le2^{-0.435kA}.
\end{align*}
The second line is deterministic given the formula.

For the free inverse moments use the same transfer on bounded tree
types. Each root bit extends to a satisfying assignment of a clause
tree, so $G_n(p_v^\circ)\le 2^{b_v}$ for the size $b_v$ of
Lemma~\ref{lem:fixed-ball-tail} with $l=r_0$. The tail in
\eqref{eq:tail-fixed} costs at most one. The uniform tree bounds
following~\eqref{eq:parent-reciprocal} now imply~\eqref{eq:free-marg}
with a constant independent of $r_0$.

\emph{All larger depths.}
Set $s=\lfloor n^{1/4}\rfloor$ and $f_{v,r}=|q_{v,r}-p_v^\circ|$.
For a fixed tuple in $\mathrm{Sep}_s$ and $r_0\le r\le R$, let
$\mathcal F$ be generated by the spins outside
$\bigcup_{v\in U} B_{2r-1}^\Phi(v)$. The interiors are conditionally
independent under $\mu$ since no clause meets two of them. At each
root the conditional mean of $q_{v,r_0}$ given $\mathcal F$ is
$q_{v,r}$ by~\eqref{eq:conditional-branch}. Hence
\[
 \prod_{v\in U} f_{v,r}
 \le \prod_{v\in U}\mu[f_{v,r_0}\mid\mathcal F]
 =\mu\left[\prod_{v\in U} f_{v,r_0}\,\middle|\,\mathcal F\right].
\]
The equality holds because each factor uses only its own ball.
Averaging and applying both sides of~\eqref{eq:separated-mean} gives
\[
 (\delta/2)^s\,\mu(\langle f_{v,r}\rangle>\delta)
 \le \mu[\langle f_{v,r_0}\rangle^s]
 \le (\delta/3)^s+\exp(-\Omega(n)).
\]
Summing over $r$ costs at most $R$, giving failure probability at
most $\exp(-s/4)$. The remaining estimates in~\eqref{eq:free-close}
follow since $|x-1/2|^p$ is $A$-Lipschitz for $p=2,A$ on $[0,1]$.
\end{proof}

\subsection{Increasing the order of the inverse moment}

A small mean discrepancy leaves open the possibility that a fraction
\(\varepsilon\) of the roots have a less likely bit of probability \(n^{-10}\).
These roots would contribute \(\varepsilon n^{10p}\) to the mean of
\(G_n^p\). The disjunction in a clause gives us a way to control
such contributions. A clause can nearly force its parent only if
\emph{every} child almost certainly falsifies its literal. Thus
\eqref{eq:geometric} lets us estimate order \(p\) at the clause from
order \(p/d\) at its children. We start with the trivial bound
\(G_n^{1/(10\log n)}\le\ee\). A constant factor increase in the
exponent at each generation then explains the choice of depth
\(O(\log\log n)\).

To keep the
effect of deleting clauses small, we cap each power at $n^{1/100}$,
writing $\overline G_{n,p}(x)=\min\{G_n(x)^p,n^{1/100}\}$. Define
\[
  a_0=\frac1{10\log n},\qquad
  a_j=\min\{a_*,d a_{j-1}/32\},\qquad
  J=\min\{j:a_j=a_*\}.
\]
The extra cap is inactive for $p\le a_*=(1000\log k)^{-1}$.
Since $J\le(\log\log n)/\log(d/32)+O_k(1)$, for large fixed $k$
we have $R-r_0-J\to\infty$.

We keep the bound \(16\) uniform while the induction runs for a
growing number of generations. Once we reach \(a_*\), any prescribed
higher order needs only a fixed number of further generations, so the
constant can then grow at each step.

\begin{lemma}[\prooflink{lem:sat-message-moment}{A small inverse moment}]\label{lem:sat-message-moment}
Take $r_0$ from Lemma~\ref{lem:free-close}. With high probability,
except on a set of $\mu$-probability at most $\exp(-n^{1/6})$,
\[
   \langle G_n(q_{v,r})^{a_*}\rangle\le16
             \qquad(r_0+J\le r\le R).
\]
\end{lemma}

\begin{lemma}[\prooflink{lem:sat-message-moment}{Higher inverse moments}]\label{lem:capped}
For any fixed $B\ge1$, with the same probability guarantees,
\[
              \langle \overline G_{n,B}(q_{v,R-1})\rangle\le C_{B,k},
\]
where the constant is independent of $r_0$ and $\delta$.
\end{lemma}

Averaging over the literal signs determines the first-order term
of a clause reciprocal exactly. We will also use this estimate in
Section~\ref{sec:paths}.

\begin{lemma}[One clause at random locations]\label{lem:clause-moment}
Fix a list of bit probabilities $(x_v)_{v\in D}$ and sample $s$
uniform locations from $D$, either independently or without
replacement. Use independent fair signs at the locations, and let
$b_i$ be $x_{v_i}$ or $1-x_{v_i}$ as specified by the sign. Write
$\E_*$ for expectation in this experiment and set
\[
 u=\theta\prod_{i=1}^s b_i,\qquad H=(1-u)^{-1},
 \qquad 0\le\theta\le1-n^{-10}.
\]
Suppose for one location that $\E_*b_i^2\le1/3$ and
$\E_*G_n(x_{v_i})^a\le33$ for some $a>0$. For $0<p/s\le a/32$,
\[
 \E_*H^p\le 1+p2^{-s}+K_p(0.4)^s,\qquad
 K_p=\max\{1,p(p+1)/2\}.
\]
\end{lemma}
\begin{proof}
For the Taylor coefficients $c_j$ of $(1-u)^{-p}$,
$c_{j+2}/c_j=(p+j)(p+j+1)/((j+1)(j+2))\le K_p$.
Thus $H^p\le 1+pu+K_pu^2H^p$. Fair signs give
$\E_*u=\theta2^{-s}$ even conditionally on the locations. As
in~\eqref{eq:geometric}, $H\le G_n(x_{v_i})$ for each $i$, so
\[
  u^2H^p\le\prod_{i=1}^s\big(b_i^2 G_n(x_{v_i})^{p/s}\big),\qquad
  \E_*[b_i^2 G_n(x_{v_i})^{p/s}]
       \le (1/3)^{31/32}33^{1/32}<0.4 .
\]
The second inequality follows by H\"older since $0\le b_i\le1$
and $p/s\le a/32$. Average the product first over the signs.
The mean product of nonnegative values at uniformly sampled
locations is at most the $s$th power of their mean, by independence
or by~\cite[Lemma~2.5]{WYYZ} for sampling without replacement.
This proves the claim.
\end{proof}

\paragraph{The induction step.}
At depth $r_0+j$ we use tuples of size
\[
       s_j=\lfloor n^{1/4}/(\log n)^j\rfloor=n^{1/4-o(1)}
       \qquad(0\le j\le R-r_0).
\]
The decrease in tuple size makes the exceptional probability from the
preceding depth small even after multiplying by the capped factors.

To apply the one-clause estimate we need the child locations to be
uniform after the spin probabilities have been computed. The clauses
that can increase the odds of the more probable root bit are precisely
those satisfied by that bit, as seen in~\eqref{eq:parent-reciprocal}.
For each possible pin value we can delete the clauses it satisfies.
Given the exterior, restricting to the more probable bit costs a
factor of at most two per root.
This is what allows us to average the child locations last.

\begin{lemma}[One generation]\label{lem:boundary-step}
Fix a setting, $r=r_0+j$ with $1\le j\le R-r_0$, and bounded
positive orders $p',p$. Suppose that on a formula event
$\mathcal E$ the degree bound, \eqref{eq:separated-mean} and
Lemma~\ref{lem:free-close} hold, and
\[
 \mu\big(\langle \overline G_{n,p'}(q_{v,r-1})\rangle>C\big)\le\exp(-s_{j-1}/10)
\]
for a constant $C\ge1$. Define $D$ by either applicable rule
\[
 \begin{array}{ll}
 D=1+p2^{-d}+(0.4)^d
   &\text{if }p,p'\le a_*,\ p/d\le p'/32,\ C=16,\\[2pt]
 D=(C+2)^d &\text{if }p/d\le p'.
 \end{array}
\]
Set $L=2^{p+2}\exp(\alpha k(D-1)/2)$. Except on a subset of
$\mathcal E$ of formula probability at most $\exp(-s_j/2)$,
\[
       \mu\big(\langle \overline G_{n,p}(q_{v,r})\rangle>3L\big)
           \le\exp(-s_j/10).
\]
\end{lemma}

\begin{proof}
Set $s=s_j$, $f_v=\overline G_{n,p}(q_{v,r})$. We will bound the joint expectation
over the independent clauses, a Gibbs sample and a uniform tuple $U$ by
\begin{equation}\label{eq:tuple-inverse}
 \E_{\rPhi}\!\left[\ind_{\mathcal E}\,
   \E_U\!\left[\ind_{\mathrm{Sep}_s}\mu\left[\prod_{v\in U}f_v\right]\right]\right]
 \le L^s+\exp(-s_{j-1}/20).
\end{equation}

\emph{Pinning the roots.}
Fix a formula in $\mathcal E$ and a tuple in $\mathrm{Sep}_s$.
Given the spins outside $\bigcup_{v\in U}B_{2r-1}^\Phi(v)$, the $f_v$
are fixed and the root bits are independent. Let $\tau_*$ consist
of their more probable bits, breaking ties deterministically. This
vector is fixed by the exterior and has conditional probability at
least $2^{-s}$. Hence
\[
 \mu\left[\prod_{v\in U}f_v\right]\le
 2^s\mu\left[\ind\{\sigma_U=\tau_*\}\prod_{v\in U}f_v\right].
\]
We discard exceptional assignments here, while the expectation
is still under $\mu$. Let $\mathcal A$ be the event that
\[
 \langle\overline G_{n,p'}(q_{v,r-1})\rangle\le C,\qquad
 \langle(q_{v,r-1}-1/2)^2\rangle\le 2^{-0.9k}.
\]
By the hypotheses and the cap on $f_v$, the contribution from
$\mathcal A^c$ on the right is at most
\[
 2^s n^{s/100}\big(\exp(-s_{j-1}/10)+\exp(-s_0/4)\big)
 \le \exp(-s_{j-1}/20),
\]
since $s_{j-1}\ge s\log n-1$. The order matters here. The event
$\mathcal A$ need not be determined by the exterior, and we never
have to bound its failure probability under individual pins.

\emph{Deleting the satisfied clauses.}
For each $\tau\in\{0,1\}^U$, let $T(\tau)$ be the set of clauses
containing exactly one root and satisfied by its literal at $\tau$.
Set $\Psi_\tau=\Phi\setminus T(\tau)$. Every deleted clause has
weight one under the pins, so
\[
 \nu_\tau:=\mu(\,\cdot\mid\sigma_U=\tau)
          =\mu_{\Psi_\tau}(\,\cdot\mid\sigma_U=\tau).
\]
Write $x_u=q^{\Psi_\tau}_{u,r-1}(\sigma)$. For a child $u$ of a deleted
clause this is the bit probability in its detached descendant tree,
since the pins lie outside the interior of that tree. For $a\in T(\tau)$
use $z_{au}=x_u$ or $1-x_u$ according to which bit falsifies the literal
at $u$, and set
\[
 H_a=\left(1-\theta_a\prod_{u\in\partial a\setminus U}z_{au}\right)^{-1},
 \qquad F_\tau=\prod_{a\in T(\tau)}\min\{H_a^p,n^{1/100}\}.
\]
For $\tau=\tau_*$, \eqref{eq:parent-reciprocal} yields
$\prod_{v\in U}f_v\le 2^{ps}F_\tau$. Capping individual factors is
valid because they are at least one and each factor $f_v$ on the left
is capped at $n^{1/100}$.

Let $\mathcal A_\tau$ be the following event in the residual formula,
\begin{equation}\label{eq:residual-inverse}
     \langle \overline G_{n,p'}(x_u)\rangle\le C+1,\qquad
     \langle(x_u-1/2)^2\rangle\le 2^{-0.89k}.
\end{equation}
For every $\tau$, $\mathcal A$ implies $\mathcal A_\tau$ pointwise.
Indeed, deleting at most $s\log n$ clauses changes at most $s n^{o(1)}$
summands, each at most $n^{1/100}$. We can now split the expectation
according to $\sigma_U=\tau$, drop the test $\tau=\tau_*$ and bound
each pin probability by one. This gives
\begin{equation}\label{eq:preferred-pins}
 \mu\left[\prod_{v\in U}f_v\right]\le
 2^{(1+p)s}\sum_{\tau\in\{0,1\}^U}\nu_\tau[\ind_{\mathcal A_\tau}F_\tau]
 +\exp(-s_{j-1}/20).
\end{equation}

\emph{Averaging a deleted clause.}
Fix the distinct roots and $\tau$ before sampling the formula.
Expose the intersections of all clauses with $U$ and the signs there.
This determines $T(\tau)$. Expose $\Psi_\tau$, then sample
$\sigma\sim\nu_\tau$. We retain~\eqref{eq:residual-inverse} and
drop the tests $\mathcal E,\mathrm{Sep}_s$ in this nonnegative upper
bound. For all remaining choices use the signed values of $x_u$ in
$F_\tau$, even if the choices would fail the tree tests.
The unexposed positions of each deleted clause now form a uniform
$d$-subset of $V\setminus U$ with independent fair signs,
independently between clauses.

In the first case of the lemma, for a uniform position $u$ outside
$U$ with fair sign and falsification probability $z$, we have
\[
 \E_*z^2=\tfrac14+\E_*(x_u-1/2)^2\le 1/3,\qquad
 \E_*G_n(x_u)^{p'}\le (C+1)n/(n-s)\le33
\]
by~\eqref{eq:residual-inverse}, since $\overline G_{n,p'}=G_n^{p'}$.
Apply Lemma~\ref{lem:clause-moment} with $d$ locations, input order
$p'$ and output order $p$. As $p\le a_*\le1$, we have $K_p=1$,
giving the first bound $D$ for the mean of $H_a^p$.

In the second case, for child locations $u_i$,
\[
  \min\{H_a^p,n^{1/100}\}\le\prod_{i=1}^d \overline G_{n,p'}(x_{u_i}).
\]
Indeed, if one factor attains the cap the inequality is immediate.
Otherwise it follows from~\eqref{eq:geometric} and $p/d\le p'$.
By~\eqref{eq:residual-inverse}, excluding $U$ leaves mean at most
$C+2$. Sampling without replacement gives the second bound $D$.

\emph{Averaging the number of deletions.}
The resulting bound is $D^{|T(\tau)|}$. Since membership in $T(\tau)$
has probability at most $ks/(2n)$ independently for each clause,
\[
   \E_{\rPhi} D^{|T(\tau)|}
       \le\exp\big(mks(D-1)/(2n)\big).
\]
Combining this with~\eqref{eq:preferred-pins} and its $2^s$ choices
of $\tau$ proves~\eqref{eq:tuple-inverse}. By~\eqref{eq:separated-mean},
if $\langle f\rangle>3L$, the tuple average for that assignment is
at least $(3L-n^{-1/2})^s$. Therefore
\[
 \E_{\rPhi}[\ind_{\mathcal E}\,\mu(\langle f\rangle>3L)]
 \le \frac{L^s+\exp(-s_{j-1}/20)}{(3L-n^{-1/2})^s}
 \le \exp(-0.9s).
\]
Markov's inequality for the conditional probability proves the lemma.
\end{proof}

\begin{proof}[Proof of Lemmas~\ref{lem:sat-message-moment} and~\ref{lem:capped}]\proofstart{lem:sat-message-moment}
First use $p=a_j$, $p'=a_{j-1}$, $C=16$ in
Lemma~\ref{lem:boundary-step}. At $j=0$ the bound holds pointwise
since $G_n^{a_0}\le\ee$. For every step the first choice of $D$ gives
\[
 \frac{\alpha k}{2}(D-1)\le 2\log k\,\big(a_*+(0.8)^d\big),
\]
so $L\le5$ for large $k$. Thus $3L\le16$ and induction gives the
first assertion for all $j\ge J$.

For the higher powers, take the smallest integer $l\ge0$ such that
$d^l a_*\ge B$. Start at depth $R-1-l\ge r_0+J$ with exponent $a_*$
and constant $16$. Use the second choice of $D$ for the next $l$
steps, taking $p=\min\{d p',B\}$ and replacing $C$ by $3L$ each
time. This gives a constant depending only on $B,k$. There are
$O(R+l)$ applications per setting. The losses in formula probability
sum to $o(1)$ even over the schedule, and the sum of the exceptional
Gibbs probabilities per setting is at most $\exp(-n^{1/6})$.
\end{proof}

\begin{corollary}[Empirical bounds after deleting clauses]\label{cor:boundary-deletions}
With high probability the three estimates of
Lemmas~\ref{lem:free-close}, \ref{lem:sat-message-moment} and~\ref{lem:capped}
hold after deleting any $(\log n)^{O(1)}$ clauses. For each resulting
formula $\Psi$, compute all probabilities in $\Psi$ and sample
$\sigma\sim\mu_\Psi$. Double the constants $16,C_{B,k},\delta$,
allow $2^{-0.89k}$ and $2^{-0.42kA}$ in the centred second and
$A$th moments, respectively, and allow a total exceptional
$\mu_\Psi$-probability of $\exp(-n^{1/7})$.
\end{corollary}
\begin{proof}
For $t$ deletions, $\mu_\Psi(\sigma)\le n^{10t}\mu(\sigma)$
pointwise. At each assignment at most $t n^{o(1)}$ summands change
in any empirical mean, by the degree bound. Each summand is at
most $n^{1/100}$, or $n^{o(1)}$ for the free inverse powers by
\eqref{eq:tail-fixed}, since deletions cannot increase ball sizes.
These bounds hold for every choice of deleted clauses and imply
the stated relaxations.
\end{proof}

\subsection{From an empirical moment to a bound at every incidence}
\label{sec:branch-uncap}

A bound on the mean of the capped powers could still allow one
extremely biased variable. A trail can choose that very variable,
and the final satisfiability test also requires a bound at every
clause. We therefore estimate a high power of \(G_n\) at one
prescribed root without the extra cap on the power and take a union bound. The high power is needed
only at this root.
To obtain an arbitrarily high
moment at one root, delete a fixed number $l$ of generations below
it. A power $p$ at the root costs only $p/d^l$ at each final
variable by~\eqref{eq:geometric}. The change of Gibbs distribution
costs a further $1/d$, independent of $p$.

\begin{lemma}[Deleting the first generations]\label{lem:branch-delete}
Let $\Psi$ be a fixed formula with a tree ball of depth $r$ at $v$.
For $1\le l<r$ set
\[
  I=B_{2l-1}^\Psi(v),\qquad S=B_{2l}^\Psi(v)\setminus I .
\]
Delete all clauses meeting $I$ to obtain $\Psi'$ and define
$\nu=\mu_{\Psi'}$, $x_u=q^{\Psi'}_{u,r-l}(\sigma)$ for $u\in S$.
If $p>0$ and $p/d^l+1/d\le a_*$, then
\[
 \mu_\Psi\!\left[G_n(q^\Psi_{v,r})^p\right]
    \le 2^{(p+1)|I|}
        \nu\!\left[\prod_{u\in S}G_n(x_u)^{a_*}\right].
\]
\end{lemma}
\begin{proof}
\emph{The root probability.}
In $\Psi'$ the depth-$(r-l)$ balls at $u\in S$ are disjoint
descendant trees. Thus $x_u$ is precisely the input at $u$ to
the calculation of $q^\Psi_{v,r}$. For a fixed assignment,
iterating~\eqref{eq:geometric} and~\eqref{eq:parent-reciprocal}
gives
\[
  G_n(q^\Psi_{v,r})^p\le 2^{p|I|}Y^{p/d^l},
  \qquad Y=\prod_{u\in S}G_n(x_u).
\]

\emph{The change of distribution.}
Write $Z_\Psi,Z_{\Psi'}$ for the sums of Gibbs weights. The ratio
$Z_\Psi/Z_{\Psi'}$ is the expectation under $\nu$ of the product
of the deleted weights. Fix an assignment on $I$ satisfying all
deleted clauses strictly above the last generation. We can choose
a distinct child in $I$ to satisfy each such clause. Under $\nu$
the spins on $I$ are uniform and independent of all other spins,
so this choice costs a factor $2^{-|I|}$.

Given this choice and the spins outside the descendant interiors
$\bigcup_{u\in S}B_{2(r-l)-1}^{\Psi'}(u)$, the bits at $u\in S$
are independent with probabilities $x_u$. Each remaining deleted
clause uses a disjoint set of $d$ such bits. Its conditional mean
weight is at least the product of $G_n(x_u)^{-1/d}$ over those
bits by~\eqref{eq:geometric}. Multiplying, averaging and using
Jensen's inequality gives
\[
 \frac{Z_\Psi}{Z_{\Psi'}}\ge 2^{-|I|}\nu[Y^{-1/d}],
 \qquad
 \frac{Z_{\Psi'}}{Z_\Psi}\le 2^{|I|}\nu[Y^{1/d}].
\]
The deleted weights are at most one. Hence the desired moment is
at most $2^{(p+1)|I|}\nu[Y^{p/d^l}]\nu[Y^{1/d}]$. The product
of expectations is at most $\nu[Y^{a_*}]$ by H\"older's inequality,
since $Y\ge1$ and $p/d^l+1/d\le a_*$.
\end{proof}

\begin{proof}[Proof of Lemma~\ref{lem:uncap}]\proofstart{lem:uncap}
Fix $p>0$ and set $r=R-1$. Choose a constant $l\ge1$ such that
$p/d^l+1/d\le a_*$. This is possible for every $p$ since
$1/d<a_*$ for large $k$. For large $n$ we have $r-l\ge r_0+J$.
Let $\mathcal H_l$ be the formula event of
Corollary~\ref{cor:boundary-deletions} and Lemma~\ref{lem:fixed-ball-tail},
with a deterministic upper bound $b_n=o(\log n)$ on the size of
every depth-$l$ variable ball. This event has high probability.

\emph{A prescribed root and deleted clause.}
Fix a setting, a variable $v$ and a clause label $a$ in the prefix.
For $\Psi=\Phi\setminus\{a\}$ we claim
\begin{equation}\label{eq:uncap-root}
 \E_{\rPhi}\left[\ind_{\mathcal H_l}\,
         \mu_\Psi[G_n(q^\Psi_{v,r})^p]\right]\le n^{o(1)} .
\end{equation}
Balls with a cycle contribute at most $2^p$. For a tree ball apply
Lemma~\ref{lem:branch-delete}. We have $|I|+|S|\le b_n$ and only
$O(b_n+1)$ clauses have been deleted, including $a$. By
Corollary~\ref{cor:boundary-deletions} we may require the residual
sample $\sigma\sim\nu=\mu_{\Psi'}$ to satisfy
\begin{equation}\label{eq:branch-residual-small}
 \frac1n\sum_{u\in V}G_n\big(q_{u,r-l}^{\Psi'}(\sigma)\big)^{a_*}
       \le32 .
\end{equation}
The error is at most
$2^{(p+1)b_n} n^{10a_* b_n}\exp(-n^{1/7})=o(1)$.

\emph{Exposing the final positions.}
In $\Psi$, first expose the ball to depth $l-1$ about $v$. This
determines $I$. Each still unseen clause has avoided the variables
at depths less than $l-1$. Reveal just the intersections of these
clauses with the variables at depth $l-1$. Keep the cases where
each nonempty intersection consists of one variable, as required on
the tree event. Now expose all clauses avoiding $I$, which determine
$\Psi'$, and sample $\sigma\sim\nu$. The number $b$ of unexposed
child positions in the last generation is determined and equals
$|S|$ on the tree event.

Retain $|I|+b\le b_n$ and~\eqref{eq:branch-residual-small}, but
drop the tests of $\mathcal H_l$ and of the larger ball being a tree.
Use the product from Lemma~\ref{lem:branch-delete} over the $b$
positions, counting repeats with multiplicity. This is a nonnegative
extension of the bound on the tree event. The remaining locations
are now independent between clauses and uniform without replacement
within each clause outside $I$. Indeed the exposure determining $I$
only queried earlier generations, and the residual sample uses none
of the unexposed positions. By~\eqref{eq:branch-residual-small}
the uniform mean of the factors outside $I$ is at most
$32n/(n-|I|)\le33$. Applying~\cite[Lemma~2.5]{WYYZ} within each
clause bounds the contribution by
$2^{(p+1)|I|}33^b=n^{o(1)}$. This proves~\eqref{eq:uncap-root}.

\emph{Restoring the sampling distribution.}
Since a violation has weight at least $n^{-10}$, pointwise
$\mu(\sigma)\le n^{10}\mu_\Psi(\sigma)$. For the prescribed $v,a$,
Markov's inequality and~\eqref{eq:uncap-root} give
\[
 \E_{\rPhi}\!\left[\ind_{\mathcal H_l}\,
       \mu\big(G_n(q^{-a}_{v,r})>n^\zeta\big)\right]
       \le n^{10-p\zeta+o(1)} .
\]
Sum over the polynomially many settings, labels and variables.
For any fixed $c>0$, choose $p$ so that the sum is at most
$n^{-2c}$. A second application of Markov's inequality shows that,
with high probability over the formula, the conditional failure
probability at every setting is at most $n^{-c}$. Taking a diagonal
sequence over the positive integers $c$, as in Section~\ref{sec:combine},
gives the claim.
\end{proof}

\section{Controlling the exceptional turns}\label{sec:paths}

Assume~\eqref{eq:input} and take \(k\) sufficiently large. Write
\(\mathbb P=\mathbb P_{n,m}\), \(m=\lfloor\alpha n\rfloor\), for the
distribution of the entire signed formula and \(\E\) for the corresponding
expectation. At a fixed step \(t\) let \(\Phi=\Phi_t\) be the prefix
through the active batch \(\cC_*=\cC_{*,t}\). Conditional on this formula,
the pair \(z=(\sigma^1,\sigma^2)\) has distribution
\[
  \Pi=\mu^{\otimes2},\qquad \mu=\mu_{\Phi,\boldsymbol\theta(t)} .
\]
Each clause \(a\) gives weight \(1-\theta_a\ge n^{-10}\) to a violation.
All distances and degrees below refer to the current prefix.

Recall the costs in~\eqref{eq:sat-turn-cost}. Write \(W(w,z)\) for their
sum along a valid trail \(w=(a_0,i_0,\ldots,a_h,i_h)\) with \(h=h(w)\)
moves. No incidence is repeated, including \((a_0,i_0)\). For a cap \(M\)
on the number of moves, the row weights in~\eqref{eq:sat-weighted-current}
are determined by
\[
 D_a=(\log 2)\max_{w:\,a_0=a,\ 1\le h(w)\le M}
              (W(w,z)-kh(w)/50)_+,\qquad
 \mathcal V=\sum_{a\in\cC_*}\exp(2D_a).
\]
The maximum includes zero coefficients and is zero for an empty family.

Our goal is Proposition~\ref{prop:super-rows}. Recall from~\eqref{eq:paths-goal}
that for any fixed \(\Lambda\ge1000\) and \(B\ge100\), with
\(M=\lceil\Lambda(\log n)/k\rceil\), we must prove
\[
 \Pi[\mathcal V]\le n^7,\qquad
 \Pi(\mathcal V>n(\log n)^k)\le n^{-B}
\]
simultaneously at all steps, with high probability over the formula.
The lower bound on \(k\) must be independent of \(\Lambda\) and \(B\).

Even a bound of order \(n(\log n)^C\), with \(C<k\), on the mean
of \(\mathcal V\) would give only an inverse power of \(\log n\) at the desired threshold
by Markov's inequality. Taking a high power of \(\mathcal V\) introduces
terms in which the same starting clause is used repeatedly. We first
control how much a single clause can contribute. Once all row weights
are moderate, a large sum must come from many clauses, and we will
be able to choose many of them far apart.

For a single row the crucial distinction is between the randomness
of the signed formula and that of the sampled pair. A bound on the
centred moments in Lemma~\ref{lem:free-close} requires \(k\) to be
large in terms of the moment order. We can afford this for a fixed
moment of the free computation, since the exceptional formulas
need only have probability \(o(1)\). For the conditional error
\(n^{-B}\), we instead take a high moment of the \emph{change}
in an ordinary turn when its free inputs are replaced by the
boundary probabilities. At fixed \(k\), we can make these inputs
as close in empirical mean as required by choosing \(r_0\) large
enough. The inverse moments from Section~\ref{sec:boundary} control
the effect of small denominators in this comparison.

\subsection{The cost of a neighbourhood and the cost of its boundary}
\label{sec:row-lists}

With \(R\) as in~\eqref{eq:bdef}, set \(r=R-1\). At a clean slot \((a,v)\)
the branch in Lemma~\ref{clean} has depth \(r\). Recall from
Section~\ref{sec:boundary}, in particular~\eqref{eq:conditional-branch},
that \(q^{-a}_{v,r}(\sigma^j)\) is the
probability of spin \(+1\) at \(v\) in \(\Phi\setminus\{a\}\), conditional
on \(\sigma^j\) outside \(B_{2r-1}^{\Phi\setminus\{a\}}(v)\).
The falsification probability \(b_{av}^j\) is this value if
\(s_{av}=+1\) and its complement otherwise. For comparison use the
same sign and the free marginal \(p^{\circ,-a}_{v,r_0}\) in
\(\Phi\setminus\{a\}\), at a fixed depth \(r_0\le r\) chosen below.
Use this free value in both copies.

At a singleton turn \(s\), write \(\mathbf b\) for its list of clean-slot
probabilities and \(\mathbf b^\circ\) for the free list. Write \(\xi\)
for the spins of both assignments at the one or two trail variables of
the turn. With \(d_0=\lceil4\cdot2^k\log k\rceil\),
\(P_i=\ind\{d_i\le d_0\}\) and \(\eta=2^{-k/3}\), define
\[
 U_s(\mathbf b,\xi)=
 \begin{cases}
  \eta^{-1}\max(1,d_i/d_0)(F_{aib}-P_i), &s=(a,i,b),\\
  \eta^{-1}(2^k C_{iaj}+\theta_a s_{ai}s_{aj}), &s=(i,a,j).
 \end{cases}
\]
Here \(F_{aib},C_{iaj}\) are given by~\eqref{F},~\eqref{C}.
For \([x]=\lceil\log_2\max(1,x)\rceil\), the actual cost is
\([|U_s(\mathbf b,\xi)|]\). Define
\begin{align*}
 w_s^\circ&=\left[2\max_\xi |U_s(\mathbf b^\circ,\xi)|\right],\\
 w_s^\partial&=\left[2\max_\xi
       |U_s(\mathbf b,\xi)-U_s(\mathbf b^\circ,\xi)|\right].
\end{align*}
Maximising over \(\xi\) makes the first cost independent of the samples.
In the difference the two computations use the same \(\xi\).
The number of nonsingleton positions is
controlled by the excess of the exposed graph, so we can charge
their full costs to the boundary. For each such group \(J\), set
\(w_J^\circ=0\) and
\(w_J^\partial=w_J\). Summing over the groups gives
\begin{equation}\label{eq:split-cost}
              W(w,z)\le W^\circ(w)+W^\partial(w,z),
\end{equation}
since the magnitude of the actual deviation is at most twice the larger
of the free deviation and the change due to the boundary.

\paragraph{Choice of moments.}
We use the centred moment of order \(A\) from Section~\ref{sec:boundary}.
Set
\[
 P=10^6,\qquad A=100P,\qquad Q=(B+1)P,\qquad
 p_*=64Q,\qquad \zeta=1/(100p_*).
\]
Take \(r_0\) from Lemma~\ref{lem:free-close} at inverse moment \(p_*\)
and tolerance \(\delta>0\). We will choose \(\delta\) sufficiently small
in terms of \(k,Q\) only. Let \(\mathcal U\) be the event for the sampled
pair that at every incidence \((a,v)\), for \(j=1,2\),
\[
 G_n(q^{-a}_{v,r}(\sigma^j))\le n^\zeta,\qquad
 G_n(x)=\min\{n^{10},1/\min(x,1-x)\}.
\]
Write \(\mathcal H\) for the common formula event of
Lemmas~\ref{lem:sat-small-ball},~\ref{lem:sat-radius},
\ref{lem:long-surplus}, Corollary~\ref{cor:boundary-deletions}
and Lemma~\ref{lem:uncap}, taking the error there to be \(n^{-(2B+1)}\). A union bound over
the two copies gives \(\Pi(\mathcal U^c)\le n^{-2B}\)
at every step. Thus \(\mathbb P(\mathcal H)=1-o(1)\). We use the
corollary for at most \((\log n)^4\) deletions.

\paragraph{Separated lists.}
Write \(T_j\) for the variables of a trail \(w_j\), including its
terminal variable. A list is \emph{separated} if the sets \(T_j\)
have pairwise incidence distance greater than \(4R+4\). In particular
the exposed graphs \(\Gamma_{T_j}\) of Section~\ref{sec:branches} are
disjoint. For a cost \(X\), an exponent \(p\) and a positive integer \(l\),
set
\[
 \mathcal T_l(X,p)=
 \sum_{(w_1,\ldots,w_l)\ {\rm separated}}
       2^{\,p\sum_{j=1}^l(X(w_j)-kh(w_j)/500)} .
\]
The sum ranges over ordered lists of valid trails with
\(1\le h(w_j)\le M\), starting at any clauses of the prefix. All the
costs in this sum use the same sampled pair when they depend on \(z\).
For a fixed pattern of returns, the count of labels weighted
by the probability of the prescribed incidences grows by a
factor at most \((1+\alpha)k^2\) per move. The factor
\(2^{-pkh/500}\) pays for this growth. We use only a fraction of
the allowance \(kh/50\) in \(D_a\), so a bound on the discounted
cost also forces every positive maximiser to be short. This will
let us select separated trails by choosing their starting clauses
far apart.

\begin{lemma}[\prooflink{lem:family}{Moment bound for separated trails}]\label{lem:family}
For each of the choices
\[
 (X,p,\mathcal I)=(W,P,1),\qquad(W^\circ,P,1),\qquad
                    (W^\partial,Q,\ind_{\mathcal U})
\]
and every \(1\le l\le\lceil\log n\rceil\), uniformly in the step,
\begin{equation}\label{eq:family}
   \E\big[\ind_{\mathcal H}\Pi[\mathcal I\mathcal T_l(X,p)]\big]
              \le \big(n(\log n)^{C_*}\big)^l .
\end{equation}
Here \(C_*\) is absolute and \(n\) is sufficiently large in terms of
the fixed parameters.
\end{lemma}

\subsection{From separated trails to row weights}

We will use Lemma~\ref{lem:family} in two ways. With \(l=1\) the
free and boundary estimates rule out a single very large row.
With \(l=\lceil\log n\rceil\) the estimate for \(W\) turns a saving
of a power of \(\log n\) per row into a probability smaller than any
inverse polynomial. All these rows are evaluated at the same pair
of assignments.

\begin{lemma}[Choosing starting clauses]\label{lem:row-choice}
On \(\mathcal H\), suppose that for both \(X=W^\circ,W^\partial\)
and every valid trail with \(1\le h\le M\),
\begin{equation}\label{eq:row-cutoff}
         (\log 2)(X(w)-kh/500)\le(\log n)/20000 .
\end{equation}
Then \(D_a\le10^{-4}\log n\) for all \(a\).
If \(\mathcal V>n(\log n)^k\), for \(l=\lceil\log n\rceil\) we have
\begin{equation}\label{eq:many}
             \mathcal T_l(W,P)\ge \big(n(\log n)^k/2\big)^l .
\end{equation}
\end{lemma}
\begin{proof}
By~\eqref{eq:split-cost},
\[
 (\log 2)(W(w,z)-kh/50)
 \le 10^{-4}\log n-(\log 2)(1/50-2/500)kh .
\]
This proves the bound on \(D_a\). For each \(a\) with \(D_a>0\), fix
a maximising trail \(w_a\). Its length in moves is less than
\(0.01(\log n)/k\), so its variables are within incidence distance
\(0.021(\log n)/k\) of \(a\) for large \(n\).
Starting clauses at mutual distance greater than \(0.06(\log n)/k\)
therefore give separated trails, since \(R=O(\log\log n)\).

Choose \(l\) such active clauses successively, retaining only positive
\(D_a\). Each previous choice excludes at most \(n^{1/6}\) clauses by
Lemma~\ref{lem:sat-small-ball}, each of weight \(\exp(2D_a)\le n^{0.02}\).
At each choice the total available weight is at least
\[
  \mathcal V-m-l n^{1/6+0.02}\ge n(\log n)^k/2 .
\]
The sum of products of weights over these ordered lists is thus at least
the right-hand side of~\eqref{eq:many}. Each product is counted with at
least that weight in \(\mathcal T_l(W,P)\) because \(P\ge2\) and
\(W(w_a,z)-kh(w_a)/50>0\).
\end{proof}

\begin{proof}[Proof of Proposition~\ref{prop:super-rows} assuming Lemma~\ref{lem:family}]\proofstart{prop:super-rows}
At a fixed step \(\mathcal V\le m+\mathcal T_1(W,P)\), by considering a
maximiser for each positive \(D_a\). Thus
\(\E[\ind_{\mathcal H}\Pi[\mathcal V]]\le n^{1+o(1)}\).
The probability on \(\mathcal H\) of failure of the first bound
in~\eqref{eq:paths-goal} is at most \(n^{-6+o(1)}\).

For the second bound let \(E^\circ\) and \(E^\partial\) denote failure
of~\eqref{eq:row-cutoff} for the free and boundary costs, respectively.
Failure contributes more than \(n^{p/20000}\) to \(\mathcal T_1(X,p)\).
By~\eqref{eq:family} with \(l=1\),
\[
 \mathbb P(\mathcal H\cap E^\circ)\le n^{-49+o(1)},\qquad
 \E[\ind_{\mathcal H}\Pi(\mathcal U\cap E^\partial)]
             \le n^{1-50(B+1)+o(1)} .
\]
The event \(E^\circ\) concerns the formula alone. Outside both events,
Lemma~\ref{lem:row-choice} and~\eqref{eq:family} with
\(l=\lceil\log n\rceil\) bound the joint probability, on \(\mathcal H\),
of \(\mathcal V>n(\log n)^k\) by
\[
      \big(2(\log n)^{C_*-k}\big)^l=n^{-\omega(1)}
\]
for \(k>C_*+1\). Consequently on \(\mathcal H\setminus E^\circ\),
except for a set of formulas of probability at most \(n^{-10}\),
\(\Pi(\mathcal U\cap\{\mathcal V>n(\log n)^k\})\le n^{-B}/2\)
by Markov's inequality. Adding \(\Pi(\mathcal U^c)\le n^{-2B}\)
proves the conditional bound. A union bound over the \(n^{3+o(1)}\)
or fewer steps gives both claims on an event of high probability.
\end{proof}

\subsection{Deleting the clauses meeting a list of trails}
\label{sec:row-delete}

Consider a literal in a side clause of a trail. Its location is
initially uniform among the available variables, but sampling the
boundary spins from the formula containing that clause can bias
the conditional distribution of the location. We delete all clauses
meeting the trail variables so that the remaining formula and a
sample from it can be fixed before we choose these locations.
A bound of \(n^{10}\) per restored clause would be too costly.
Instead we bound the conditional mean of each restored weight
from below by averaging over its clean roots. The reciprocals
of these lower bounds already occur in the turn estimates.

Fix a separated list and write \(T=\bigcup_j T_j\),
\(\mathcal D=\cC(T)\) for all clauses meeting \(T\).
Delete \(\mathcal D\), retaining all \(n\) variables and the parameters
of the remaining clauses. Set
\[
  \Phi'=\Phi\setminus\mathcal D,\qquad
  \boldsymbol\theta'=\boldsymbol\theta(t)|_{\Phi'},\qquad
  \nu=\mu_{\Phi',\boldsymbol\theta'} .
\]
For \(a\in\mathcal D\) write \(S_a\) for its clean slots as in
Lemma~\ref{clean} for the unique trail it meets. Let \(b_{av}(\sigma)\)
be the probability of falsifying the literal at a clean slot, given
the frontier spins of \(\sigma\) in its tree. Set
\[
 H_a(\sigma)=\left(1-\theta_a\prod_{v\in S_a}b_{av}(\sigma)\right)^{-1},
 \qquad N(\sigma)=\prod_{a\in\mathcal D}H_a(\sigma) .
\]
An empty product equals one, so even when \(S_a=\varnothing\)
we have \(1\le H_a\le n^{10}\).

\begin{lemma}[Change of distribution]\label{lem:remove}
All the clean-slot probabilities, both with the sampled boundary and
with free boundary, can be computed in \(\Phi'\). For any nonnegative
function \(f\) of a pair of assignments,
\begin{equation}\label{eq:remove}
       \Pi[f]\le \nu^{\otimes2}[f]\,\nu[N]^2
                 \le \tfrac12\big(\nu^{\otimes2}[f^2]+\nu[N^4]\big).
\end{equation}
\end{lemma}
\begin{proof}
By Lemma~\ref{clean} and separation, the attaching clause at the root
is the only deleted clause incident to an internal variable of each
clean tree. Its depth-\(r\) neighbourhood after removing that clause
is unchanged by further deletions. This also applies at depth \(r_0\le r\).

Under \(\nu\), condition on all spins outside the clean tree interiors.
The interiors are then independent. All unclean slots have fixed spins.
Distinct deleted clauses use disjoint sets of clean roots.
Hence the conditional expectations of the weights \(W_a\), \(a\in\mathcal D\),
multiply. Each is at least \(H_a^{-1}\), since a violation requires
every clean root to falsify its literal. It follows that
\[
 \frac{Z_{\Phi,\boldsymbol\theta(t)}}{Z_{\Phi',\boldsymbol\theta'}}
    =\nu\left[\prod_{a\in\mathcal D}W_a\right]
    \ge\nu[N^{-1}]\ge 1/\nu[N].
\]
Since \(W_a\le1\), this gives \(\mu(\sigma)\le\nu[N]\nu(\sigma)\)
pointwise. Apply it to both copies and use \(2xy\le x^2+y^2\)
and Jensen's inequality for the last bound in~\eqref{eq:remove}.
\end{proof}

\paragraph{The data from the remaining formula.}
We can evaluate both terms in~\eqref{eq:remove} with a single pair
\(z=(\sigma^1,\sigma^2)\sim\nu^{\otimes2}\), using \(N(\sigma^1)^4\)
in the second term. In \(\Phi'\) form the three arrays
\[
 q_v^j=q^{\Phi'}_{v,r}(\sigma^j)\quad(j=1,2),\qquad
 q_v^\circ=p^{\circ,\Phi'}_{v,r_0}.
\]
As in Section~\ref{sec:boundary}, use \(1/2\) if the corresponding ball
contains a cycle. Denote by \(\widehat q_v^j\) the projection of \(q_v^j\)
onto \([n^{-\zeta},1-n^{-\zeta}]\). The event \(\mathcal U\) still
tests the pair in the original prefix. On that event the projection
leaves all clean-slot probabilities unchanged by Lemma~\ref{lem:remove}. We use this projection only in
the boundary cost with indicator \(\ind_{\mathcal U}\).
The normalising term \(N(\sigma^1)^4\) always uses \(q^1\) itself.

Call three arrays \(\mathbf q=(q^1,q^2,q^\circ)\) of probabilities admissible if the
following empirical estimates hold, with \(\langle x\rangle=n^{-1}\sum_v x_v\)
and \(a_*=(1000\log k)^{-1}\). For each \(x=q^1,q^2,q^\circ\), require
\begin{equation}\label{eq:admissible-arrays}
   \left\langle |x_v-1/2|^A\right\rangle\le 2^{-0.42 k A},\qquad
   \left\langle G_n(x_v)^{a_*}\right\rangle\le32 ,
\end{equation}
and for \(j=1,2\), require
\begin{equation}\label{eq:super-good}
 \left\langle |\widehat q_v^j-q_v^\circ|\right\rangle\le3\delta,\qquad
 \left\langle G_n(\widehat q_v^j)^{p_*}+G_n(q_v^\circ)^{p_*}\right\rangle
                      \le C_{k,Q}.
\end{equation}
On \(\mathcal H\), if \(|\mathcal D|\le(\log n)^4\), these tests fail
with \(\nu^{\otimes2}\)-probability \(O(\exp(-n^{1/7}))\) by
Corollary~\ref{cor:boundary-deletions}. Here \(r=R-1\ge r_0+J\)
for sufficiently large \(n\), since the number of levels \(J\) needed
in Lemma~\ref{lem:sat-message-moment} is at most
\((\log\log n)/\log((k-1)/32)+O_k(1)\). Also, the projection changes
each probability by at most \(n^{-\zeta}\), and
\[
 G_n(\widehat q_v^j)^{p_*}
             =\min\{G_n(q_v^j)^{p_*},n^{1/100}\}.
\]
The constant \(C_{k,Q}\) is independent of \(\delta\). Crucially, all
these tests use only the remaining formula and its samples.

\subsection{Single turns at independent locations}
\label{sec:row-fresh}

Fix any admissible \(\mathbf q\). In the following experiment, a
\emph{fresh slot} is an independent pair
\[
       (v,s)\sim {\rm Unif}([n])\otimes{\rm Unif}(\{-1,1\}).
\]
For an array \(x\), the corresponding falsification probability is
\(b(x)=x_v\) if \(s=+1\) and \(1-x_v\) otherwise. All arrays at one slot
use the same pair \((v,s)\). Different slots are independent. In
particular, the two probabilities in a slot may be strongly correlated.
Write \(\E_*\) and \(\|\cdot\|_p\) for expectation and the \(L^p\) norm
in this experiment, including independent fair signs at the trail
variables in deleted clauses. We justify use of this experiment for the
actual lists in Section~\ref{sec:row-exposure}.

\begin{lemma}[One clause]\label{lem:fresh-one}
For \(k/2\le s\le k\) fresh slots and \(x=q^1,q^2,q^\circ\), set
\[
 u=\theta_a\prod_{j=1}^s b_j(x),\qquad H=(1-u)^{-1},\qquad h=\log H .
\]
For \(1\le p\le16P\) we have
\(\E_*[H^p]\le 1+C_p2^{-s}\) and \(\|h\|_p\le C_p2^{-s}\).
Here and below constants denoted by \(C\) may change between bounds.
Subscripts indicate the allowed dependencies, so \(C_p\) is independent
of \(k\) for large \(k\).
\end{lemma}
\begin{proof}
For one slot, \(\E_* b^2=1/4+\langle(x_v-1/2)^2\rangle\le1/3\).
By~\eqref{eq:admissible-arrays} the inverse moment of order \(a_*\) is at most
\(32\). Since \(p/s\le a_*/32\) for \(p\le32P\) and sufficiently
large \(k\), Lemma~\ref{lem:clause-moment} gives the first estimate
even up to \(32P\).
For \(p\le16P\), \(\|b\|_{2p}\le1/2+2^{-0.42k}\) since \(2p\le A\).
Consequently \(\|u\|_{2p}\le2\cdot2^{-s}\). Use \(h\le uH\) and
Cauchy--Schwarz to conclude.
\end{proof}

For a singleton clause turn use \(k-2\) fresh slots. For a singleton
variable turn at \(i\) use \(k-1\) fresh slots in each of the \(d_i-2\)
side clauses, with independent signs at \(i\). Write \(\mathbf b\),
\(\widehat{\mathbf b}\), \(\mathbf b^\circ\) for the resulting pairs of
lists using respectively \(q^1,q^2\), their projections, and \(q^\circ\)
twice. For either of the first two costs in Lemma~\ref{lem:family}
we bound the singleton cost by
\[
  \omega_s(X)=\left[2\max_\xi |U_s(\mathbf x,\xi)|\right],
  \qquad
  \mathbf x=
  \begin{cases}
     \mathbf b & X=W,\\
     \mathbf b^\circ & X=W^\circ .
  \end{cases}
\]
For \(X=W^\partial\) use
\[
  \omega_s(W^\partial)=
   \left[2\max_\xi |U_s(\widehat{\mathbf b},\xi)
                         -U_s(\mathbf b^\circ,\xi)|\right].
\]
To see why the signs matter, consider a variable with
\(d_i\asymp 2^k\log k\) and suppose each \(h_c^j\) is of order \(2^{-k}\).
Summing their absolute values gives order \(\log k\), whereas
we want a deviation below \(\eta=2^{-k/3}\). Given the child inputs,
the signs at the variable are still independent and fair. The linear
terms in~\eqref{Fbound} therefore have typical size
\(\sqrt{d_i}\,2^{-k}\), and the quadratic remainder is
\(O(d_i2^{-2k})\). Both are much smaller than \(\eta\).

\begin{lemma}[Fixed moments of the turn costs]\label{lem:fresh-turns}
For \(X=W,W^\circ\), at a singleton clause turn or a singleton variable
turn with \(d_i\le d_0\),
\[
                \E_*[2^{2P\omega_s(X)}]\le2 .
\]
At a singleton variable turn with \(d_i>d_0\), the bound is
\(\exp(C_P(k+\log(1+d_i)+2^{-k}d_i))\).
\end{lemma}
\begin{proof}
Fix \(\xi\). Use superscripts \(1,2\) for the two copies in the
calculation, including when both use the same free values.
For a clause turn, condition on the subset preceding the marker
in~\eqref{C}. After scaling by \(2^{k-2}\), the product there has
one factor \(2b^1\) or \(2b^2\) per slot. Each differs from one in
\(L^{4P}\) norm by at most \(2^{1-0.42k}\). Telescoping the product
and using independence between slots, its difference from one has
\(L^{4P}\) norm \(O(k2^{-0.42k})\), uniformly in the subset.
For the denominators of~\eqref{C}, with \(u^j,H^j\) as in
Lemma~\ref{lem:fresh-one},
\[
  1\le (L_a^1L_a^2)^{-1}\le H^1H^2,\qquad
  (L_a^1L_a^2)^{-1}-1\le(u^1+u^2)H^1H^2 .
\]
By Lemma~\ref{lem:fresh-one}, \(\|H^1H^2\|_{4P}=O_P(1)\) and
\(\|u^j\|_{4P}=O(2^{-k})\). H\"older's inequality and averaging over
the marker order give
\(\|2^kC_{iaj}+\theta_a s_{ai}s_{aj}\|_{2P}\le2^{-0.4k}\).

At a variable turn, condition on the child locations and signs in
every side clause \(c\). Each sum
\(\Lambda_i^j=\sum_{c\sim i,\,c\ne a,b}s_{ci}h_c^j\)
in~\eqref{Fbound} then has independent fair signs at \(i\).
The moment inequality for sums of independent signs, followed by
the triangle inequality for the sum of squares, gives
\[
 \|\Lambda_i^j\|_{4P}
 \le C_P\Big(\sum_{c\sim i,\,c\ne a,b}\|h_c^j\|_{4P}^2\Big)^{1/2}
 \le C_P\sqrt{d_i}\,2^{-k}.
\]
The quadratic term of~\eqref{Fbound} has \(L^{4P}\) norm at most
\(C_Pd_i2^{-2k}\) by the \(8P\)-th moment of \(h_c^j\).
Also \(F_{aib}\le\prod_{c\sim i,\,c\ne a,b}H_c^1H_c^2\).
By independence across clauses and Cauchy--Schwarz within each clause,
\(\|F_{aib}\|_{4P}\le\exp(C_P2^{-k}d_i)\).
For \(d_i\le d_0\) this is \(k^{O_P(1)}\). Thus
\[
 \|F_{aib}-1\|_{2P}
 \le (1+\|F_{aib}\|_{4P})\|\log F_{aib}\|_{4P}\le2^{-0.4k}
\]
for large \(k\).

In both cases the corresponding deviation \(\Delta_\xi\) before
division by \(\eta=2^{-k/3}\) has \(L^{2P}\) norm at most \(2^{-0.4k}\).
As \(2^{[x]}\le\max(1,2x)\), the bound on the moment of the cost is
\(1+\sum_\xi (4\|\Delta_\xi\|_{2P}/\eta)^{2P}\le2\), with at most
sixteen choices of \(\xi\). For \(d_i>d_0\) use \(P_i=0\) and the
same product bound on \(F_{aib}\), including the scaling
\(\eta^{-1}d_i/d_0\).
\end{proof}

The order \(Q=(B+1)P\) can be arbitrarily large after \(k\)
has been fixed. For this estimate we use a different source of
smallness. For bounded degrees, each turn depends on a bounded
number of inputs. By increasing \(r_0\) we can make the change in
these inputs arbitrarily small in probability. The inverse moments
control the rare cases where a small denominator amplifies the change.

\begin{lemma}[High moments of the boundary cost]\label{lem:boundary-turn}
At a singleton variable turn of any degree,
\[
   \E_*[2^{2Q\omega_s(W^\partial)}]\le\exp(C_{k,Q}(1+d_i)).
\]
For every fixed integer \(D_*\), if \(\delta\) is sufficiently small
in terms of \(k,Q,D_*\), this expectation is at most two at all
singleton clause turns and singleton variable turns with \(d_i\le D_*\).
The constant in the first estimate is independent of \(D_*,\delta\).
\end{lemma}
\begin{proof}
A clause reciprocal \(H_a\) is at most \(G_n(x_v)\) for any one of
its clean slots. Thus by~\eqref{eq:super-good}, the \(p_*\)-th moments
of the reciprocals in both the projected and free computations are
bounded by \(C_{k,Q}\). In~\eqref{F} and~\eqref{C} the numerators
have modulus at most one. Apply Cauchy--Schwarz to the two reciprocals
of each clause and use independence between clauses. Since \(p_*=64Q\),
for \(\mathbf x=\widehat{\mathbf b},\mathbf b^\circ\) we obtain
\[
  \E_*\max_\xi |U_s(\mathbf x,\xi)|^{4Q}
                 \le \exp(C_{k,Q}(1+d_i)),
\]
using \(d_i=0\) in this display for a clause turn. This proves the
first bound and gives a uniform second moment of
\(2^{2Q\omega_s(W^\partial)}\) for bounded degrees.

For the latter turns the number of inputs is bounded. By~\eqref{eq:super-good}
and Markov's inequality, their maximum change tends to zero in
probability as \(\delta\) decreases, uniformly over admissible arrays.
To pass this to the turn functions, restrict all reciprocals in both
computations to be at most a large constant. The probability of the
discarded event tends to zero uniformly as the constant increases.
On the retained set the denominators are bounded away from zero,
so~\eqref{F} and~\eqref{C} are uniformly continuous on a compact set,
allowing all \(\theta_a\in[0,1]\) subject to these restrictions.
Consequently the probability that the largest change of \(U_s\)
exceeds \(1/2\) tends to zero. Otherwise the cost is zero. The second
moment bound now implies convergence of the stated expectation to one.
\end{proof}

\subsection{Exposing a prescribed list}\label{sec:row-exposure}

We now connect the independent experiment to lists in the random formula.
Fix an ordered list \(\mathbf w=(w_1,\dots,w_l)\) of variable and clause
labels with \(h_j=h(w_j)\) moves, using distinct incidences within each
trail and disjoint labels across trails. Separation requires these
conditions. Let \(\mathcal E_{\mathbf w}\) be the event that the prefix
contains the \(2h+l\) prescribed incidences, where \(h=\sum_j h_j\).
Below we condition on \(\mathcal E_{\mathbf w}\) whenever it has positive
probability. Set
\[
          u=l+kh/\log n,\qquad
          I_a=\partial a\cap T,\qquad I=(I_a)_{a\in\Phi}.
\]
Exposing \(I\) determines the set of removed clauses
\(\mathcal D=\{a:I_a\ne\varnothing\}\) and the degrees \(d_i\) for
\(i\in T\). Give the remaining slots of each removed clause a uniformly
random order. 

There is one more dependence to remove. Even after deleting the
clauses, conditioning two slots in different clauses to be clean
would rule out their having the same root. More generally, deciding
which slots are clean requires exploring the very locations we
want to average. Instead we specify a candidate set of clean slots
and a candidate set of exceptional positions. The true choice gives
an upper bound on the weight, so by nonnegativity we can sum over
all candidates without testing which one is correct. The excess
bound makes this affordable, since we need to specify only the
exceptions to the ordinary pattern.

\paragraph{What to record.}
A description specifies which positions in each
\((i_0,a_1,\dots,a_{h_j},i_{h_j})\) belong to nonsingleton groups
and which of the slots outside \(T\) in each removed clause are clean.
Call the indicated nonsingleton positions selected, and write \(T_*\)
for the variables at selected positions. We only need the union of
these positions, since~\eqref{special} bounds the product over their
groups. The unselected positions are singleton turns, denoted by
\(\mathcal O\).

\begin{lemma}[Number of descriptions]\label{lem:row-description}
On \(\mathcal H\) for a separated list, the true description has the
following properties.
\begin{enumerate}
\item Both endpoints and all visits to vertices repeated in
\((i_0,a_1,\dots,a_{h_j},i_{h_j})\) are selected.
There are \(O(u)\) selected positions in total. The number of returns
to previously visited vertices, even counting the initial clauses, is
\(O(u)\).
\item There are \(O(u)\) unclean slots outside \(T\) and \(O(u)\)
removed clauses with fewer than \(k-2\) clean slots. The number \(b\)
with fewer than \(k/2\) clean slots satisfies \(b\log n\le50h\).
\item Each singleton clause receives itself, with \(k-2\) clean slots.
Each singleton variable receives all its side clauses, each meeting
\(T\) just there and having \(k-1\) clean slots. The sets received
by different singletons are disjoint. The remaining set
\(\mathcal D_*\) of removed clauses contains every clause assigned
to a nonsingleton group and has size at most
\(O(u)+\sum_{i\in T_*}d_i\).
\end{enumerate}
All constants in these counts are absolute. For fixed \(I\) with
\(d_i\le\log n\) on \(T\), at most \((\log n)^{Cu}\) descriptions
satisfy these restrictions for an absolute \(C\).
\end{lemma}
\begin{proof}
Write \(K_j\) for the excess of \(\Gamma_{T_j}\). By
Lemma~\ref{lem:long-surplus}, \(\sum_j(1+K_j)=O(u)\). The full
trail including its initial incidence is a connected subgraph of
\(\Gamma_{T_j}\). Each return along a new edge increases its excess
by one. This bounds the number of returns, and the assertions about
selection follow from Definition~\ref{links} and Lemma~\ref{count}.

In the pruned graph \(C_{T_j}\) of Lemma~\ref{clean}, the positive
parts of the degrees minus two sum to at most \(2K_j\).
Each clause on \((i_0,a_1,\dots,a_{h_j},i_{h_j})\) has at least two
neighbours in \(T_j\), so every unclean slot outside \(T_j\) there
counts towards this sum. Any other removed clause having such a slot
survives pruning, with an incidence to \(T_j\) outside the trail.
There are at most \(2+2K_j\) such incidences since every internal
variable already uses two trail incidences. Summing the surviving
degrees of those clauses gives \(O(1+K_j)\) further unclean slots.
A clause with fewer than \(k-2\) clean slots has pruned degree at
least three, so the same degree sum bounds their number. The estimate
on \(b\) follows directly from Lemma~\ref{lem:long-surplus}.

Proposition~\ref{fact} gives the assignments to singletons. Any
remaining clause either occurs at a selected position or meets a
variable in \(T_*\), including clauses meeting only a terminal variable.
This proves the bound on \(|\mathcal D_*|\).
Finally there are \(2h+l\) positions and at most
\(k|\mathcal D|\le k(h+l)\log n\) slots. Both counts are at most
\((\log n)^4\) for sufficiently large \(n\), since \(l\le\lceil\log n\rceil\)
and \(h_j\le M\). Specifying \(O(u)\) positions and \(O(u)\) unclean
slots among these choices proves the last assertion.
\end{proof}

\paragraph{The sum over possible descriptions.}
Given \(I\), keep the descriptions satisfying the counts, endpoint
and repetition rules in Lemma~\ref{lem:row-description}, with sufficiently
large absolute constants in its \(O(u)\) bounds. Require that every removed clause
meet just one \(T_j\), that \(d_i\le\log n\) on \(T\), and that
\(|\mathcal D|\le(\log n)^4\). These tests use \(I\), the prescribed
labels and the proposed description alone. In particular for the
singleton turns we require the exact slot counts and disjointness
in the lemma. For \(\mathcal D_*\), the complement of the sets given
to singletons, we test only its size bound. The containment of the
actual nonsingleton clause sets is used only for the true description.
Denote the resulting set by \(\mathfrak D(I)\), taking
it to be empty if any test on \(I\) fails.

Recall the three estimates in Lemma~\ref{lem:family}. For \(W,W^\circ\)
we use \(p=P\), \(\mathcal I=1\). For \(W^\partial\) we use \(p=Q\),
\(\mathcal I=\ind_{\mathcal U}\). Given \(\mathfrak d\in\mathfrak D(I)\)
and admissible \(\mathbf q\), use the fresh slots of
Section~\ref{sec:row-fresh} in the indicated clean locations to evaluate
\begin{equation}\label{eq:row-majorant}
 \mathcal R_{\mathfrak d}=
     \prod_{s\in\mathcal O}2^{2p\omega_s(X)}
     \prod_{a\in\mathcal D_*}(\widetilde H_a^1\widetilde H_a^2)^{2p}
           +\prod_{a\in\mathcal D}(H_a^1)^4 .
\end{equation}
Here \(H_a^j=(1-\theta_a\prod_{v\in S_a}b_{av}^j)^{-1}\) uses the raw
array \(q^j\), with one factor per indicated slot even if locations
coincide. For \(X=W\) the factors \(\widetilde H_a^j\) equal \(H_a^j\).
For \(X=W^\partial\) compute them using \(\widehat q^j\).
For \(X=W^\circ\) set them to one since its nonsingleton costs vanish.

\begin{lemma}[Reduction to independent locations]\label{lem:row-reduction}
For each choice \((X,p,\mathcal I)\) in Lemma~\ref{lem:family},
conditional on the prescribed incidences,
\begin{align*}
 &\E\left[\ind_{\mathcal H}\ind_{\{\mathbf w\ {\rm separated}\}}
       \Pi\left[\mathcal I\,2^{p\sum_j X(w_j)}\right]
                      \,\middle|\,\mathcal E_{\mathbf w}\right]\\
 &\hspace{10mm}\le
 \ee^{-n^{1/8}}+
  2^{Cpu}\E\left[\sum_{\mathfrak d\in\mathfrak D(I)}
         \sup_{\mathbf q\ {\rm admissible}}\E_*[\mathcal R_{\mathfrak d}]
                         \,\middle|\,\mathcal E_{\mathbf w}\right]
\end{align*}
for an absolute \(C\).
\end{lemma}
\begin{proof}
First fix the entire formula on \(\mathcal H\) with the list separated.
Apply~\eqref{eq:remove} with
\(f=\mathcal I\,2^{p\sum_j X(w_j)}\), keeping the length allowance in
\(\mathcal T_l(X,p)\) outside this calculation. Under \(\nu^{\otimes2}\)
we can impose admissibility of \(\mathbf q\) at cost at most
\(\exp(-n^{1/8})\). Indeed the failure probability is
\(O(\exp(-n^{1/7}))\), while \(f^2+N(\sigma^1)^4\) is at most
\(\exp(O_{k,\Lambda,p}((\log n)^5))\) by~\eqref{F},~\eqref{C},
\eqref{special}, the degree bound and \(H_a^j\le n^{10}\).

For the true description, evaluate the right side of~\eqref{eq:row-majorant}
at the actual clean locations and signs. By Lemma~\ref{lem:remove} these
use the indicated residual arrays. For \(X=W^\partial\), the projection
is exact on \(\mathcal U\), and outside \(\mathcal U\) we have \(f=0\).
The factor for a nonsingleton group satisfies
\[
  2^{w_J}\le 2^{1+|J|}
        \prod_{a\in\mathcal D_J}H_a^1H_a^2
\]
by~\eqref{special}. The sets \(\mathcal D_J\) are disjoint subsets of
\(\mathcal D_*\) for these groups and \(\sum_{J:|J|\ge2}|J|=O(u)\).
The first product term in~\eqref{eq:row-majorant} thus bounds \(f^2\)
up to a factor \(2^{O(pu)}\). Its final term equals \(N(\sigma^1)^4\).
All terms are nonnegative, so summing over every candidate description
gives an upper bound even after dropping \(\mathcal H\), separation and
the requirement that the description be correct.

We can now average by exposing \(I\) first, then \(\Phi'\) and
\(z\sim\nu^{\otimes2}\). These determine all three arrays. Given these
data, the still unexposed slots of each deleted clause are uniformly
distributed without replacement outside \(T\), independently between
clauses. All signs of the deleted clauses are still independent and
fair, including those at the prescribed variables. Indeed the event
\(\mathcal E_{\mathbf w}\) is determined by \(I\), and neither the
residual distribution nor the admissibility tests involve the
remaining locations or signs.

This conditional distribution of locations is obtained from independent
uniform locations in \([n]\) by excluding \(T\) and collisions within
each clause. The conditioning event has probability at least
\(1-O_k(|\mathcal D|(|T|+1)/n)\ge1/2\) by a union bound. Hence for a
nonnegative term we can use the fresh experiment at cost at most two.
Bounding uniformly over admissible arrays now removes the dependence
on \(\Phi'\) and the samples. This proves the reduction.
\end{proof}

\subsection{The cost of a description and the degree distribution}
\label{sec:row-degree}

Write \(r_i\) for the number of prescribed incidences at variable
\(i\in T\), including the initial ones. A variable outside \(T_*\) is
visited once, so \(r_i\le2\) there. The \(O(u)\) selected positions
also give \(\sum_{i\in T_*}r_i=O(u)\). We will compare the remaining
degrees to independent Poisson variables of mean
\(\lambda=0.51d_0\). To control a large degree at an ordinary turn
we use the function
\begin{equation}\label{eq:yz}
   \chi_y(x)=1+\exp\big(y(x-2)-\lambda\ee^c(\ee^y-1)\big),
   \qquad c=c_0\,2^{-k}.
\end{equation}
Here \(c_0\) is a constant depending only on \(P\), fixed below.
The subtraction has been chosen so that for \(Y\sim{\rm Pois}(\lambda)\)
and \(r_i\le2\),
\[
 \E_Y[\ee^{c(r_i+Y)}\chi_y(r_i+Y)]
       =\ee^{cr_i+\lambda(\ee^c-1)}(1+\ee^{y(r_i-2)})
       \le 2\E_Y[\ee^{c(r_i+Y)}]\qquad(y\ge0),
\]
directly by the Poisson generating function.

The unrestricted estimate in Lemma~\ref{lem:boundary-turn} has a
constant depending on \(Q\). Paying this constant at every move
could overwhelm the decay with the length of the trail. Instead
we choose a degree cutoff so high that the cost above the cutoff
is absorbed by the degree tail. Below it we can make the moment
at most two by decreasing \(\delta\). We can pay larger constants
at the few selected positions.

\begin{lemma}[Cost for fixed degrees]\label{lem:row-fixed-degrees}
For sufficiently small \(\delta=\delta(k,Q)>0\), uniformly over
admissible arrays and candidate descriptions,
\begin{equation}\label{eq:degree-bound}
 \E_*[\mathcal R_{\mathfrak d}]
 \le 2^{pkh/1000}
   \exp\left(C_{k,p}u+C_P h+c\sum_{i\in T}d_i
                        +C_{k,p}\sum_{i\in T_*}d_i\right)
   \prod_{i\in T\setminus T_*}\chi_y(d_i).
\end{equation}
Here \(y\) may depend on \(k,p\), and \(C_P\) is independent of \(k,Q\).
\end{lemma}
\begin{proof}
\emph{Reciprocals.}
For each of the \(b\) clauses with fewer than \(k/2\) clean slots,
use \(H_a^j,\widetilde H_a^j\le n^{10}\). Such a clause cannot occur
in a singleton factor. In either term of~\eqref{eq:row-majorant},
all these clauses together cost at most
\begin{equation}\label{eq:few-slots}
       n^{40pb}\le\exp(2000ph)\le 2^{pkh/1000}
\end{equation}
for large \(k\), by \(b\log n\le50h\). This choice of \(k\) is
independent of \(p,\Lambda\).

For the remaining clauses, the second term of~\eqref{eq:row-majorant}
uses the fourth moment of a single reciprocal per clause. By
Lemma~\ref{lem:fresh-one} this costs at most
\(\exp(Cu+C2^{-k}|\mathcal D|)\), since only \(O(u)\) clauses have
fewer than \(k-2\) clean slots. Here \(|\mathcal D|\le\sum_{i\in T}d_i\).
In the first term the reciprocal pairs only occur on \(\mathcal D_*\).
For \(p=P\) these factors either equal one or are controlled by
Lemma~\ref{lem:fresh-one} at exponent \(4P\).
For \(p=Q\) use~\eqref{eq:super-good} and the bound on each reciprocal
by \(G_n(\widehat q_v^j)\) at any one clean slot. Cauchy--Schwarz
between the copies and independence between clauses give a total
factor at most
\[
  \exp(C_{k,p}|\mathcal D_*|)
        \le \exp\left(C_{k,p}\big(u+\sum_{i\in T_*}d_i\big)\right).
\]
These clauses are disjoint from all singleton clause sets.

\emph{Singletons.}
Distinct singleton turns use disjoint sets of clauses, so their
moments multiply as well. Choose \(c_0\) in~\eqref{eq:yz} large
enough for the preceding \(2^{-k}|\mathcal D|\) term and the
\(2^{-k}d_i\) terms in Lemma~\ref{lem:fresh-turns}. All constant
factors of two per turn are absorbed by \(\exp(C_P h)\), since
\(2h+l\le3h\).

For \(p=P\), use Lemma~\ref{lem:fresh-turns} and take \(y=1/4\).
For large \(k\), \(2y+\lambda\ee^c(\ee^y-1)\le d_0/5\). For \(x>d_0\),
\[
  C_P(k+\log(1+x))\le x/20\le x/4-d_0/5\le\log\chi_y(x).
\]
This covers the extra cost of a high degree. For \(p=Q\), let
\(C_{k,Q}'\) be the constant in the unrestricted degree bound of
Lemma~\ref{lem:boundary-turn} and take \(y=C_{k,Q}'+1\).
Choose an integer
\[
        D_*\ge C_{k,Q}'+2y+\lambda\ee^c(\ee^y-1).
\]
Then \(\exp(C_{k,Q}'(1+x))\le\chi_y(x)\) for \(x>D_*\).
Finally take \(\delta\) from that lemma for this \(D_*\), so the moment
at every remaining singleton is at most two. This order of choices
keeps the lower bound on \(k\) independent of \(Q\).
\end{proof}

\begin{lemma}[Averaging over degrees]\label{lem:row-degrees}
Given \(\mathcal E_{\mathbf w}\), for all \(y_i\ge0\),
\begin{equation}\label{eq:degree-mgf}
 \E\left[\exp\left(\sum_{i\in T}y_i(d_i-r_i)\right)
                   \,\middle|\,\mathcal E_{\mathbf w}\right]
     \le\exp\left(\lambda\sum_{i\in T}(\ee^{y_i}-1)\right).
\end{equation}
Consequently, for a fixed choice of selected positions, the expectation
of the right side of~\eqref{eq:degree-bound} conditional on the
prescribed incidences is at most
\[
                 2^{pkh/1000}\exp(C_{k,p}u+C_Ph\log k).
\]
\end{lemma}
\begin{proof}
The conditional distribution of each clause is uniform subject to
its prescribed incidences, independently across clauses. In one clause
a specified collection of \(b\) further incidences has probability
at most \((k/(n-k))^b\). Expand the product of factors
\(1+(\ee^{y_i}-1)\ind\{i\in\partial a\}\) over its unprescribed
variables in \(T\). The coefficients are nonnegative, so the resulting
expectation is at most \(\exp((k/(n-k))\sum_i(\ee^{y_i}-1))\).
Multiplying over the prefix proves~\eqref{eq:degree-mgf}, since
\(mk/(n-k)\le0.51d_0=\lambda\) for large \(n\).

The degree factors in~\eqref{eq:degree-bound} are a nonnegative linear
combination of exponentials with nonnegative exponents. By~\eqref{eq:degree-mgf}
we can upper bound their expectation by replacing the \(d_i\) by
independent \(r_i+Y_i\), with \(Y_i\sim{\rm Pois}(\lambda)\).
For \(i\in T_*\) the product of the resulting expectations is at most
\(\exp(C_{k,p}u)\) since \(|T_*|+\sum_{i\in T_*}r_i=O(u)\).
For \(i\notin T_*\), the calculation after~\eqref{eq:yz} gives at most
\(2\exp(2c+\lambda(\ee^c-1))\le k^{C_P}\) per variable.
There are at most \(h+l\le2h\) such variables.
\end{proof}

\subsection{Summing over the labels and lengths}
\label{sec:row-sum}

\begin{proof}[Proof of Lemma~\ref{lem:family}]\proofstart{lem:family}
We return to the sum \(\mathcal T_l(X,p)\) of
\(2^{p\sum_j(X(w_j)-kh(w_j)/500)}\) over ordered separated lists.
Our goal is the bound \((n(\log n)^{C_*})^l\) in~\eqref{eq:family}
with \(C_*\) independent of \(k,\Lambda,B\).

Fix the lengths \(h_1,\dots,h_l\) and recall \(h=\sum_j h_j\) and
\(u=l+kh/\log n\). First consider a single labelled list \(\mathbf w\).
By Lemma~\ref{lem:row-reduction} we can sum over possible selections of
positions and then the choices of unclean slots. For each fixed selection
the set \(T_*\) is already determined by the labels, before we see
\(I\). By Lemma~\ref{lem:row-description} the number of possible
selections is at most \((\log n)^{Cu}\), and the number of choices of
unclean slots for each selection obeys the same bound uniformly
over \(I\) with the required degree cutoff. The upper bound
in Lemma~\ref{lem:row-fixed-degrees} no longer depends on the slot choices.
After counting them we can drop the degree cutoff and apply
Lemma~\ref{lem:row-degrees} to each fixed selection. Thus, conditional
on the prescribed incidences, the contribution before subtracting the
length allowance is at most
\[
   \ee^{-n^{1/8}}+
   (\log n)^{Cu}2^{pkh/1000}\exp(C_{k,p}u+C_P h\log k).
\]
The sum of the additive errors is \(o(1)\), even over all lengths and
labels, since there are at most \(\exp(O_{k,\Lambda}((\log n)^3))\)
lists.

By Lemma~\ref{lem:row-description} it suffices to specify \(O(u)\)
returns to previously visited vertices. Recording their positions
and their earlier occurrences gives at most \((\log n)^{Cu}\) equality
patterns. For a pattern with \(v\) distinct variables and \(a\) distinct
clauses, there are at most \(n^v m^a\) labellings, with
\(v+a\le2h+2l\) and \(a\le h+l\). Each of the \(2h+l\) prescribed
incidences is distinct. A clause contains any prescribed \(b\)
variables with probability at most \((k/n)^b\), so independence between
clauses gives
\[
 n^v m^a\,\mathbb P(\mathcal E_{\mathbf w})
 \le n^l\big((1+\alpha)k^2\big)^h\big((1+\alpha)k\big)^l .
\]
For large \(n\), the last factor is at most \((\log n)^l\).
Moreover, for an absolute \(C'\),
\[
   (\log n)^{Cu}\exp(C_{k,p}u)
       \le(\log n)^{C'l}\,2^{o(1)kh}.
\]
Indeed \(u=l+kh/\log n\), and \((C\log\log n+C_{k,p})/\log n\to0\)
for fixed \(k,p\). This is why the logarithmic exponent can be
independent of \(\Lambda,B\). Finally
\((1+\alpha)k^2 k^{C_P}\le 2^{1.5k}\) for large \(k\)
by~\eqref{eq:input}. Including the factor \(2^{-pkh/500}\)
from \(\mathcal T_l(X,p)\), the bound for these lengths, apart from
the negligible errors, is at most
\[
     \big(n(\log n)^{C_*}\big)^l
            2^{-(p/1000-2)kh}.
\]
Since \(p\ge P=10^6\), the geometric sum over each \(h_j\ge1\)
is less than \(1/2\). This proves~\eqref{eq:family}.
\end{proof}

\clearpage
\section*{Index of probability distributions}
\phantomsection\label{sec:dist-index}
\addcontentsline{toc}{section}{Index of probability distributions}
\begingroup
\small
\setlength{\parindent}{0pt}
\newcommand{\distentry}[2]{\par\addvspace{4pt}\noindent
  \begin{minipage}[t]{.228\linewidth}\(\displaystyle #1\)\end{minipage}\hfill
  \begin{minipage}[t]{.755\linewidth}#2\end{minipage}\par}
\newcommand{\disthead}[1]{\par\addvspace{11pt}{\normalsize\bfseries #1}\par\nobreak}
For a distribution \(\pi\), we write \(\pi[f]\) for the expectation of \(f\).
Unless randomness of the formula is specified, the formula and its clause weights are fixed.

\disthead{The formula and the sampler \hfill Sections 1 and~\ref{sec:batchais}}
\distentry{\mathbb P_{n,m}}{Distribution of \(m\) independent, ordered clauses. Each has a uniform
\(k\)-set of variables and independent fair signs.}
\distentry{\mu_\Phi^{\rm sat},\ \mathsf{Out}_\Phi}{Uniform distribution on solutions when \(\Phi\) is satisfiable,
and distribution of the algorithm's output on input \(\Phi\), respectively.}
\distentry{\mu_{\Phi,\boldsymbol\theta},\ \mu_t}{Each violated clause \(a\) contributes \(1-\theta_a\).
At step \(t\), \(\mu_t\) uses the prefix \(\Phi_t\) and the new penalties, before the block update.}
\distentry{\mu^{S,\sigma},\ Q_t(\sigma,\cdot)}{Condition \(\mu\) on agreement with \(\sigma\) off \(S\).
The kernel averages \(\mu_t^{B_t(v),\sigma}\) over a uniform centre \(v\).}
\distentry{\mathsf{Soft}_\Phi}{Output of the soft sampler, including estimation of the acceptance
scale and possible failure, before the satisfiability test.}
\distentry{\Fpath,\ \Fpath_i}{One forward run, and the forward process restarted at time \(i\) with
distribution \(\mu_i\), respectively. The restart uses \(Q_{i+1},\ldots,Q_T\).}
\distentry{\Rpath,\ \Rpath_i}{Start from \(\mu_T\) and apply \(Q_T,\ldots,Q_1\) backwards.
Restricting this path to \(x_{i:T}\) gives \(\Rpath_i\).}

\disthead{Pairs, orders and branches \hfill Sections~\ref{sec:expand} and~\ref{sec:branches}}
\distentry{\Pi,\ \Pi^{S,z}}{Two independent assignments from \(\mu=\mu_t\). For \(z=(\sigma^1,\sigma^2)\),
the conditional distribution is \(\mu^{S,\sigma^1}\otimes\mu^{S,\sigma^2}\).}
\distentry{\kappa_{\mathcal M}}{Independent uniform pairings at vertices of even marked degree for fixed
marks \(\mathcal M\). Half-edges at odd-degree variables remain unpaired.}
\distentry{\varpi_D,\ \rho_w,\ \lambda_D}{Uniform order on \(D\), product of local orders with markers for prefix
\(w\), and distribution of the subset of \(D\) before a single marker.}
\distentry{\nu_{aj}^d,\ \Xi_w^z}{Gibbs distribution on the clean tree at \(j\) with clause \(a\) removed
and frontier fixed by copy \(d\). The product over trees and copies, with \(z\) fixed off \(U_w\), gives \(\Xi_w^z\).}

\disthead{Neighbourhoods and pins \hfill Sections~\ref{sec:fixed} and~\ref{sec:boundary}}
\distentry{L_r(\Phi,\sigma)}{Distribution of the signed, spin-labelled radius-\(2r\) neighbourhood
of a uniform variable for fixed \(\Phi,\sigma\).}
\distentry{P_u,\ \pi_{T,\boldsymbol p}}{At density \(u\), sample independent frontier priors from \(P_u\).
Given the tree and priors, weight each solution by the product of its frontier bit probabilities.}
\distentry{\widehat\nu_{u,r},\ \nu_{u,r}}{Joint distribution of the signed Poisson tree, frontier priors and assignment,
and its marginal on tree and assignment.}
\distentry{\chi_{\Phi,\delta,s}}{Distribution proportional to \(\delta^{U_\Phi(\sigma)}\exp(sS_\Phi(\sigma))\),
where \(U_\Phi\) counts violations and \(S_\Phi\) counts occurrences of a fixed neighbourhood type.}
\distentry{\pi^{J\gets\tau}}{Condition \(\pi\) on \(\sigma_J=\tau\). When sampling pins, use \(\tau\sim\pi_J\).
Deleting a root can change \(\pi_J\).}
\distentry{\mu_\Psi}{Gibbs distribution retaining just the clauses of \(\Psi\) with their original weights.
For \(q^\Psi_{v,r}\) fix the exterior of \(B_{2r-1}^\Psi(v)\). For \(p^{\circ,\Psi}_{v,r}\) use only \(\Psi[v,r]\) with free boundary.}

\disthead{Deleting clauses along trails \hfill Section~\ref{sec:paths}}
\distentry{\nu,\ \nu^{\otimes2}}{Gibbs distribution after deleting the specified clauses, and the product
distribution of two independent residual samples.}
\distentry{\E_*}{Expectation for fixed arrays at fresh slots. Each slot uses a uniform variable and a fair
sign, shared across the arrays. Different slots are independent.}
\endgroup
\end{document}